\documentclass[twocolumn,times]{aastex701}

\usepackage{amsmath,amssymb}
\usepackage{graphicx}
\usepackage{subcaption}
\usepackage{booktabs}
\usepackage{standalone}
\usepackage{hyperref}

\allowdisplaybreaks[4]

\makeatletter
\renewcommand{\frontmatter@title@above}{}
\makeatother

\begin{document}

\title{Probing Dark Matter Substructure with
Time-Delay Anomalies in Lensed FRBs}

\title{Probing Dark Matter Substructure with Time-Delay Anomalies in Lensed FRBs}

\author[orcid=0009-0007-3510-0588]{Wei Wang}
\affiliation{Department of Astronomy, School of Physics and Astronomy, Beijing Normal University, Beijing 100875, China}
\email{202421101141@mail.bnu.edu.cn}

\author[orcid=0000-0002-8492-4408]{Zhengxiang Li} 
\affiliation{Institute for Frontiers in Astronomy and Astrophysics, Beijing Normal University, Beijing
102206, China}
\affiliation{Department of Astronomy, School of Physics and Astronomy, Beijing Normal University, Beijing 100875, China}
\email[show]{zxli918@bnu.edu.cn}

\author[0000-0002-3567-6743]{Zong-Hong Zhu}
\affiliation{Institute for Frontiers in Astronomy and Astrophysics, Beijing Normal University, Beijing
102206, China}
\affiliation{Department of Astronomy, School of Physics and Astronomy, Beijing Normal University, Beijing 100875, China}
\affiliation{Department of Astronomy, School of Physics and Technology, Wuhan University, Wuhan 430072, China}
\email{zhuzh@bnu.edu.cn}

\begin{abstract}
Dark matter substructures within galactic halos are key predictions of the $\Lambda$CDM model but remain difficult to detect because of their faint nature. We propose time-delay anomalies in strongly lensed fast radio burst (FRB) systems as a probe of substructures in intervening lens galaxies. Using the semi-analytic model Galacticus, we generate physically motivated subhalo populations across a range of host-halo masses, incorporating tidal stripping, tidal heating, and dynamical friction. These subhalos perturb the lensing potential, imprinting systematic signatures on measured time delays. We incorporate these populations into simulated double- and quadruple-image systems and quantify both direct time-delay effects and their influence on smooth-model reconstructions of lensed host-galaxy images. We compare these contributions with an assumed uncertainty budget including observational noise, line-of-sight structure, and cosmological-model uncertainty. For the adopted double-image configurations, substructure-induced contributions become appreciable at host-halo masses of \(10^{11}\)-\(10^{12}\,M_\odot\), reaching a level comparable to the statistical uncertainty in the higher-mass case. Comparable or larger contributions occur for several image pairs in the corresponding quadruple-image systems. Controlled image-reconstruction tests provide complementary evidence that substructure can leave residuals not readily absorbed by the adopted smooth lens models. These results indicate potential sensitivity under the assumed modeling and observing conditions, rather than establishing a calibrated detection significance or a universal host-mass threshold. Strongly lensed FRBs, particularly repeaters suitable for precision timing, therefore offer a promising complementary probe of dark matter substructure.

\end{abstract}


\section{Introduction} 

The prevailing theoretical framework for cosmic structure formation is fundamentally based on the presence of cold dark matter, which constitutes a central pillar of the $\Lambda$CDM cosmological model. This paradigm is strongly corroborated by a broad range of observational evidence, including the primordial light-element abundances predicted by Big Bang nucleosynthesis, the highly precise angular power spectrum of cosmic microwave background anisotropies, the approximately flat rotation curves observed in spiral galaxies, and the dynamical properties of galaxy clusters.

The formation of an individual dark matter halo can be conceptually modeled through the spherical collapse model \citep{Gunn}, which provides analytic insight into the critical overdensity for collapse and the resulting virial properties. In the $\Lambda$CDM framework, structure formation is hierarchical: smaller halos form first and subsequently merge to build more massive systems. Halos grow through continuous smooth accretion of diffuse matter and discrete merger events with other halos. The boundary of a halo is operationally defined by its virial radius ($R_{\mathrm{vir}}$), within which the matter is in approximate dynamical equilibrium and has undergone violent relaxation. This boundary, while not sharp, marks a transition from the collapsed, virialized region to the infalling outer envelope. When a smaller halo is captured by a larger host halo and falls within its $R_{\mathrm{vir}}$, it is identified as a subhalo. Its subsequent evolution is governed by complex environmental effects. A critical aspect of subhalo evolution is that they are not permanently confined within the host's virial boundary. Due to dynamical interactions, a significant fraction of subhalos can achieve orbits with apocenters beyond $R_{\mathrm{vir}}$ after their first infall \citep{2019subhalo}. Consequently, the present-day subhalo population associated with a host halo is not confined to $R_{\mathrm{vir}}$ but can extend to several times this radius \citep{Ludlow}. These externally located, yet dynamically associated systems are commonly referred to as ``backsplash" haloes \citep{Gill}. Their existence and spatial distribution offer valuable tests for models of halo assembly and environmental effects like tidal stripping.

The direct detection of dark matter subhalos, particularly low-mass ones, remains a formidable challenge due to their lack of electromagnetic emission. Gravitational lensing probes the total mass distribution regardless of its nature, and is a powerful method to detect substructures. The most established method involves analyzing ``flux-ratio anomalies" in quadruply-imaged quasars. In smooth lens models, the brightness ratios of the images should satisfy certain relations. Observed violations of these relations indicate perturbations in the lens potential, often attributed to dark matter subhalos. Seminal work demonstrated that CDM-predicted subhalo populations could naturally explain the observed anomalies~\citep{1998MNRAS.295..587M,2002ApJ...572...25D}. Subsequent adaptive optics imaging with the $Hubble~Space~Telescope~(HST)$ and the $Keck$ telescope for lensing systems, SDSS J0946+1006 and JVAS B1938+666, respectively, provided secure and robust detections of dark CDM-like subhalos ~\citep{2010MNRAS.408.1969V,2012Natur.481..341V}. This field has expanded with larger samples from gravitational lensing surveys, statistically constraining the subhalo mass function. Complementary to point sources like quasars, lensed extended sources (galactic arcs or Einstein rings) offer spatially resolved information. Subhalos can induce localized perturbations in the surface brightness of the arcs. In the past decade, techniques like gravitational lensing ``super-resolution" use the finite source size as a natural scanner to detect subhalos down to masses of $\sim 10^{8}~\mathrm{M}_{\odot}$~\citep{2016JCAP...11..048H}. More recently, for a thin lensed arc observed with milli-arcsecond-resolution very long baseline interferometry (VLBI), a million-solar-mass subhalo has been detected at a cosmological distance using a non-parametric gravitational imaging technique and an independent parametric modelling{~\citep{2025NatAs...9.1714P}. Analyses of systems like the ``Cosmic Horseshoe" have placed constraints on the abundance of such perturbers~\citep{2007ApJ...671L...9B,2019A&A...631A..40S}. In addition to flux ratios and image positions, time-delay perturbations between macro-images have been proposed to measure different moments of the substructure mass function~\citep{2009ApJ...699.1720K} and have been applied to two well-studied lensed quasar systems~\citep{2010ApJ...709..552C}. In this method, simultaneous improvements of accuracies of both smooth model and measurements of time delays are essential to achieve a robust identification of time delay anomalies. However, it was suggested that time delays could be measured with an accuracy of at most 30\% from light curves of lensed quasars~\citep{2015ApJ...800...11L}. Later on, further investigations showed that time delays could be measured with an accuracy of at most 30\% by a new microlensing effect based on differential magnification of the accretion disk of the lensed quasar~\citep{2018MNRAS.473...80T}. Recently, lensed gravitational wave signals from binary black hole mergers with highly accurate time-delay measurements have been put forward to be a much better tool for studying substructures than conventional techniques~\citep{Liao}. They concluded that systematic errors caused by substructures could be detected at levels of several percent thanks to short durations of burst-like gravitational wave signals and good quality images of lensed host galaxies.

Fast radio bursts (FRBs) are millisecond-duration, extremely luminous radio transients of extragalactic origin~\citep{2007Sci...318..777L,2013Sci...341...53T,2019ARA&A..57..417C,2023RvMP...95c5005Z}. The majority of currently detected FRBs are one-off events, a growing population of repeating FRBs has been identified~\citep{2016Natur.531..202S,2016ApJ...833..177S,2019Natur.566..235C,2019ApJ...887L..30K,2026ApJS..283...34C}. Although the physical mechanisms behind these mysterious bursts remain elusive, they have been widely proposed as popular and robust cosmological probes~\citep{2014ApJ...783L..35D,2014ApJ...788..189G,2015PhRvL.115l1301M,2020MNRAS.496L..28L,2020Natur.581..391M,2021Univ....7...85B,2022hxga.book...28X}. Moreover, due to their cosmological origins and high event rate~\citep{2013Sci...341...53T,2016MNRAS.460L..30C}, a considerable number of FRBs would be gravitationally lensed by intervening massive objects. And thus FRB lensing has been intensively explored as a powerful and promising tool for astrophysical and cosmological studies, such as constraining the compact dark matter abundance~\citep{2016PhRvL.117i1301M,2018A&A...614A..50W,2022ApJ...928..124Z}, probing the motion and temporal properties of the source~\citep{2017ApJ...847...19D,2020MNRAS.497.1583L}, measuring the cosmic expansion rate~\citep{2018NatCo...9.3833L,2021A&A...645A..44W}, and studying the nature of ultralight dark matter~\citep{2024PhRvD.109b1303G,2025PhRvD.111h1302G}.

In this work, we investigate time-delay anomalies in strongly lensed FRBs as a probe of dark matter substructure. The short duration of FRB signals enables precise measurements of the relative arrival times of their lensed images. Repeating sources provide additional opportunities to measure and verify these delays over multiple bursts. When an FRB is strongly lensed by a foreground galaxy, each macro-image follows a distinct light path through the lensing potential. Dark matter subhalos perturb this potential and can therefore alter both the image configuration and the relative arrival times. Departures from the predictions of a smooth lens model may consequently contain information about the subhalo population.
This approach is complementary to established probes based on flux-ratio anomalies and resolved image distortions. Its potential advantage lies in the precision of FRB timing, although the interpretation of a time-delay anomaly also depends on the accuracy of the macroscopic lens model and the treatment of other contributions to the uncertainty budget. Precise timing alone does not remove these modeling limitations.
We assess the feasibility of this approach through simulations of an FRB source strongly lensed by a foreground galaxy. Cosmologically motivated subhalo populations are generated using the semi-analytic framework Galacticus, which follows their evolution under dynamical friction, tidal stripping, and tidal heating. Each independent subhalo realization is incorporated into a separate lens model. We quantify the resulting time-delay dispersion and the effects of substructure on the reconstruction of the lensed host-galaxy images. These contributions are compared with observational and other assumed uncertainties to identify configurations with potential sensitivity to substructure. We also perform controlled image-reconstruction tests to examine whether the substructure-induced distortions can be absorbed by the adopted smooth models.

The paper is organized as follows: Section \ref{sec:theory} details the theoretical framework, including the background of gravitational lensing time delays and the introduction to uncertainty budgets. Section \ref{sec:simulations} describes the simulation methodology, including generations of the subhalo population and configurations of lensing systems. Section \ref{sec:results} presents our core results, analyzing the detectability of the signal and its dependence on key parameters. Finally, Section \ref{sec: discussions} summarizes our conclusions, discusses the implications for dark matter physics, and outlines prospects for future observational campaigns. Throughout this paper, we assume fundamental cosmological parameters are ${\Omega }_{\mathrm{m}} =0.32$, ${\Omega }_{\Lambda} =0.68$, ${\sigma }_{8} =0.81$, $n_{\mathrm{s}}=0.97$, and $h=0.67$~\citep{2020A&A...641A...6P}.

\section{THEORY} \label{sec:theory}

When a massive object lies between a background source and an observer, the gravitational field of the lens bends the sightline from the background source. This causes changes in the apparent position, shape, and brightness of the source as seen by the observer, this is the gravitational lensing effect. Strong gravitational lensing occurs when light is deflected by a sufficiently massive object (such as a galaxy or galaxy cluster), resulting in multiple distinct, highly distorted images—such as multiple images, partial or complete Einstein rings.

When describing the strong gravitational lensing effect, we first consider the lens equation:
\begin{equation}
    \boldsymbol{\beta} = \boldsymbol{\theta} - \nabla \psi = \boldsymbol{\theta} - \boldsymbol{\alpha},
\end{equation}
where $\boldsymbol\beta$ is a two-dimensional vector representing the position of the light source, $\boldsymbol\theta$ indicates the position of the image, \textbf{$\boldsymbol\alpha$}  is the reduced deflection angle, which is determined by the gradient of the lens potential, \textbf{$\psi$} is the two-dimensional lens potential.

Compared with the unperturbed path, the time delay of the image is \citep{2010ARA&A..48...87T,2024SSRv..220...87S}:

\begin{equation}
    \Delta t = \frac{1+z_{\mathrm{L}}}{c} \frac{D_{\mathrm{L}} D_{\mathrm{S}}}{D_{\mathrm{LS}}} \left( \frac{1}{2} |\boldsymbol{\theta} - \boldsymbol{\beta}|^{2} - \psi(\boldsymbol{\theta}) \right),
\end{equation}
where $z_\mathrm{L}$ is the redshift of the lens, $D_{\mathrm{L}}$ and $D_{\mathrm{S}}$  are the angular diameter distances to the lens and to the source, respectively, and $D_{\mathrm{LS}}$ is the angular diameter distance from the lens to the source. When multiple $\boldsymbol\theta$ values satisfy the lens equation, multiple images are produced. Common configurations include two images, four images, and partial or complete Einstein rings. When galaxies or galaxy clusters with sufficient mass act as gravitational lenses, the separation between images can be larger than one arcsecond, allowing them to be resolved individually \citep{Oguri}.

While this time delay itself is fundamentally unobservable, we can observe the time delay between two images $\Delta t_{i,j} = \Delta t_{i} - \Delta t_{j}$, which is:
\begin{equation}
    \Delta t_{i,j} = \frac{1+z_{\mathrm{L}}}{c} \frac{D_{\mathrm{L}} D_{\mathrm{S}}}{D_{\mathrm{LS}}} \Delta \varphi_{i,j},
\end{equation}
where
\begin{equation}
    \Delta \varphi_{i,j} = \left[ \frac{(\boldsymbol{\theta}_{i} - \boldsymbol{\beta})^{2}}{2} - \psi(\boldsymbol{\theta}_{i}) - \frac{(\boldsymbol{\theta}_{j} - \boldsymbol{\beta})^{2}}{2} + \psi(\boldsymbol{\theta}_{j})\right].
\end{equation}
Dark matter subhalos can perturb the Fermat potential, including the gravitational potential and image position, and thus can perturb the time delay. 

For a lensed FRB system, the uncertainty of time delays usually consists of five components. The first component is the combined observational uncertainty, $\sigma_{\text{obs}}$, comprising point image positions, pixel intensities, and central velocity dispersions. The second component is the budget arising from the mass density fluctuations along the line of sight, $\sigma_\text{LOS}$. The third budget is the uncertainty originating from a possible mismatch between the true cosmological model and the fiducial one used for inferring distance in our analysis, $\sigma_{\text{cosm}}$. The fourth component is the perturbation on images or arcs caused by the substructures of dark matter halo, and is termed as $\sigma_{\text{arc}}$. The last term is the uncertainty of time delays between perturbed images due to dark matter substructures and is labeled as $\sigma_{\text{dm}}$. With all these contributions addressed, the total uncertainty is written as follow~\citep{Liao}:

\begin{equation} \label{eq5}
    \sigma_{\text{tot}}^{2} = \underbrace{\sigma_{\text{obs}}^{2} + \sigma_{\text{LOS}}^{2} + \sigma_{\text{cosm}}^{2}}_{\sigma_{\text{stat}}^{2}} + \underbrace{\sigma_{\text{arc}}^{2} + \sigma_{\text{dm}}^{2}}_{\sigma_{\text{sys}}^{2}}.
\end{equation}
Here, $\sigma_{\text{stat}}$ denotes the baseline uncertainty budget in the absence of explicitly modeled substructure effects, whereas $\sigma_{\text{sys}}$ denotes the substructure-related contribution. The terms ``statistical” and ``systematic” are used as operational labels for these two groups, rather than as a strict distinction between random errors and coherent biases. All contributions must be expressed consistently, either as absolute uncertainties or as fractional uncertainties normalized to the same reference time delay.

Equation (5) provides an approximate uncertainty decomposition. In particular,  $\sigma_{\text{arc}}$ and $\sigma_{\text{dm}}$ arise from the same underlying subhalo population and may therefore be correlated. A complete inference framework would need to account for these correlations, together with degeneracies between substructure and the smooth lens model. In this work, we compare the amplitudes of $\sigma_{\text{sys}}$ and $\sigma_{\text{stat}}$ 
as a diagnostic of potential sensitivity to substructure under the adopted assumptions. Comparable amplitudes indicate that substructure effects may be relevant to the interpretation of the data, but do not by themselves establish a detection significance or a universal detection threshold.

\section{simulations} \label{sec:simulations}

\subsection{Subhalo populations}

The behavior of dark matter on large cosmological scales has been well and successfully described by the CDM paradigm \citep{Peebles}. However, the behavior of dark matter on galactic scales is rich and complex, and has been challenging to understand. A wide range of techniques for simulating the formation and evolution of dark matter substructure in galaxies have been developed, ranging from analytic models~\citep{2005ApJ...629..219Z,Springel,2012ApJ...752...41Y} to N-body simulations~\citep{1999ApJ...524L..19M,Springel,2023ApJ...945..159N}. 

High-resolution N-body simulations provide detailed descriptions of the formation and evolution of dark matter substructure, but their computational cost can limit the exploration of large ensembles of host halos. Semi-analytic models offer a computationally efficient alternative by combining merger trees with prescriptions for the physical processes governing subhalo evolution. In this work,  we use the semi-analytic galaxy formation toolkit: \textbf{Galacticus} (v0.9.12; \citep{Galacticus} ) to generate Monte Carlo merger trees using the algorithms of \citep{Cole} and \citep{Parkinson} and evolve dark matter subhalo populations. Our calculations include dynamical friction, tidal stripping, and tidal heating within the physical framework described by \cite{Pullen2014NONLINEAREO}, with evolution parameters adopted from the subsequent calibration of \cite{2020MNRAS.498.3902Y}.

Dark matter density profile refers to the distribution function describing how mass density varies with radius within a dark matter subhalo. It is a key physical quantity characterizing the internal properties of dark matter structures. When a subhalo first enters its host halo, its density distribution follows the classical model established in cosmological numerical simulations – the Navarro–Frenk–White profile \citep{Navarro}, abbreviated as the NFW profile. This model was identified by Navarro, Frenk, and White between 1995 and 1997 through numerical simulations and is the standard model for describing the density structure of dark matter halos in the current cold dark matter cosmology.

The NFW profile is a double power-law model, and its three-dimensional density distribution is given by the following formula:

\begin{equation}
   \rho(r)=\frac{\rho_{0}}{\frac{r}{r_{s}}\left(1+\frac{r}{r_{s}}\right)^{2}},
\end{equation}
where $\rho_{} (r)$ is the density at a distance $r$ from the subhalo center, $\rho_{0}$ is the characteristic density, and ${r}_{\mathrm{s}} $ is the scale radius, marking the transition between the inner and outer regions of the density profile. The key features of the NFW profile are: in the inner region ($r\ll {r}_{\mathrm{s}}$), the density follows a $\rho \propto {r}^{-1}$ slope, forming a steep central cusp; in the outer region ($r\gg {r}_{\mathrm{s}}$), the density declines rapidly as $\rho \propto {r}^{-3}$.

To fully define an NFW halo physically, we use two observation-related parameters: mass $M_{200}$, the total mass enclosed within the virial radius $R_{200}$, within which the average density is 200 times of the critical density of the universe; concentration \textit{c}, defined as $c={R}_{200}/{r}_{\mathrm{s}}$, quantifying the degree to which the dark matter halo is concentrated towards the center. In our simulations, when a subhalo first enters the host halo, we set its initial concentration \textit{c} based on its mass $M_{\mathrm{sat}}$ and redshift $z$, using the mass–concentration relation of \citet{Gao}: $\log_{10}c = A\log_{10}M_{\text{halo}} + B$. From this, we determine the scale radius ${r}_{\mathrm{s}}$, thereby completing the initialization of the subhalo's initial density distribution.

It is crucial to emphasize that the NFW profile describes the subhalo’s ``initial state” during its isolated-evolution phase. Once the subhalo enters the gravitational potential of the host halo, it is immediately subjected to intense environmental physical processes such as dynamical friction, tidal stripping, and tidal heating. These processes significantly affect its density profile – for instance, tidal stripping truncates the outer mass, while tidal heating can cause the central cusp to be flattened. Therefore, the gravitational perturbations we ultimately detect in the lensing signal originate from these evolved and modified subhalos, deviating from the standard NFW form. In the following subsections, we briefly introduce the three key physical processes: dynamical friction, tidal stripping, and tidal heating.

 \subsubsection{Dynamical Friction}
 
Dynamical friction is the primary cause of orbital decay for a subhalo. When a subhalo $M_{\mathrm{s}}$ passes through the ambient medium composed of collisionless particles of mass $m\ll {M}_{\mathrm{s}}$  within its host halo, its gravity focuses the surrounding particles, leading to a local density enhancement in the medium behind the subhalo, thereby creating a gravitational wake. This wake exerts a backward gravitational drag on the subhalo itself; this drag force is known as dynamical friction. Its effect continuously drains the subhalo's orbital energy and angular momentum, and causes its orbit shrink and gradually ``sink" toward the center of the host halo in a spiral-like trajectory.

Dynamical friction describes the acceleration experienced by a satellite at a distance $r$ from the center of the host halo due to gravitational drag. We calculate this acceleration using the Chandrasekhar formula \citep{Chandrasekhar}:
\begin{equation}
    \mathbf{a}_{\text{DF}} = -\frac{4 \pi G^{2} M_{\mathrm{sat}} \rho_{\mathrm{host}}(r)}{v_{\mathrm{sat}}^{3}} \ln \Lambda \left[ \operatorname{erf}(x) - \frac{2x}{\sqrt{\pi}} \mathrm{e}^{-x^2} \right] \mathbf{v}_{\mathrm{sat}},
\end{equation}

where $M_{\mathrm{sat}}$ and $\mathbf{v}_{\mathrm{sat}}$ are the mass and velocity of the satellite, respectively. $\rho_{\mathrm{host}}(r)$ is the density profile of the host halo at radius $r$, $\ln\Lambda$ is the Coulomb logarithm, we adopt the value $\ln\Lambda=1.53$, with $\sigma(r)$ being the velocity dispersion of the host halo at radius $r$, which is approximately equal to the host's virial velocity $v_{\mathrm{vir}}$.

 \subsubsection{Tidal Stripping}
 
As a subhalo moves through the gravitational field of its host halo, the effect of tidal forces becomes significant. The differential gravitational force exerted by the host halo on the near and far sides of the subhalo attempts to tear it apart and strip mass from its outer layers. This process is known as tidal stripping.

Once a subhalo enters the interior of the host halo, it is subjected to a strong external gravitational field. Its internal density distribution would be severely distorted and is no longer isotropic or spherical. Consequently, the traditional definition of the virial radius is not applicable any more. Therefore, a new physical quantity is needed to define the ``effective" boundary of the subhalo, i.e. the tidal radius ${r}_{\mathrm{tidal}}$. It is defined as the radius at which the differential tidal force exerted by the host halo—which attempts to pull the object apart—is exactly equal to the gravitational force from the subhalo itself—which attempts to hold it together. The tidal radius is given by~\citep{Tormen}:
\begin{equation}
    r_{\text{tidal}}=R\left[\frac{m_{\mathrm{sub}}\left(<r_{t}\right)}{(2-\mathrm{d}\ln M/\mathrm{d}\ln r)M(<R)}\right]^{1/3}.
\end{equation}
Within ${r}_{\mathrm{tidal}}$, the gravitational force of the subhalo dominates, allowing dark matter to remain bound, while outside  ${r}_{\mathrm{tidal}}$, the tidal force of the main halo dominates, causing dark matter to be stripped away.

For tidal stripping, we calculate the mass loss rate $\dot{M}_{\text{sat}}$ of the subhalo via the following formula \citep{2005ApJ...629..219Z}:
\begin{equation}
    \dot{M}_{\mathrm{sat}} = -\alpha \frac{M_{\mathrm{sat}}(> r_{\mathrm{tidal}})}{T_{\mathrm{loss}}},
\end{equation}
where $T_{\mathrm{loss}}$ is the time scale of mass loss, $\alpha$ is a parameter that absorbs the complicated details of tidal mass loss, we adopt the value $\alpha=2.86$.

 \subsubsection{Tidal Heating}

When a subhalo moves on a highly eccentric orbit around its host halo, it passes extremely rapidly near the pericenter. The gravitational field of the host halo experiences an abrupt change within a short period. As a result, during this rapid passage near the pericenter, the orbital energy of the subhalo is transferred to the internal energy of its particles. The redistribution of internal energy produced by the shock alters the inner structure of the subhalo and can unbind some of its particles.
 
For the tidal heating process, we adopt the following formalism proposed by ~\citep{Gnedin} to compute the heating rate,
\begin{equation}
    \dot{Q}_{\text{tidal}} = \frac{1}{3}\varepsilon\left[1+\left(\frac{T_{\text{shock}}}{T_{\text{orb}}}\right)^{2}\right]^{-\gamma} g_{ij}G^{ij},
\end{equation}
where $T_{\mathrm{orb}}$ and $T_{\mathrm{shock}}$ are the subhalo's orbital period and shock duration time, respectively, $\epsilon$ and $\gamma$ are model parameters, $g_{ij}$ is the tidal tensor, and $G_{ij}$ represents the time integral of $g_{ij}$ along the subhalo's orbit. We adopt $\epsilon=0.33$ and $\gamma=0$ in our calculations. With $\gamma=0$, the timescale-dependent correction factor in the above equation is unity. During tidal heating, a mass element initially at radius $r_{i}$ expands to a new radius $r_{j}$, governed by the relation:

 \begin{equation}
    \frac{1}{r_f} = \frac{1}{r_i} - \frac{2 r_i^3 Q_{\text{tidal}}}{G M_{\text{sat}}\left(< r_i\right)}.
\end{equation}

\subsubsection{Subhalo sample construction}
After finalizing the merger tree algorithm and the corresponding physical models, we proceeded to generate dark matter subhalos. The mass of subhalos depends on the host halo mass, with more massive hosts harboring larger subhalo populations. For a host halo with a mass similar to that of the Milky Way, the mass of the most massive subhalo is approximately one percent of the host mass~\citep{Boylan-Kolchin}. Motivated by this characteristic mass ratio, we adopt an upper selection limit of $M_{\mathrm{bound}}/M_{\mathrm{host}} < 0.01$ for the subhalos retained in the subsequent lensing analysis. That is, this fraction limit for host masses of $10^{10}$, $10^{11}$, and $10^{12}\,M_\odot$ corresponds to upper subhalo mass limits of $10^8$, $10^9$, and $10^{10}\,M_\odot$, respectively. It should be clarified that this limit is a modeling choice rather than a universal physical upper bound.

For each host halo mass, we generate 1000 independent merger tree realizations from early epochs to the adopted lens redshift \(z_{\rm lens}=0.5\) for different host halo of mass $10^{12} \, \mathrm{M}_{\odot}$, $10^{11} \, \mathrm{M}_{\odot}$, and $10^{10} \, \mathrm{M}_{\odot}$, respectively. Each merger tree represents an independent realization of a host halo of the specified mass. For each realization, we extract the evolved subhalo bound masses and projected positions at the output redshift \(z =0.5\). We retain only subhalos with bound masses \(M_{\rm bound}\geq10^6\,M_\odot\) and projected distances within two Einstein radii of the host lens. For host masses of $10^{10}$, $10^{11}$, and $10^{12}\,M_\odot$, the two Einstein radii are $0.38^{\prime\prime}$, $0.84^{\prime\prime}$, and $3.76^{\prime\prime}$. Within the adopted standard cosmological scenario, these angular radii at \(z_{\rm lens}=0.5\) correspond to proper projected radii of approximately 2.41, 5.32, and 23.82 kpc. Recently, a bound-mass threshold of  
\(10^6\,M_\odot\) was also adopted in the Galacticus-based analysis of \citet{Lonergan2025GeneratingDM}, which used a merger-tree mass resolution of \(10^6\,M_\odot\) and imposed an additional selection criterion on subhalo infall mass. For the lensing configurations and observables considered in that study, subhalos with bound masses below  
\(10^6\,M_\odot\) were reported to have a negligible impact.

To ensure that the simulated subhalos remain physically consistent with their host halos, we adopt different mass upper limits for the subhalo population: $10^{6}~\mathrm{M}_{\odot}<{M}_{\mathrm{sub}}<10^{10}~\mathrm{M}_{\odot}$, $10^{6} ~\mathrm{M}_{\odot}<{M}_{\mathrm{sub}}<10^{9}~\mathrm{M}_{\odot}$, $10^{6}~\mathrm{M}_{\odot}<{M}_{\mathrm{sub}}<10^{8}~\mathrm{M}_{\odot}$, respectively, correspond to different host halo of mass $10^{12} \, \mathrm{M}_{\odot}$, $10^{11} \, \mathrm{M}_{\odot}$, and $10^{10} \, \mathrm{M}_{\odot}$. The mass resolution of the merger tree was set to $10^{6}~\mathrm{M}_{\odot}$.

Importantly, the subhalo catalogs from different merger trees are not combined into a single lens realization. Instead, each merger tree is treated separately, and only the subhalos selected from that particular tree are included in the corresponding glafic lens model. Thus, the number of subhalos included in each lens realization varies naturally from one merger tree to another, reflecting the halo-to-halo variation in the subhalo population.

To characterize the mass distribution of the simulated subhalo populations, we calculate the subhalo bound-mass functions for the three host-halo masses using the 1000 independent Galacticus realizations, as shown in Fig.~\ref{fig:sub halo populations}. The mass functions are normalized by the number of host-halo realizations and illustrate the dependence of subhalo abundance on host-halo mass.

\begin{figure}[ht!]
\centering
\includegraphics[width=0.5\textwidth]{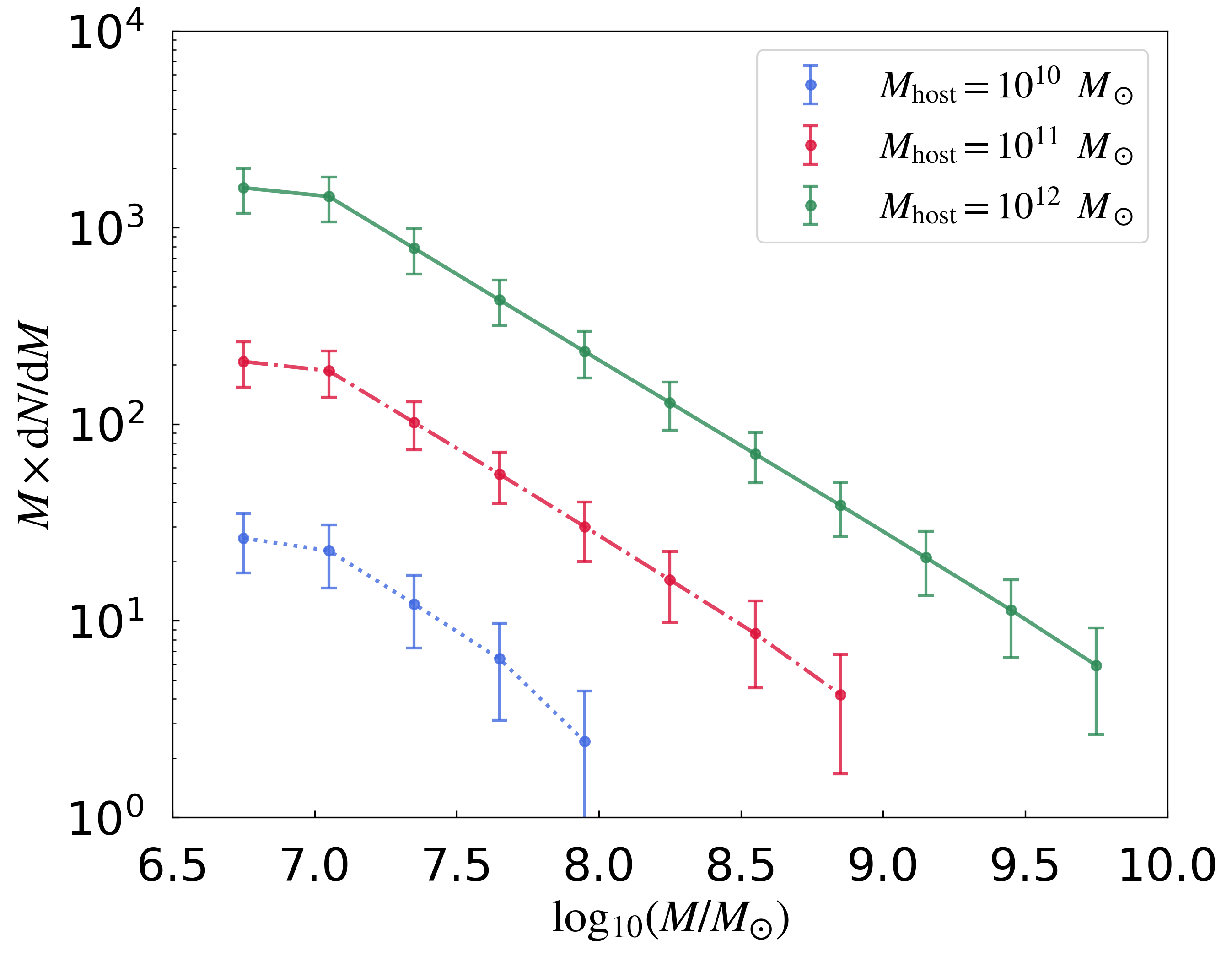} 
\caption{Subhalo mass distributions for host halos with their masses being $10^{10}~\mathrm{M}_{\odot}$ (blue dotted line), $10^{11}~\mathrm{M}_{\odot}$ (red dot-dashed line), and $10^{12}~\mathrm{M}_{\odot}$ (green solid line), respectively. The error bars indicate the $1\sigma$ halo-to-halo scatter in each mass bin, calculated from the 1000 independent Galacticus merger-tree realizations for each host-halo mass.
\label{fig:sub halo populations}}
\end{figure}

\subsection{Lensing systems}

In line with the approach used in \citep{Liao}, we employ a simple macromodel in our simulations for the lensing system. Typically, the redshifts of the source and lens are set to 1.5 and 0.5 \citep{Li2014}, respectively. Furthermore, in our simulations, we utilize the Sérsic Profile to describe the light profiles of both the source (background) and lens (foreground) galaxies. The profile is defined in projection as~\citep{Sersic}:

\begin{equation}
    \Sigma(r) = \frac{M_{\mathrm{tot}}}{\pi r_{s}^{2} \Gamma(2 n+1)} \exp \left[-\left(\frac{r}{r_{s}}\right)^{1 / n}\right],
\end{equation}
where $M_{\mathrm{tot}}$ is the total mass, $r_{s}$ is the scale radius, and $\Gamma(z)$ is the Gamma function, defined as:
\begin{equation}
    \Gamma(z) = \int_{0}^{\infty} t^{z-1} e^{-t} \, dt,
\end{equation}
the Sérsic index $n$ characterizes the shape of the profile, $r_{\mathrm{s}}$ is the scale radius related to the effective radius $r_{\mathrm{e}}$, and the Sérsic index, $n = 1$ corresponds to exponential disk, $n=4$ corresponds to de Vaucouleurs profile.

For the lens galaxy, we adopt ellipticity $e = 0.3$, orientation $\theta_{e} = 45^{\circ}$, effective radius $r_{\mathrm{e}} = 0.8$, and  $n = 4$ corresponds to de Vaucouleurs profile. For the source, we assume $e = 0.3$, $\theta_{e} = 45^{\circ}$, $r_{\mathrm{e}} = 0.8$,  $n = 1$ corresponds to exponential disk. We position the source at coordinates $(0.\!^{\prime\prime}15,\ 0.\!^{\prime\prime}10)$ to form a double image system and at $(0.\!^{\prime\prime}01,\ 0.\!^{\prime\prime}01)$ to form a quadruple image system. Using the public lens modeling software \textbf{glafic} \citep{glafic}, we model the lensing system, with the resulting images for both configurations shown in Fig.~\ref{fig:images}.

In addition to these parameters, we also considered lens galaxies with masses of $M_{\mathrm{tot}} = 10^{12}~\mathrm{M}_{\odot},10^{11}~\mathrm{M}_{\odot},~\text{and}~10^{10}~\mathrm{M}_{\odot}$, respectively, aiming to modulate the lensing strength of the system by varying the mass of the lens galaxy, thereby varying the lensing strength on the detectability of substructures. Given that subhalos tend to avoid the central regions of the host halo and are more commonly distributed in the outer areas---with spatial distributions appearing independent of subhalo mass---this significantly simplifies the characterization of substructure.

As described in Section 3.1, for each host-halo mass, we generate 1000 independent merger-tree realizations using Galacticus. For each realization, we retain only subhalos whose projected distances are within two Einstein radii. The Einstein radius is determined from the corresponding smooth lens model. For the systems with host masses of $M_{\mathrm{tot}} = 10^{12} ~\mathrm{M}_{\odot},~10^{11}~\mathrm{M}_{\odot},~\text{and}~10^{10}~\mathrm{M}_{\odot}$, their Einstein radii are 1.88 arcsec, 0.42 arcsec, and 0.19 arcsec, respectively. The subhalos selected from each merger tree are then incorporated into an individual glafic lens realization, preserving the halo-to-halo variation in subhalo abundance and spatial distribution. Fig.~\ref{fig:critical lines} shows the critical lines for the double-image system in different host galaxies, illustrating the perturbations induced by the subhalos in the lens galaxy.

\begin{figure*}[htbp]
\centering
\begin{subfigure}{0.32\textwidth}
    \includegraphics[width=\linewidth]{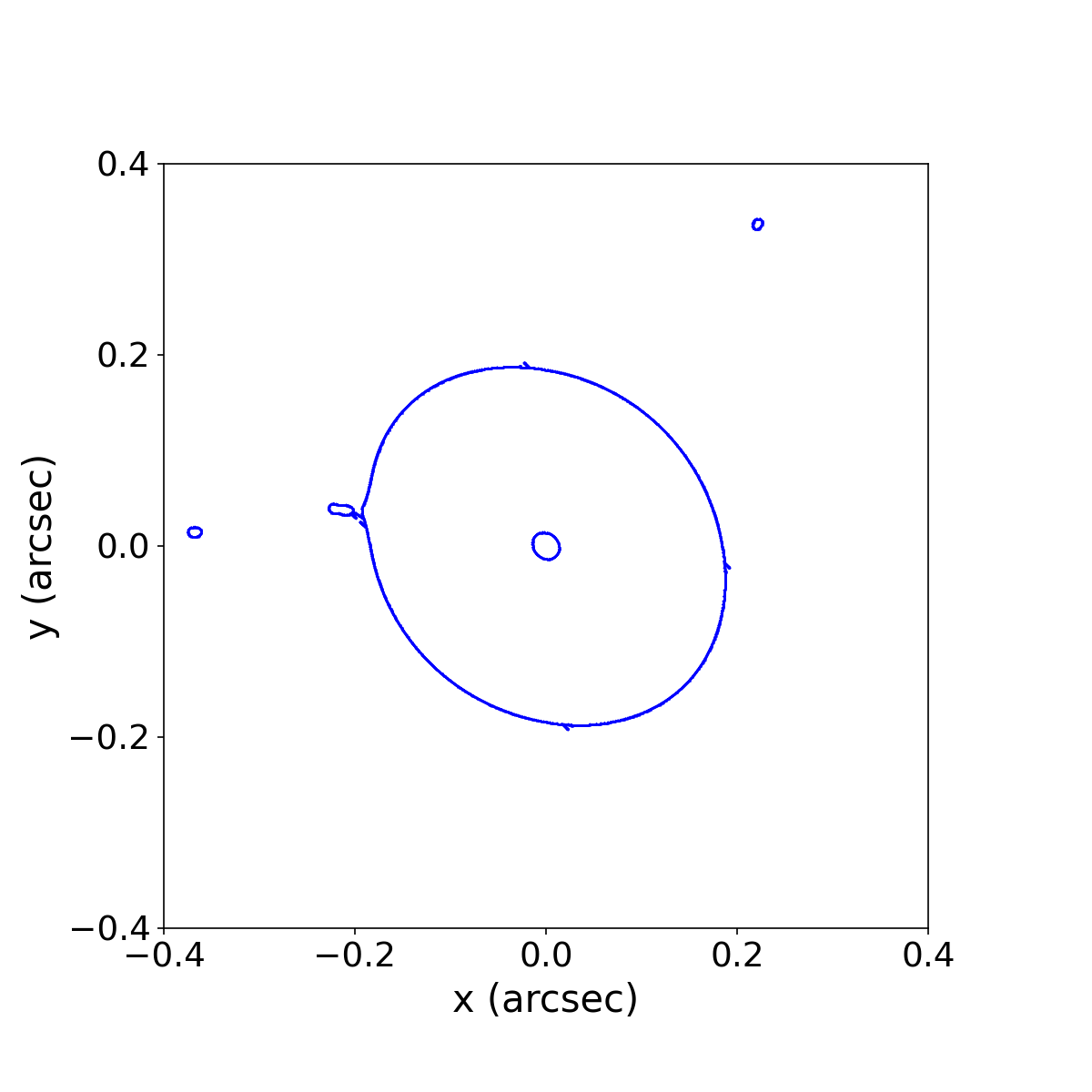}
    \caption{$M_{\mathrm{host}} = 10^{10}\,\mathrm{M}_{\odot}$}
\end{subfigure}
\begin{subfigure}{0.32\textwidth}
    \includegraphics[width=\linewidth]{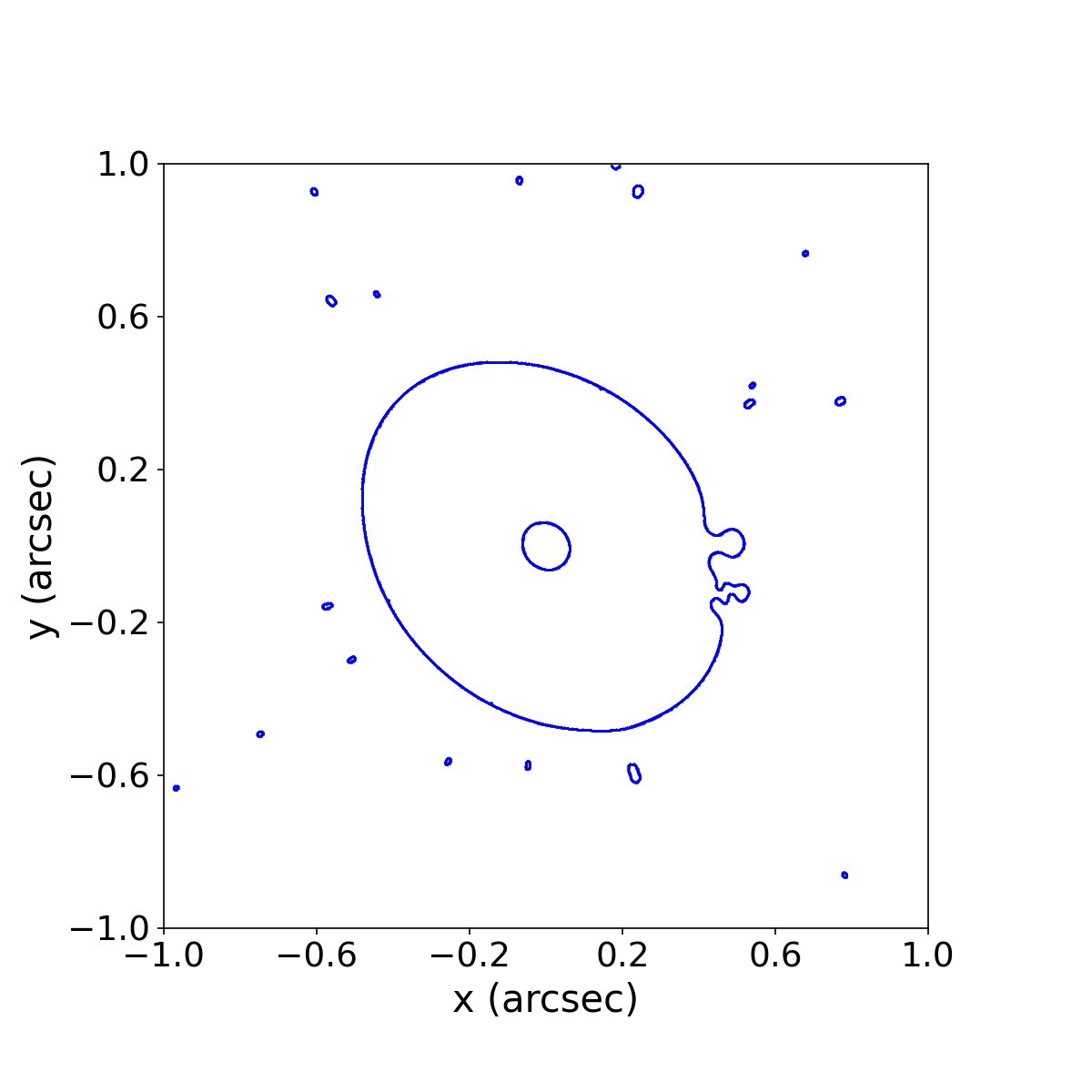}
    \caption{$M_{\mathrm{host}} = 10^{11}\,\mathrm{M}_{\odot}$}
\end{subfigure}
\begin{subfigure}{0.32\textwidth}
    \includegraphics[width=\linewidth]{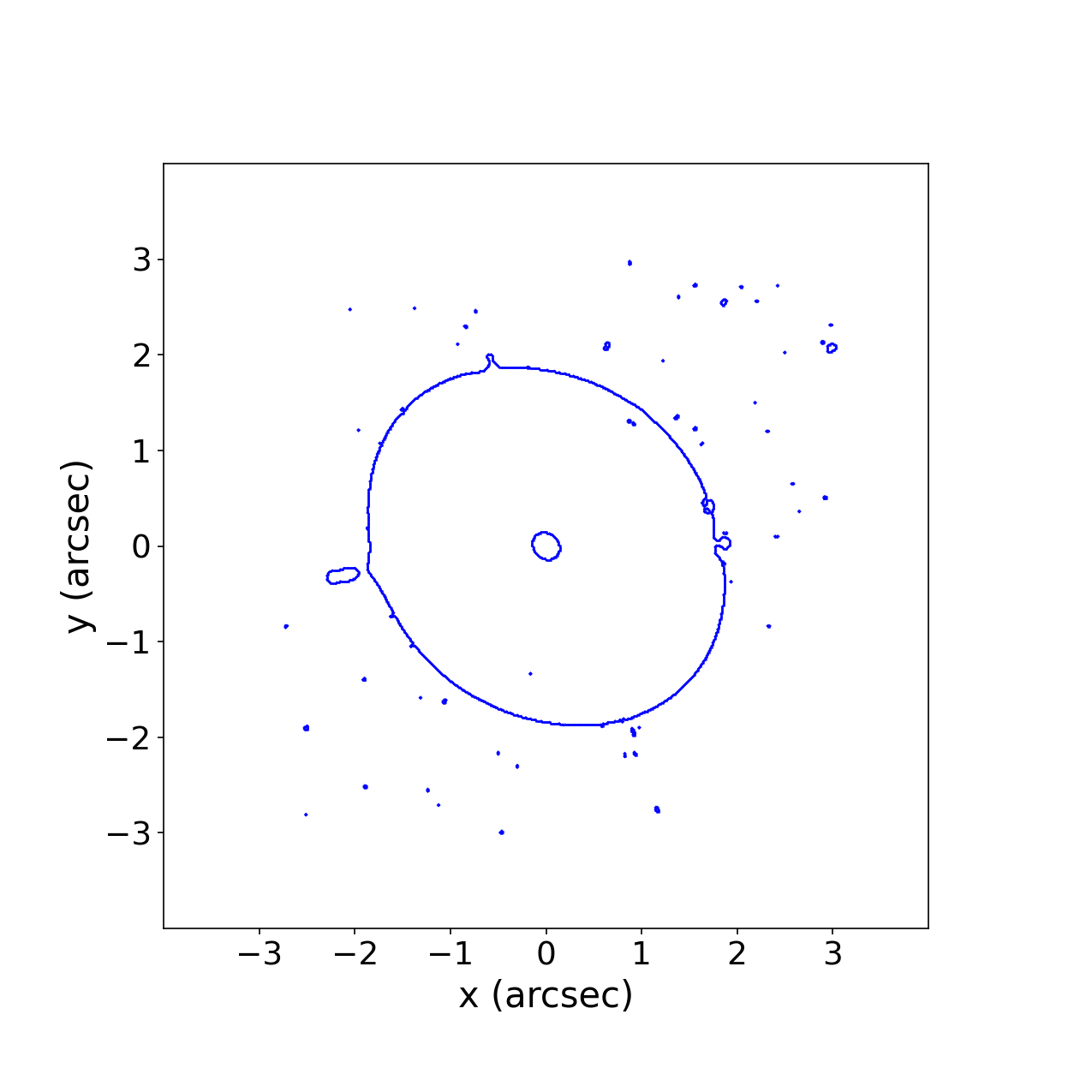}
    \caption{$M_{\mathrm{host}} = 10^{12}\,\mathrm{M}_{\odot}$}
\end{subfigure}
\caption{Critical lines perturbed by dark matter subhalos, which are generated using the semi-analytical galaxy formation and evolution model, i.e. Galacticus, for different host halo masses.
\label{fig:critical lines}}
\end{figure*}

To achieve realistic simulations of FRB lensing systems, we implement noise through the following steps. Noise sources in each pixel conventionally include: read noise, background noise, and Poisson noise from the astrophysical source itself. Read noise and background noise levels are measured directly from blank regions of real observational data, while Poisson noise level is related to the effective exposure time in each pixel. Following standard observational practice, we generated eight dithered images and stacked them into a final composite image. The pixel scale is $0.13''$ before drizzling and $0.08''$ after drizzling. Here we assume $1200~\mathrm{s}\times8=9600~\mathrm{s}$ as the total exposure time. Please refer to \citep{Ding,2018arXiv180101506D} and \citep{Liao} for detailed simulation procedures. Fig.~\ref{fig:images} shows the simulated strong-lensing images for double‑image and quadruple‑image systems, where both dark matter perturbations and all noise sources have been taken into account. The differences among the panels demonstrate the effects of the lensing configuration and host-halo mass on the image morphology.

\begin{figure*}[htbp]
    \centering

    \begin{subfigure}{0.3\textwidth}
        \centering
        \includegraphics[width=\linewidth]{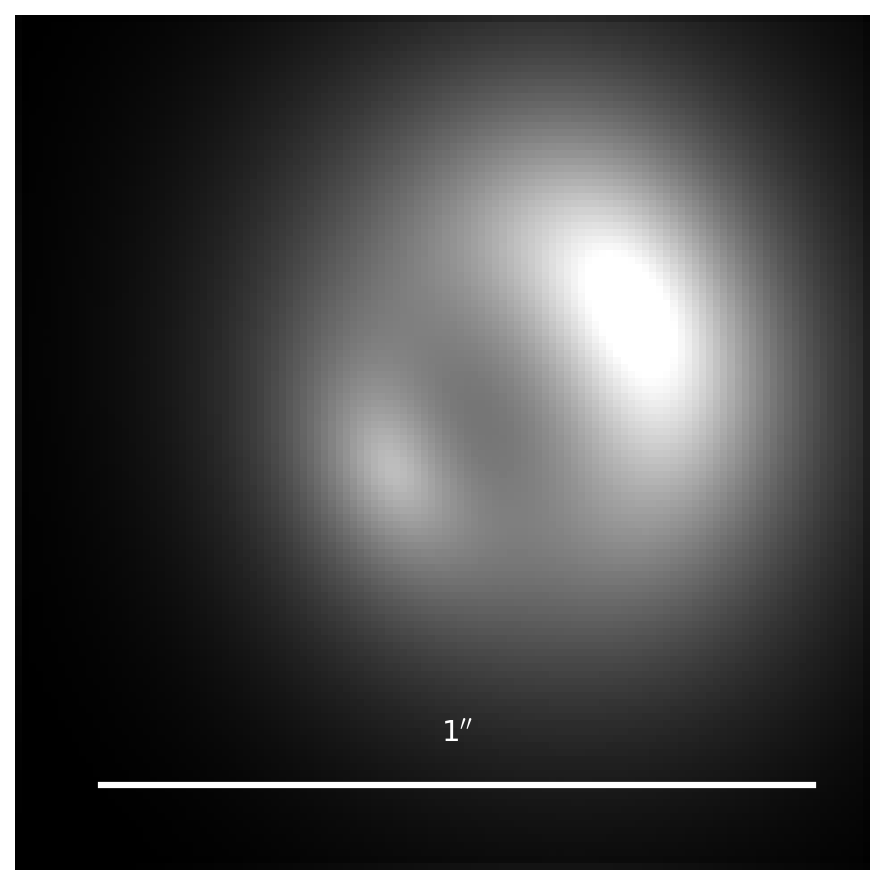}
        \caption{double-image, $10^{10}\,\mathrm{M}_{\odot}$}
    \end{subfigure}
    \hfill
    \begin{subfigure}{0.3\textwidth}
        \centering
        \includegraphics[width=\linewidth]{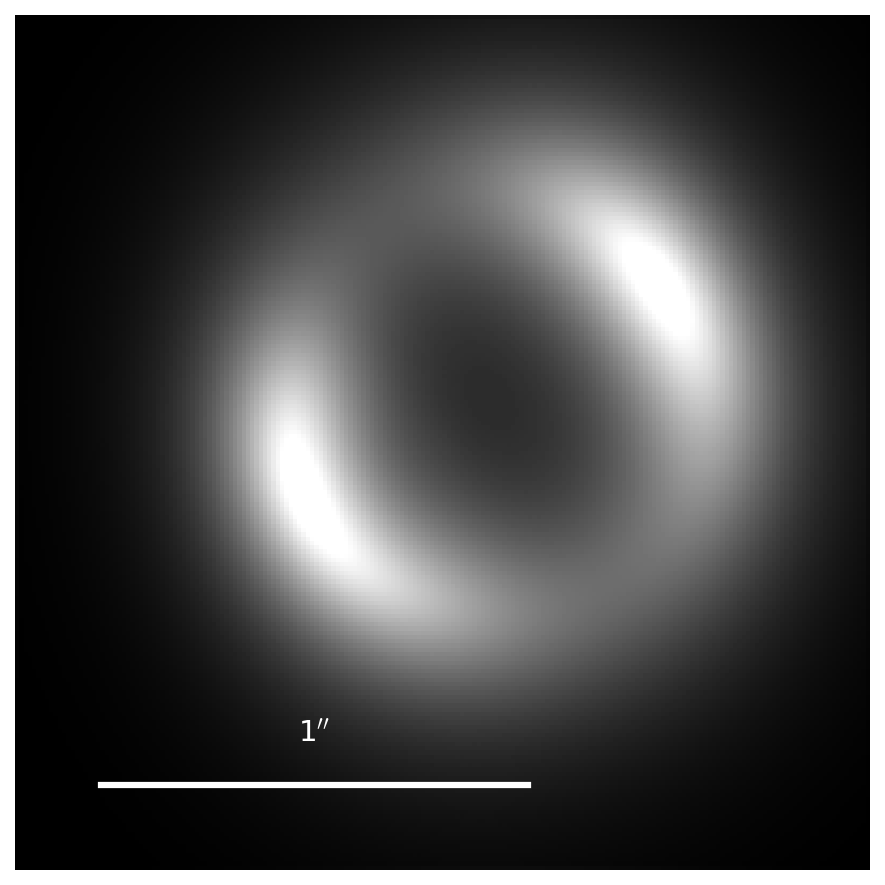}
        \caption{double-image, $10^{11}\,\mathrm{M}_{\odot}$}
    \end{subfigure}
    \hfill
    \begin{subfigure}{0.3\textwidth}
        \centering
        \includegraphics[width=\linewidth]{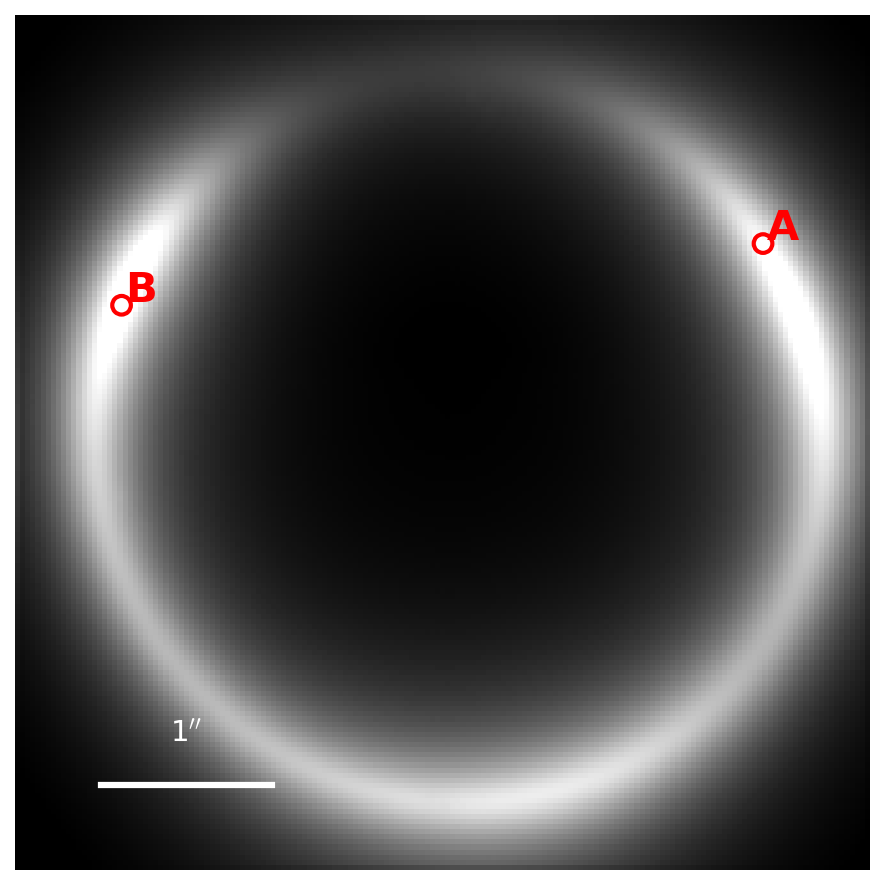}
        \caption{double-image, $10^{12}\,\mathrm{M}_{\odot}$}
    \end{subfigure}

    \vspace{0.1cm}

    \begin{subfigure}{0.3\textwidth}
        \centering
        \includegraphics[width=\linewidth]{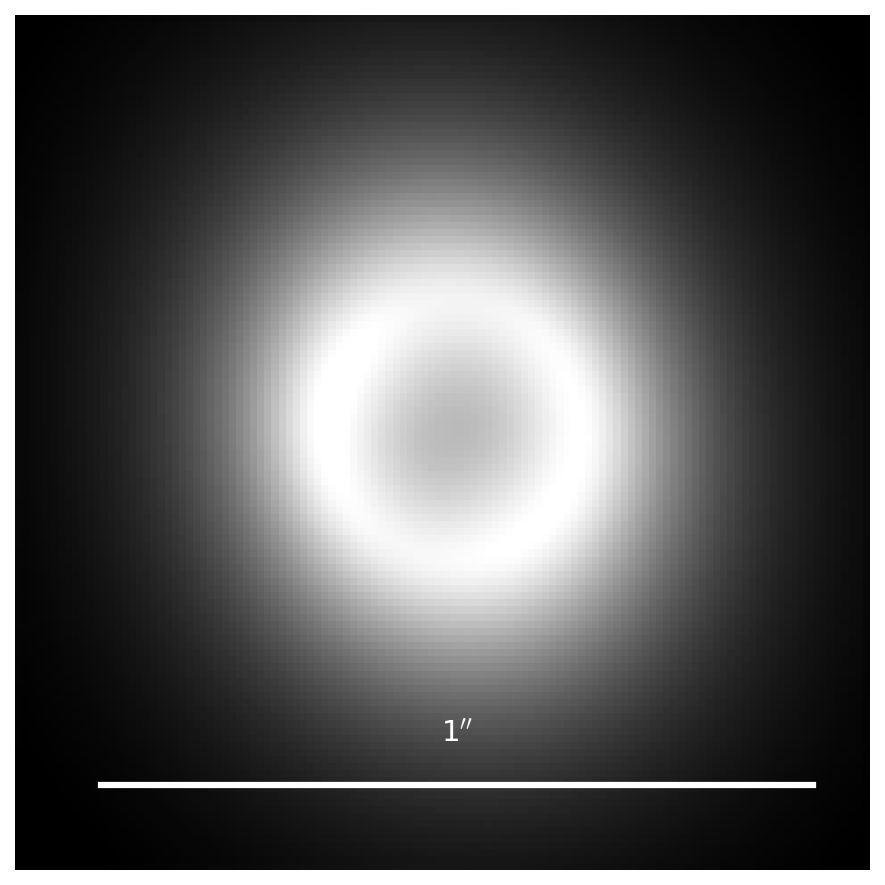}
        \caption{quadruple-image, $10^{10}\,\mathrm{M}_{\odot}$}
    \end{subfigure}
    \hfill
    \begin{subfigure}{0.3\textwidth}
        \centering
        \includegraphics[width=\linewidth]{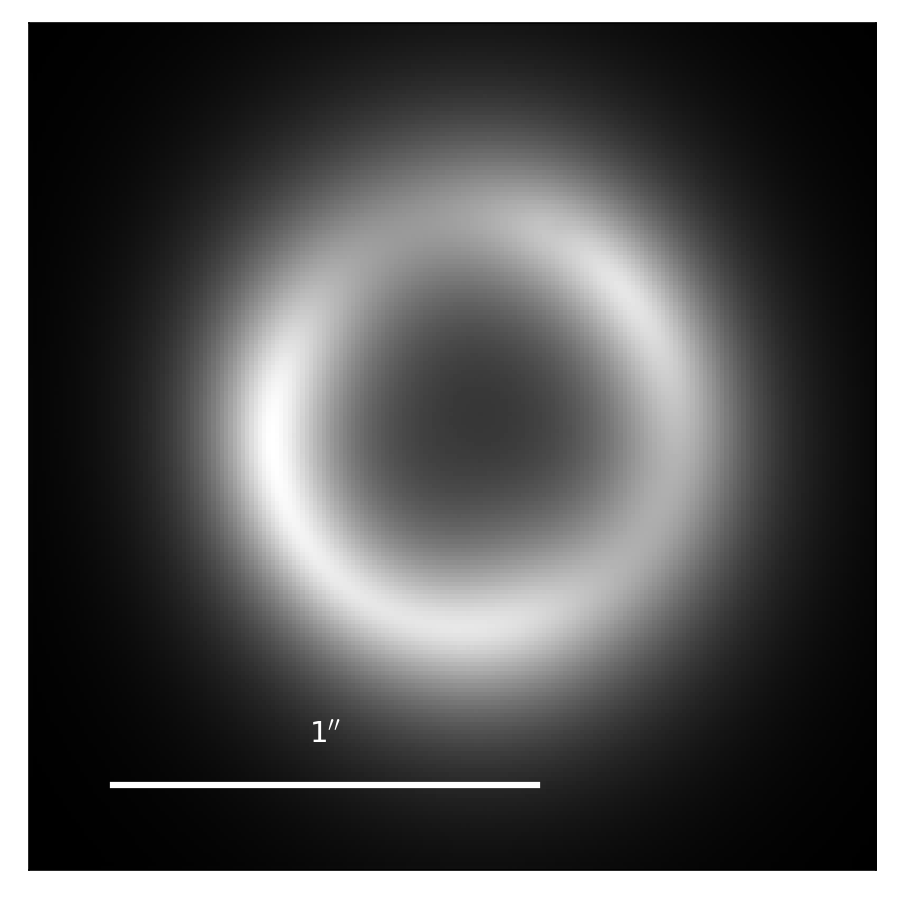}
        \caption{quadruple-image, $10^{11}\,\mathrm{M}_{\odot}$}
    \end{subfigure}
    \hfill
    \begin{subfigure}{0.3\textwidth}
        \centering
        \includegraphics[width=\linewidth]{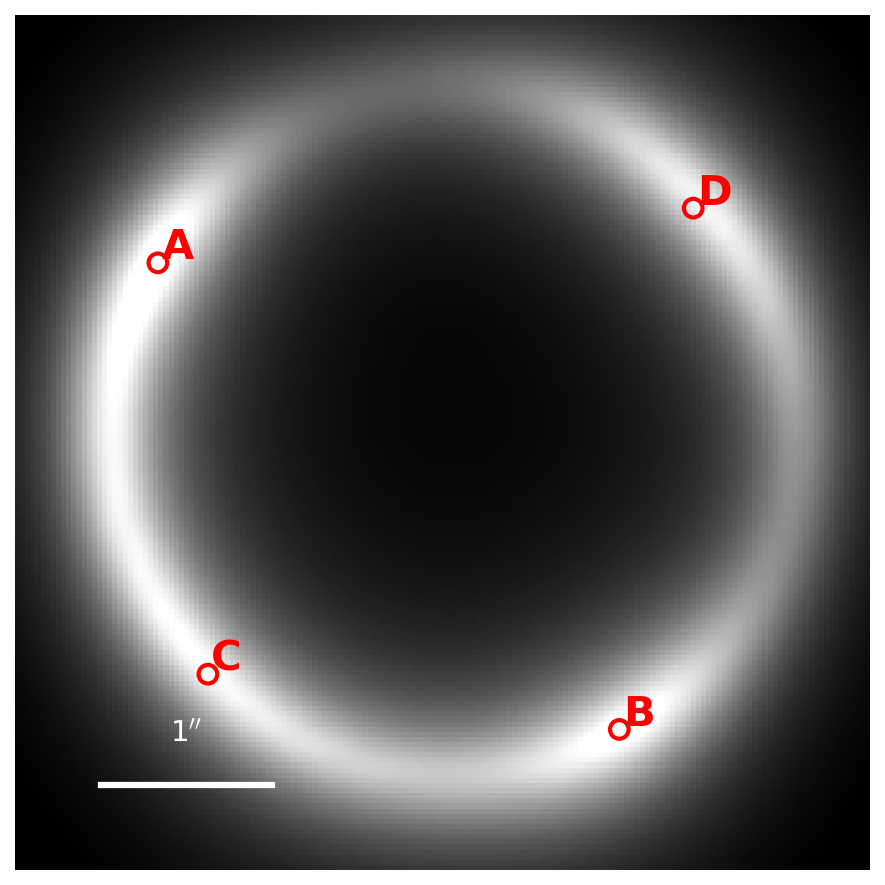}
        \caption{quadruple-image, $10^{12}\,\mathrm{M}_{\odot}$}
    \end{subfigure}

    \caption{Simulated host arc images for different configurations and lens halo masses with substructure perturbations and noises. Images on the upper row are double-image systems, while images on the lower row are quadruple-image systems. Meanwhile, images on the left, middle, and right columns are systems for host halos with the mass being $10^{10}~\mathrm{M}_{\odot}$, $10^{11}~\mathrm{M}_{\odot}$, and $10^{12}~\mathrm{M}_{\odot}$, respectively.
    \label{fig:images}}
\end{figure*}

\section{results} \label{sec:results}

In our following analysis, we quantify the levels of several key uncertainties, i.e. $\sigma_{\mathrm{dm}}$, $\sigma_{\mathrm{obs}}$, and $\sigma_{\mathrm{arc}}$, to estimate the ability of lensed FRB systems to probe the substructures in lens galaxies for both fiducial double-image and quadruple-image systems. For the other two budgets, $\sigma_{\mathrm{LOS}}$ and $\sigma_{\mathrm{cosm}}$, we set them to 2\% and 1\%, respectively. These have been well estimated from weighted galaxy counts~\citep{2017MNRAS.467.4220R}.

\subsection{\texorpdfstring{$\sigma_{\mathrm{dm}}$}{sigma\_dm}}
For each host-halo mass, we consider 1000 independent lensing realizations, each corresponding to one of the 1000 Galacticus merger-tree realizations described in Section 3.1. For each realization, we calculate the time delays between all image pairs (labeled A, B, C, D in Fig.~\ref{fig:images}). Next, we obtain the corresponding time-delay distributions across all realizations and use their standard deviations as $\sigma_{\mathrm{dm}}$. Results are shown in Fig.~\ref{fig:combined_dm}.

In addition, dark matter subhalos also perturb the positions of lensed images. The resulting distributions are shown in Fig.~\ref{fig:positions}. We find that $\Delta x$ and $\Delta y$ exhibit different dispersions, reflecting an anisotropic response of the lens mapping. This arises from the asymmetric lens geometry and the different local magnification tensors at the image positions.

\begin{figure*}[htbp]
\centering

\begin{subfigure}{0.32\textwidth}
    \includegraphics[width=\linewidth]{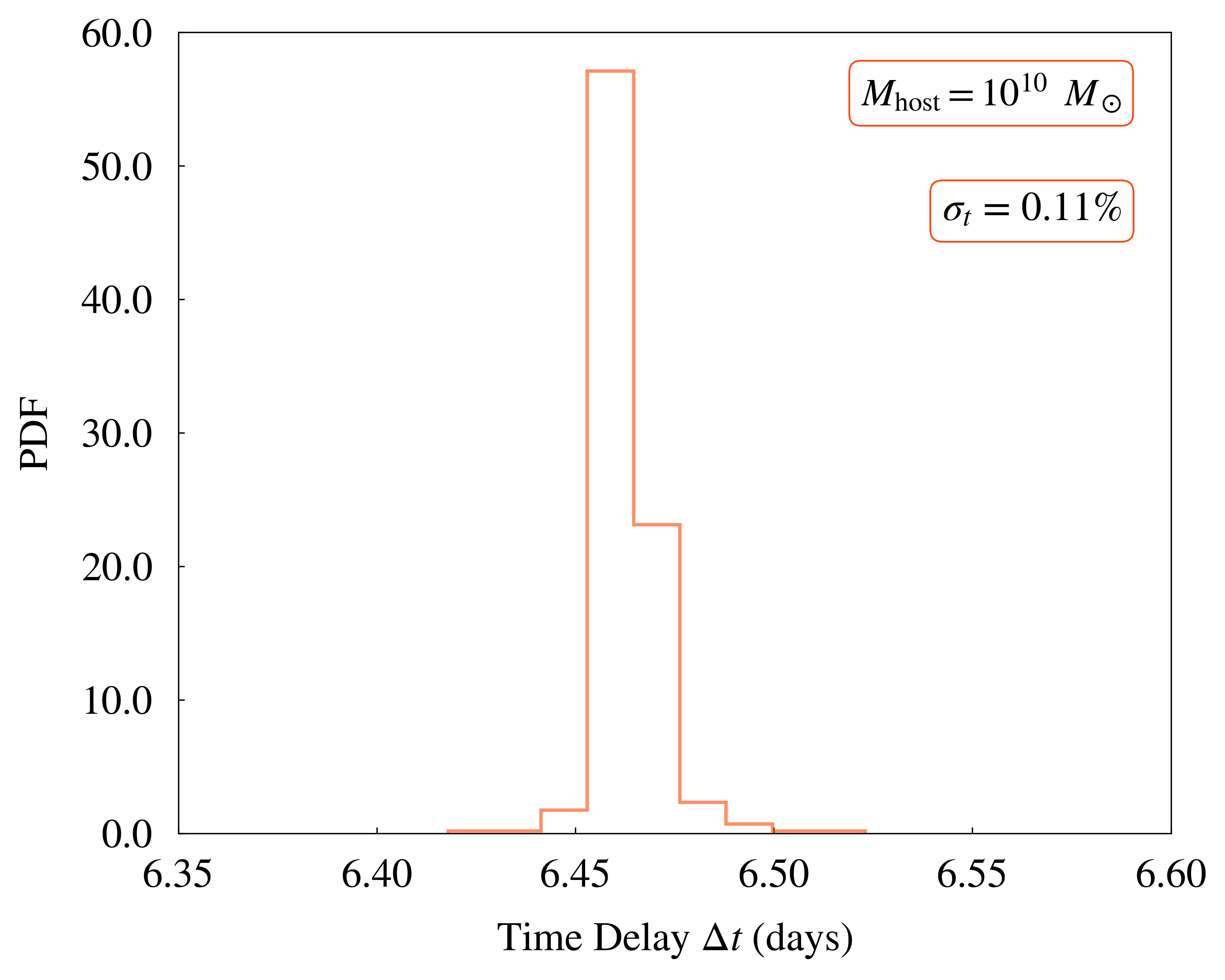}
\end{subfigure}
\begin{subfigure}{0.32\textwidth}
    \includegraphics[width=\linewidth]{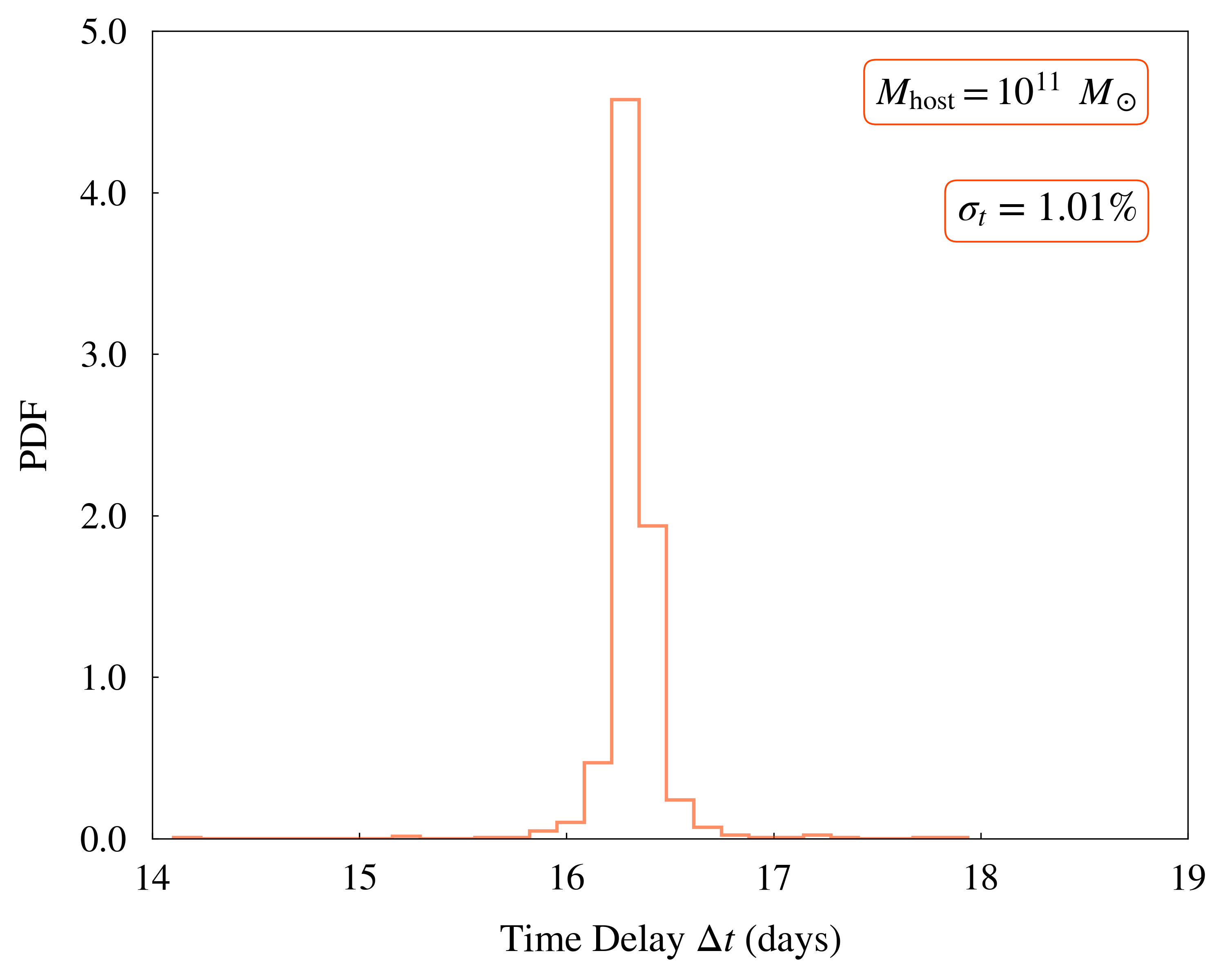}
\end{subfigure}
\begin{subfigure}{0.32\textwidth}
    \includegraphics[width=\linewidth]{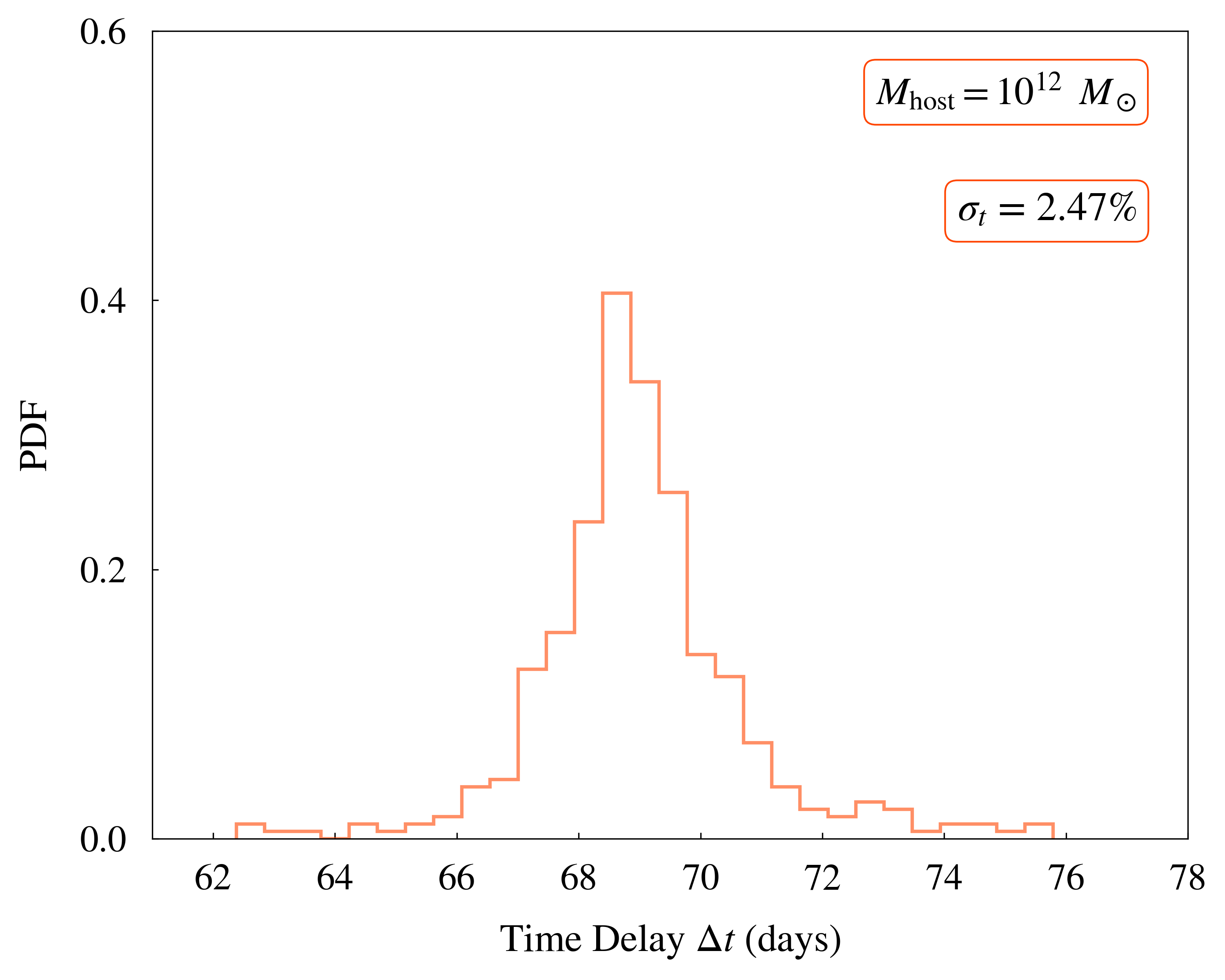}
\end{subfigure}

\vspace{0.4cm}

\begin{subfigure}{0.32\textwidth}
    \includegraphics[width=\linewidth]{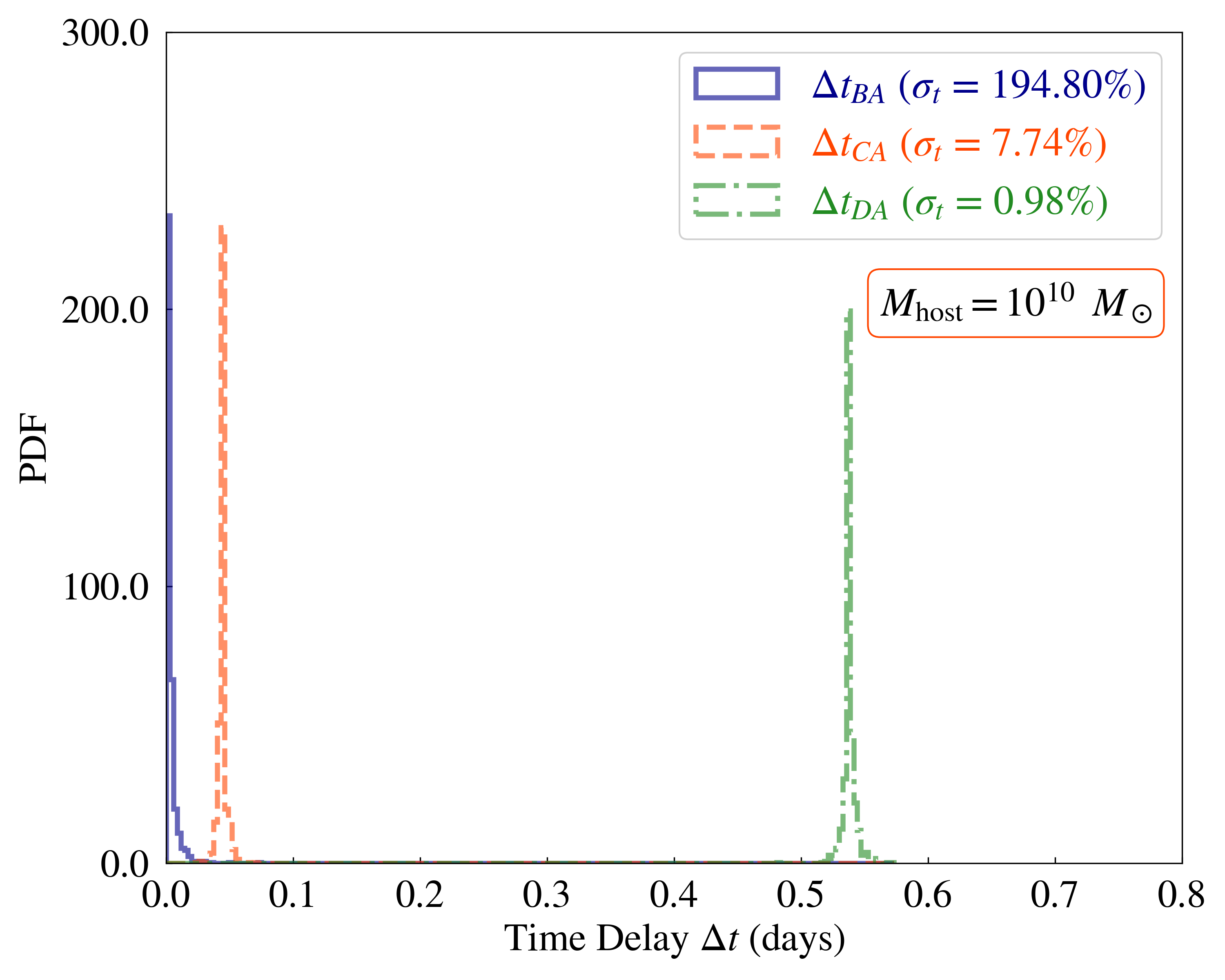}
\end{subfigure}
\begin{subfigure}{0.32\textwidth}
    \includegraphics[width=\linewidth]{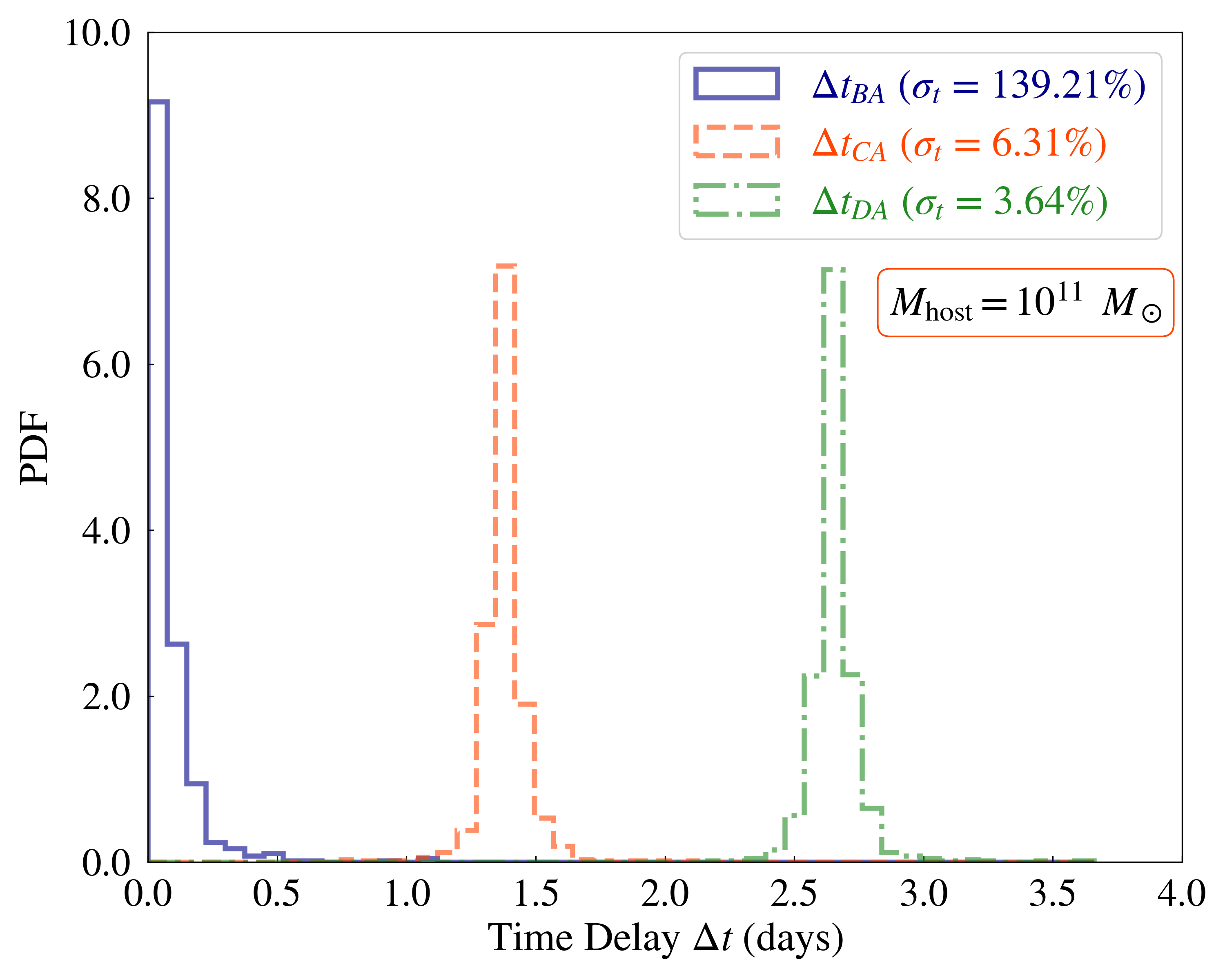}
\end{subfigure}
\begin{subfigure}{0.32\textwidth}
    \includegraphics[width=\linewidth]{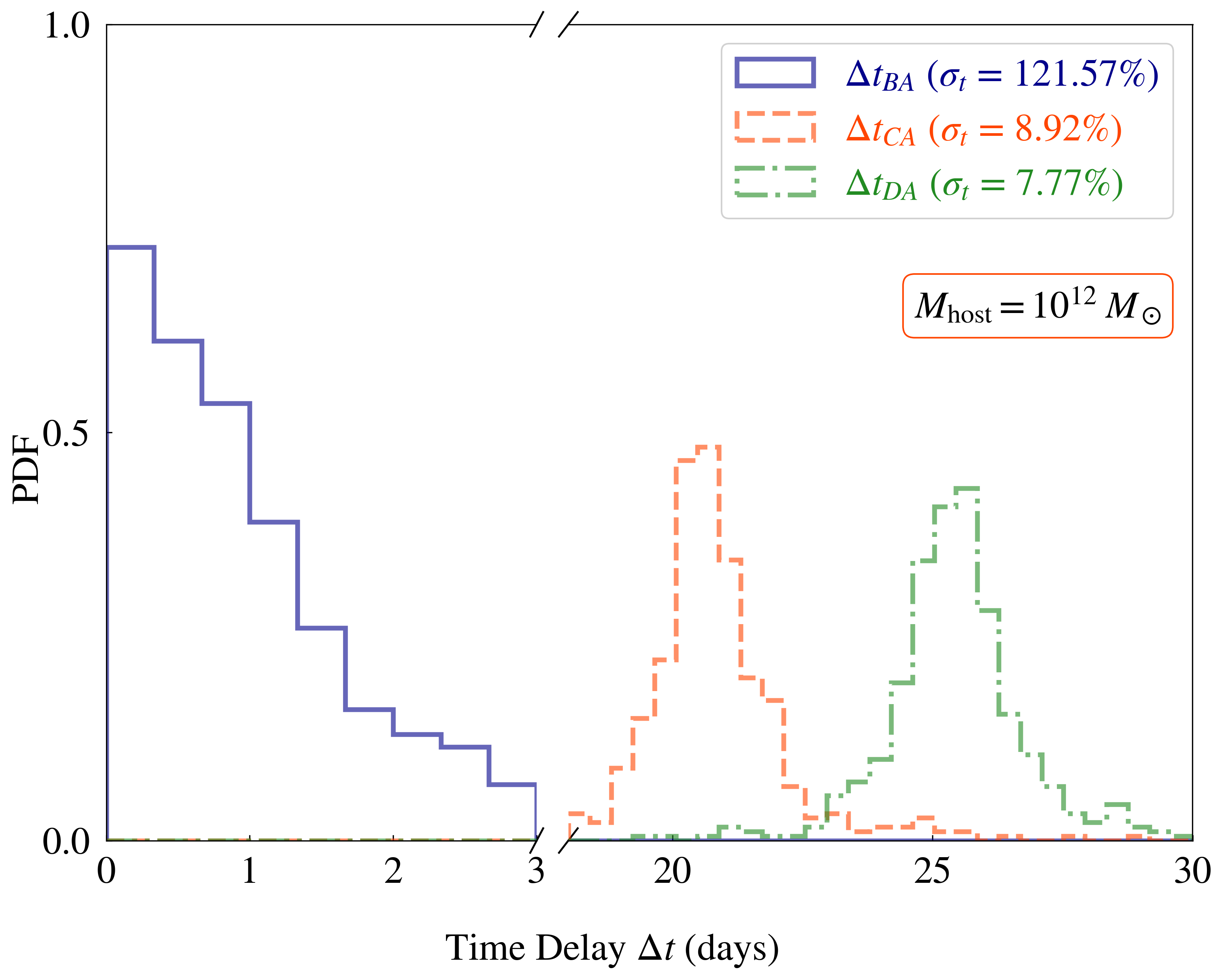}
\end{subfigure}

\caption{Uncertainty results of time delay due to dark matter substructure perturbations, $\sigma_{\text{dm,td}}$, when different configurations and host halo masses are considered. Results on the upper row are double-image systems, while results on the lower row are quadruple-image systems. In addition, results on the left, middle, and right columns are systems for host halos with the mass being $10^{10}~\mathrm{M}_{\odot}$, $10^{11}~\mathrm{M}_{\odot}$, and $10^{12}~\mathrm{M}_{\odot}$, respectively.}
\label{fig:combined_dm}
\end{figure*}

\begin{figure*}[htbp]
\centering
\begin{subfigure}{0.32\textwidth}
    \includegraphics[width=\linewidth]{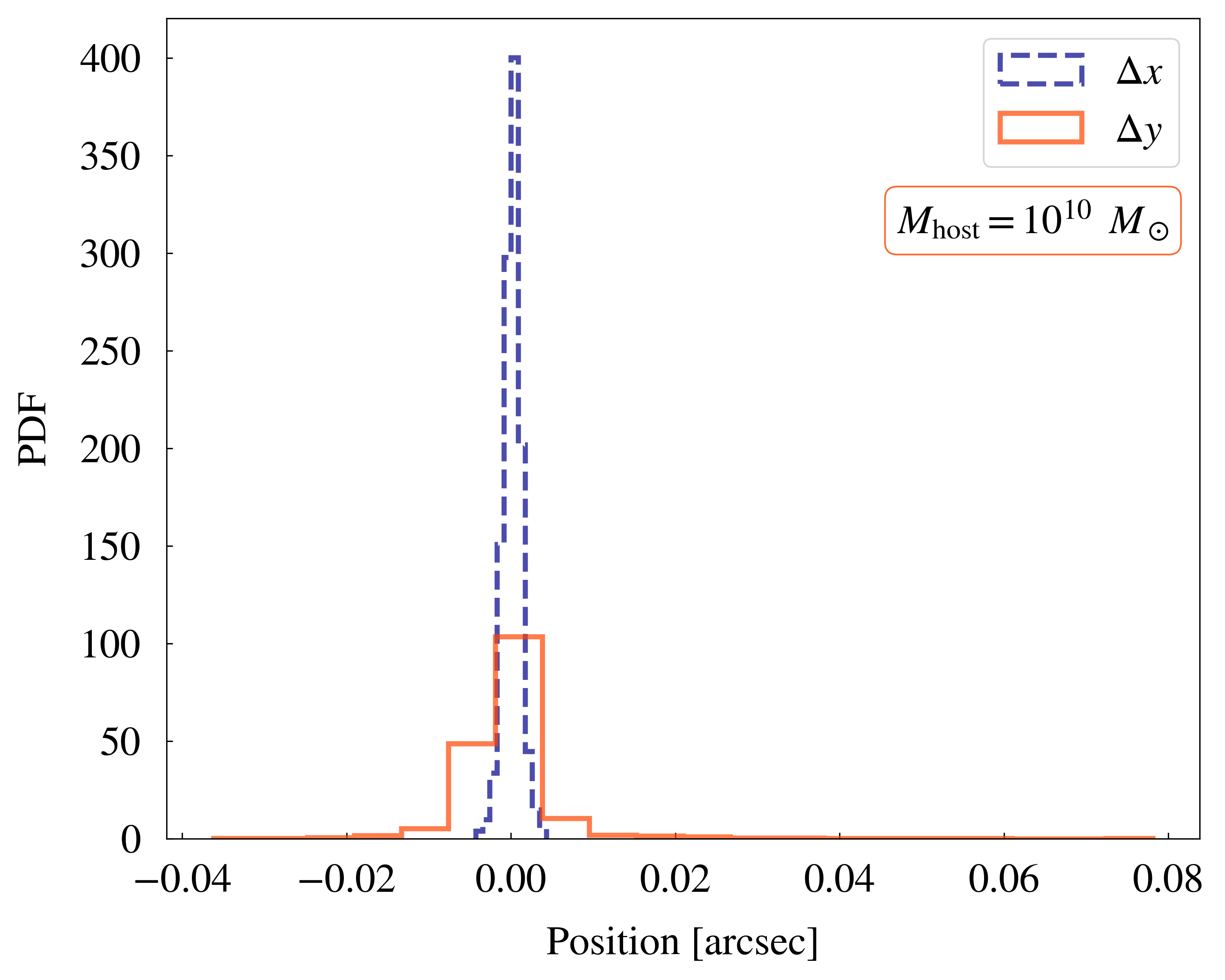}
    \caption{}
\end{subfigure}
\begin{subfigure}{0.32\textwidth}
    \includegraphics[width=\linewidth]{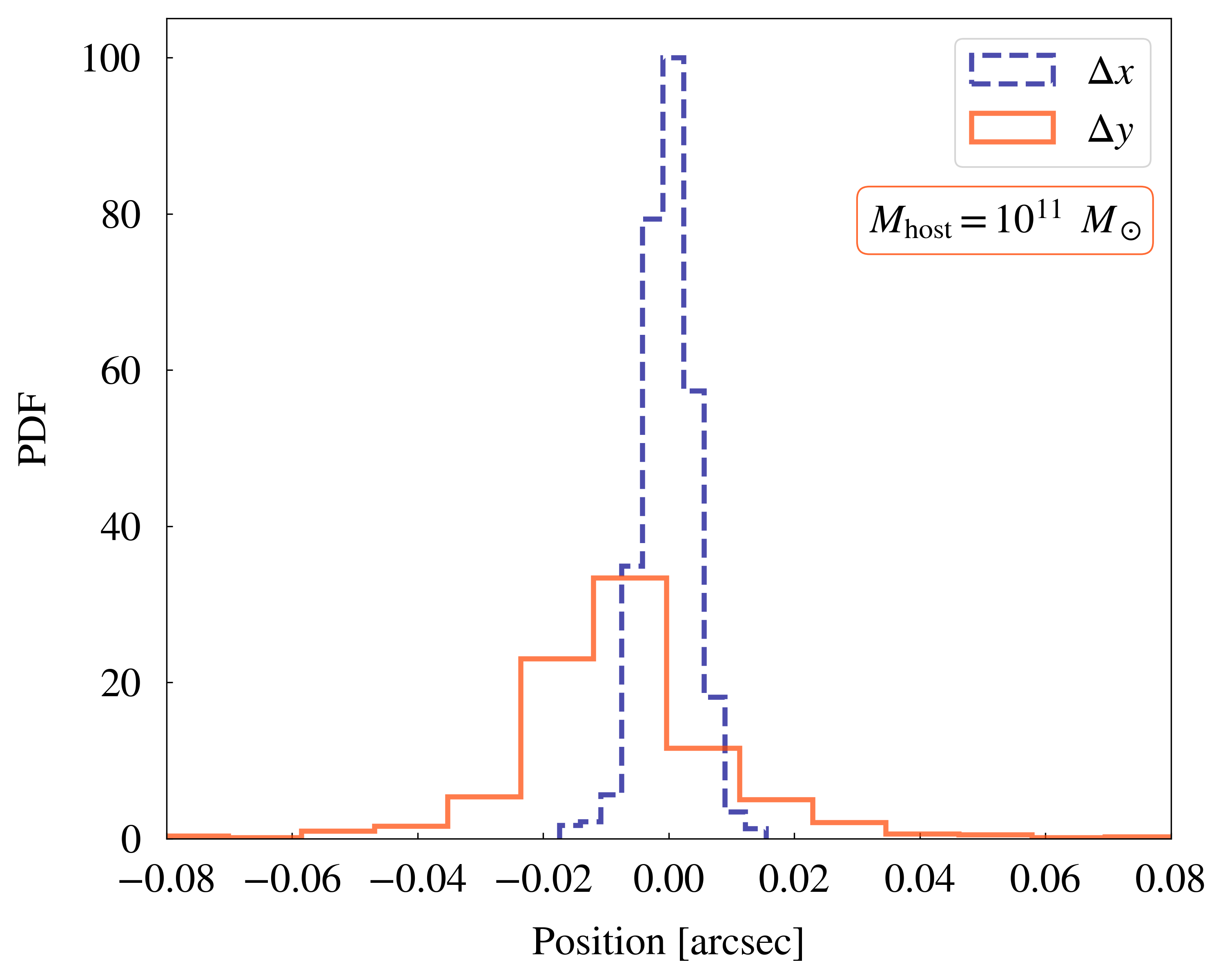}
    \caption{}
\end{subfigure}
\begin{subfigure}{0.32\textwidth}
    \includegraphics[width=\linewidth]{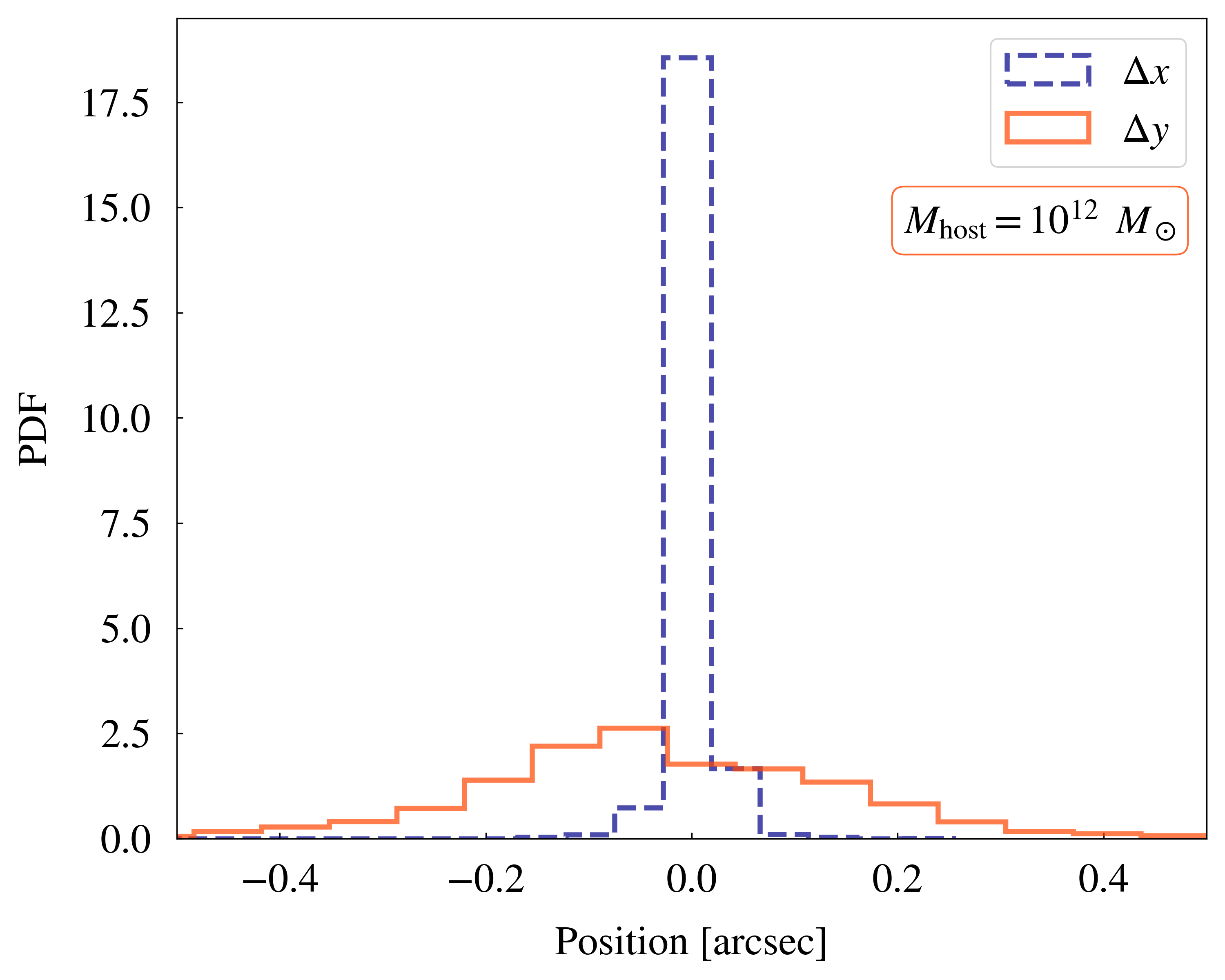}
    \caption{}
\end{subfigure}
\caption{The distance perturbations in the $x$ and $y$ coordinates of image B relative to image A in double-image systems when different masses for host halos are considered.
\label{fig:positions}}
\end{figure*}

\subsection{\texorpdfstring{$\sigma_{\mathrm{obs}}$}{sigma\_{obs}}}

As mentioned earlier, $\sigma_{\text{obs}}$ represents the comprehensive observational uncertainty arising from pixel intensity, central velocity dispersion, and point image positions, which can be interpreted as the uncertainty associated with the smooth lens model. To determine $\sigma_{\text{obs}}$, as suggested in~\citep{Liao}, we utilize a power-law model with the radial density profile $\rho(r) \propto r^{-\gamma}$ plus external shear. The model has 17 free parameters, comprising: position (2), lens position (2), lens model parameters (6), and host galaxy parameters (7). These model parameters satisfy the posterior probability distribution:

\begin{equation}
    P\left(\boldsymbol\xi\mid\boldsymbol{I},\sigma_{v},\boldsymbol{\theta}\right) \propto P\left(\boldsymbol{I},\sigma_{v},\boldsymbol{\theta} \mid \boldsymbol\xi\right) P(\boldsymbol\xi),
\end{equation}
where $\boldsymbol{I}$ denotes the pixel intensity of the lensed arcs, and $\boldsymbol{\theta}$ represents the point image positions. We perform 300 realizations by adding different noise instances to the observations. Finally, we calculate the time delays and their standard deviation based on the best-fitting smooth lens model. Results are shown in Fig.~\ref{fig:combined_obs}.

\begin{figure*}[htbp]
\centering

\begin{subfigure}{0.32\textwidth}
    \includegraphics[width=\linewidth]{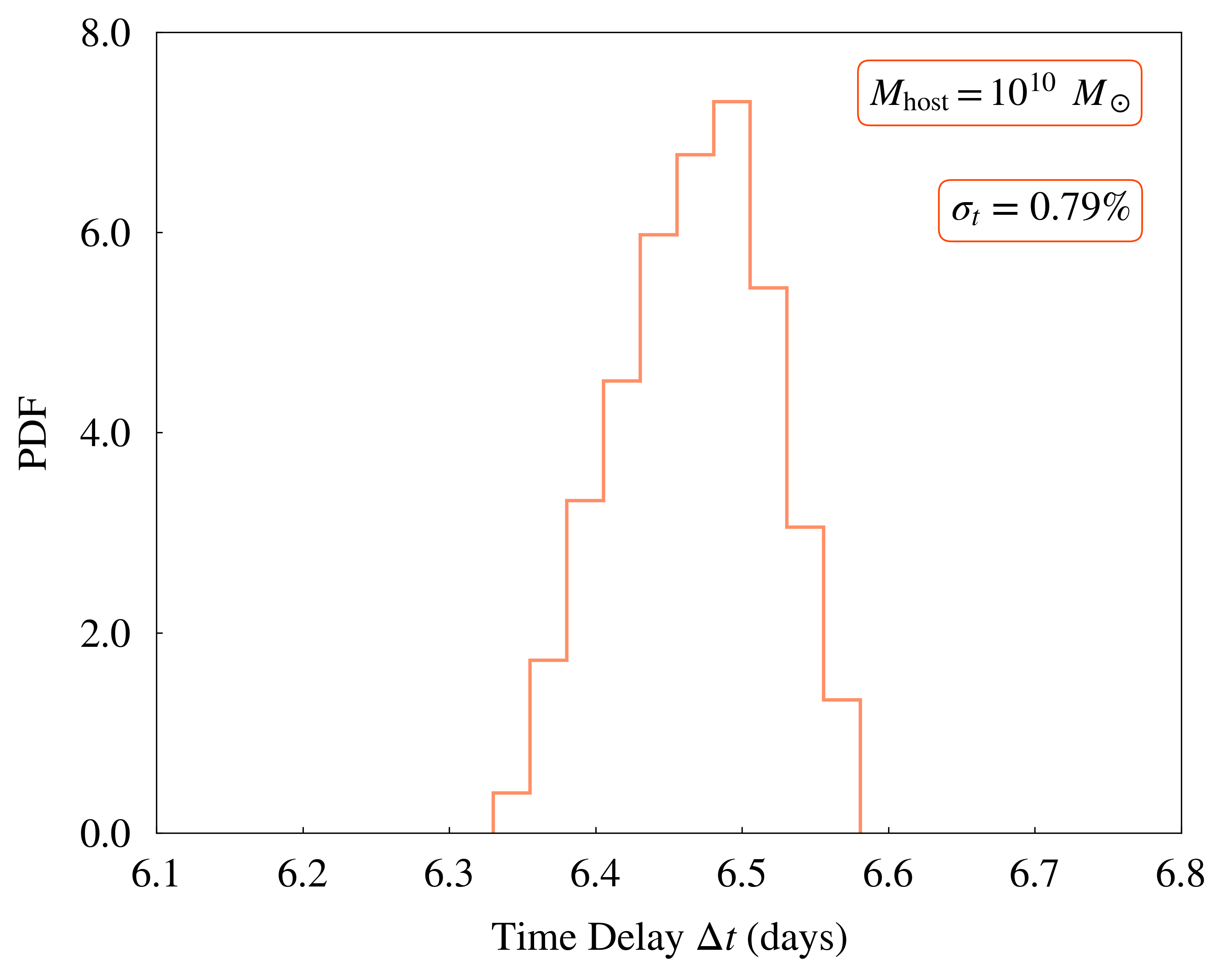}
\end{subfigure}
\begin{subfigure}{0.32\textwidth}
    \includegraphics[width=\linewidth]{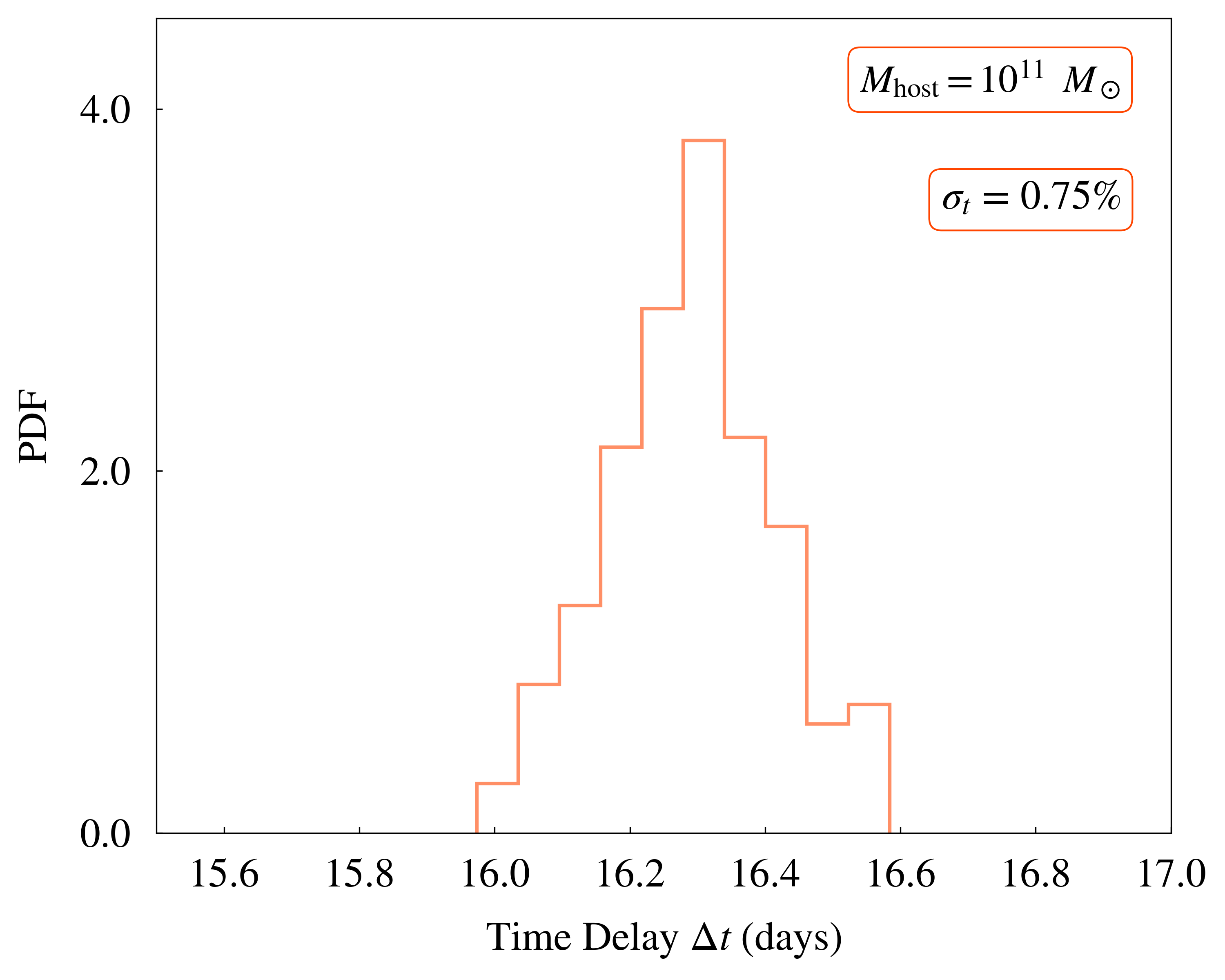}
\end{subfigure}
\begin{subfigure}{0.32\textwidth}
    \includegraphics[width=\linewidth]{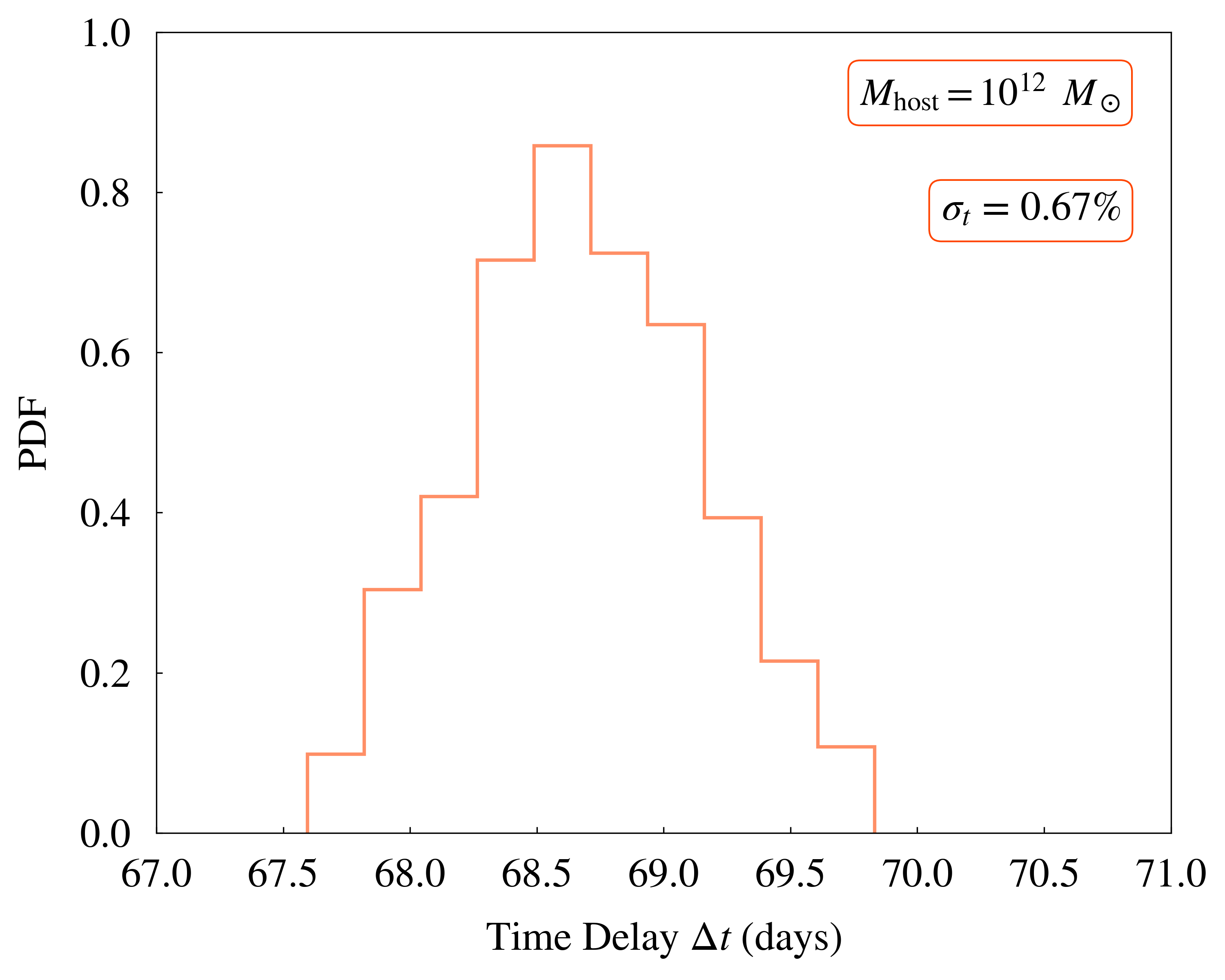}
\end{subfigure}

\vspace{0.4cm}

\begin{subfigure}{0.32\textwidth}
    \includegraphics[width=\linewidth]{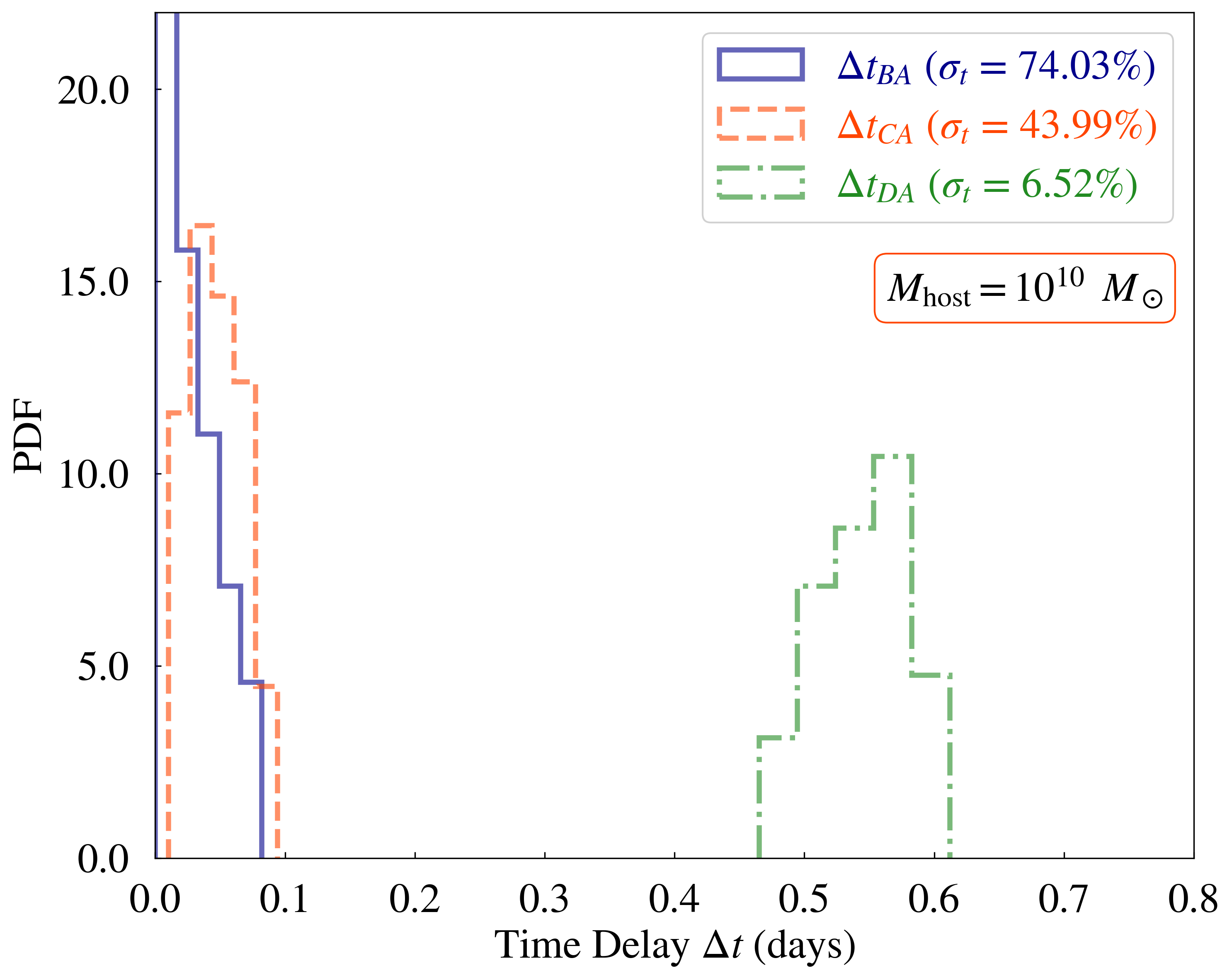}
\end{subfigure}
\begin{subfigure}{0.32\textwidth}
    \includegraphics[width=\linewidth]{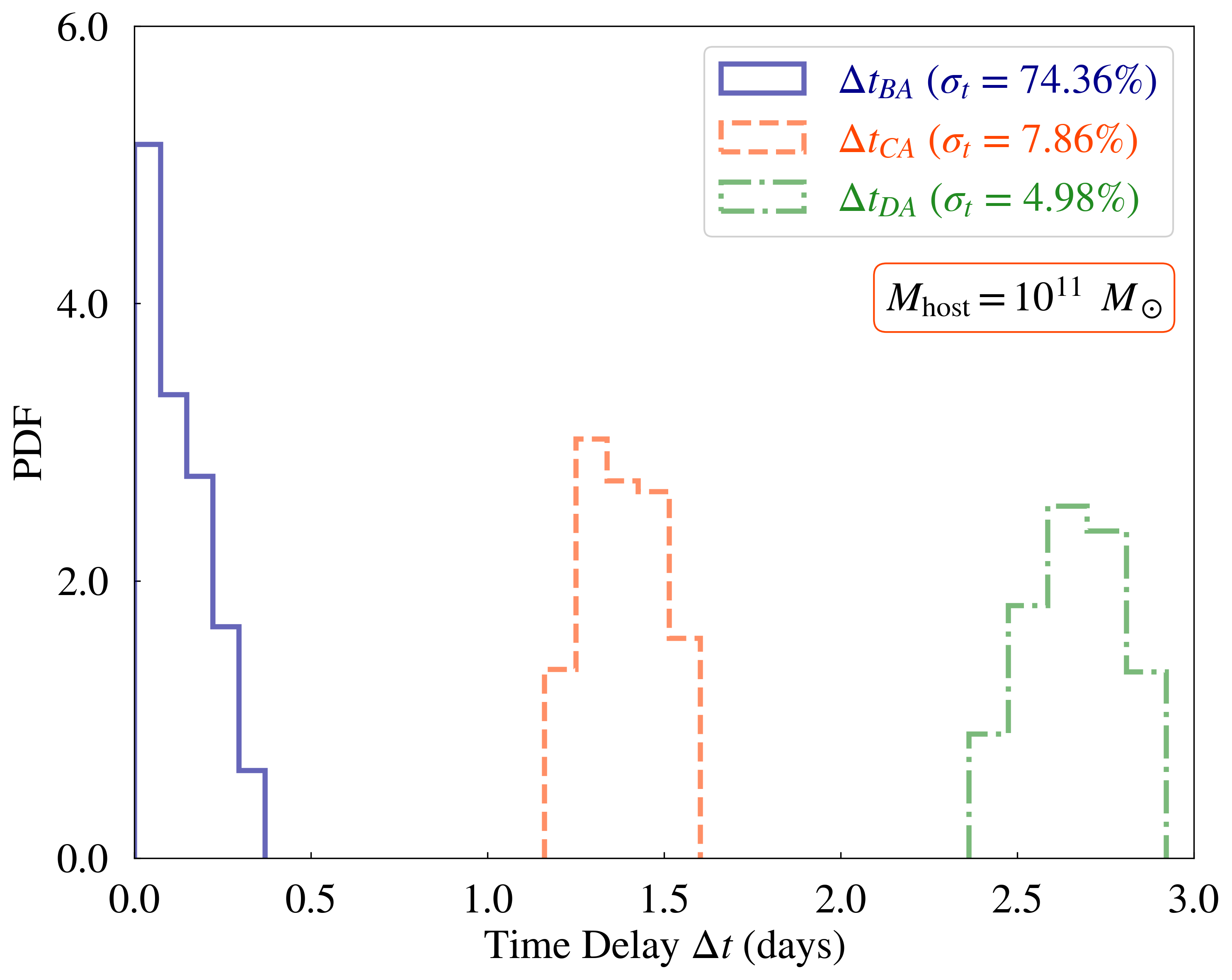}
\end{subfigure}
\begin{subfigure}{0.32\textwidth}
    \includegraphics[width=\linewidth]{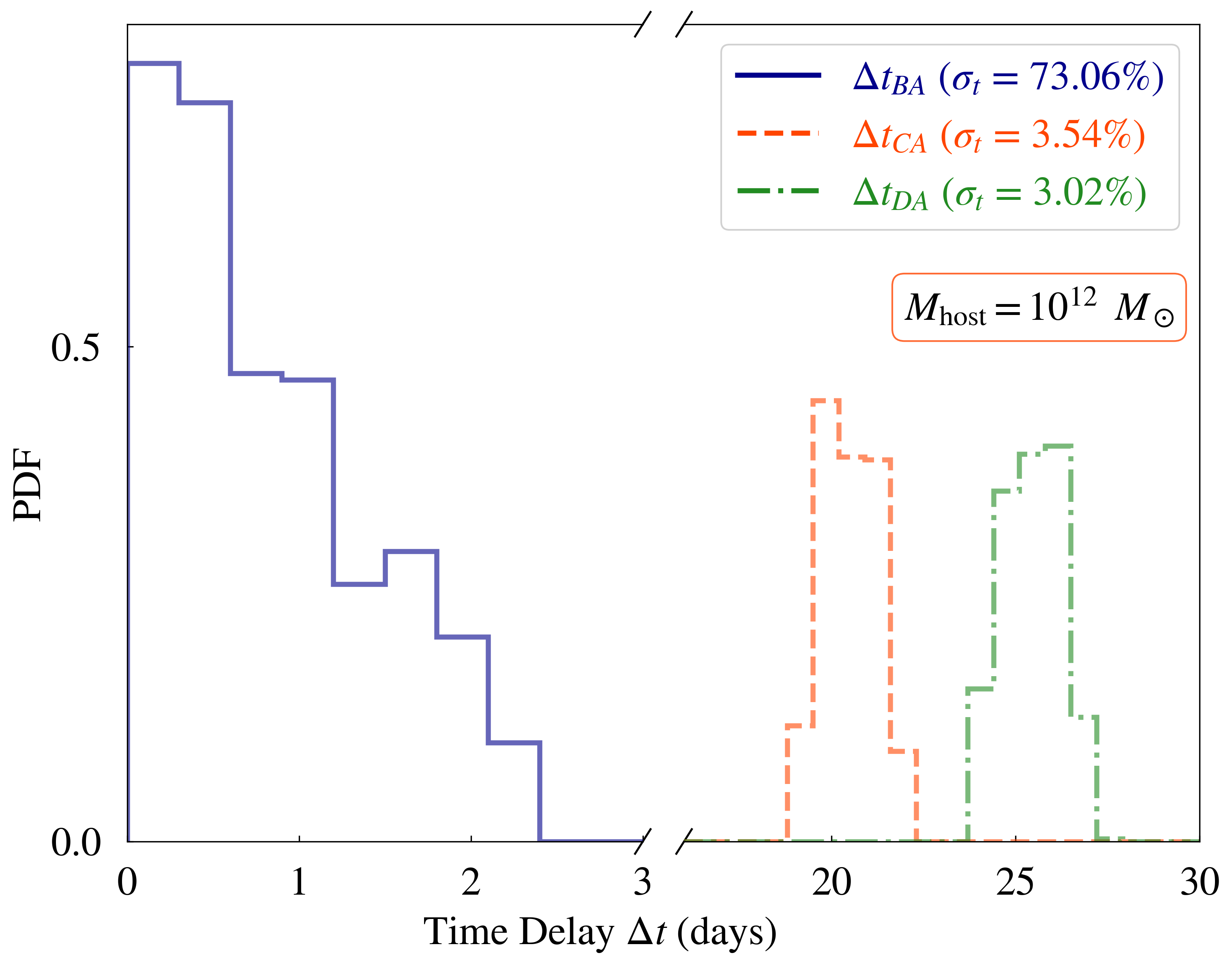}
\end{subfigure}

\caption{
Uncertainty results from fitting the smooth lens model to observations of images or arcs, $\sigma_{\text{obs}}$, when different configurations and host halo masses are considered. Results on the upper row are double-image systems, while results on the lower row are quadruple-image systems. In addition, results on the left, middle, and right columns are systems for host halos with the mass being $10^{10}~\mathrm{M}_{\odot}$, $10^{11}~\mathrm{M}_{\odot}$, and $10^{12}~\mathrm{M}_{\odot}$, respectively.
}
\label{fig:combined_obs}
\end{figure*}

\subsection{\texorpdfstring{$\sigma_{\mathrm{arc}}$}{sigma\_arc}}
As mentioned earlier, $\sigma_{\text{arc}}$ represents the perturbation of the images (arcs) caused by dark matter subhalos. Since $\sigma_{\text{arc}}$ cannot be directly obtained from observations alone, we first consider lens systems that include subhalos and then add observational noise to obtain $\sigma_{\text{merge}}$. Thus, the resulting uncertainty $\sigma_{\text{merge}}$ incorporates both $\sigma_{\text{obs}}$ and $\sigma_{\text{arc}}$. Using the relation $\sigma_{\text{arc}}^{2} = \sigma_{\text{merge}}^{2} - \sigma_{\text{obs}}^{2}$, we can subsequently derive $\sigma_{\text{arc}}$. Figure~\ref{fig:combined_merge} presents the histogram of $\sigma_{\text{merge}}$ obtained from our analysis.

\begin{figure*}[htbp]
\centering

\begin{subfigure}{0.32\textwidth}
    \includegraphics[width=\linewidth]{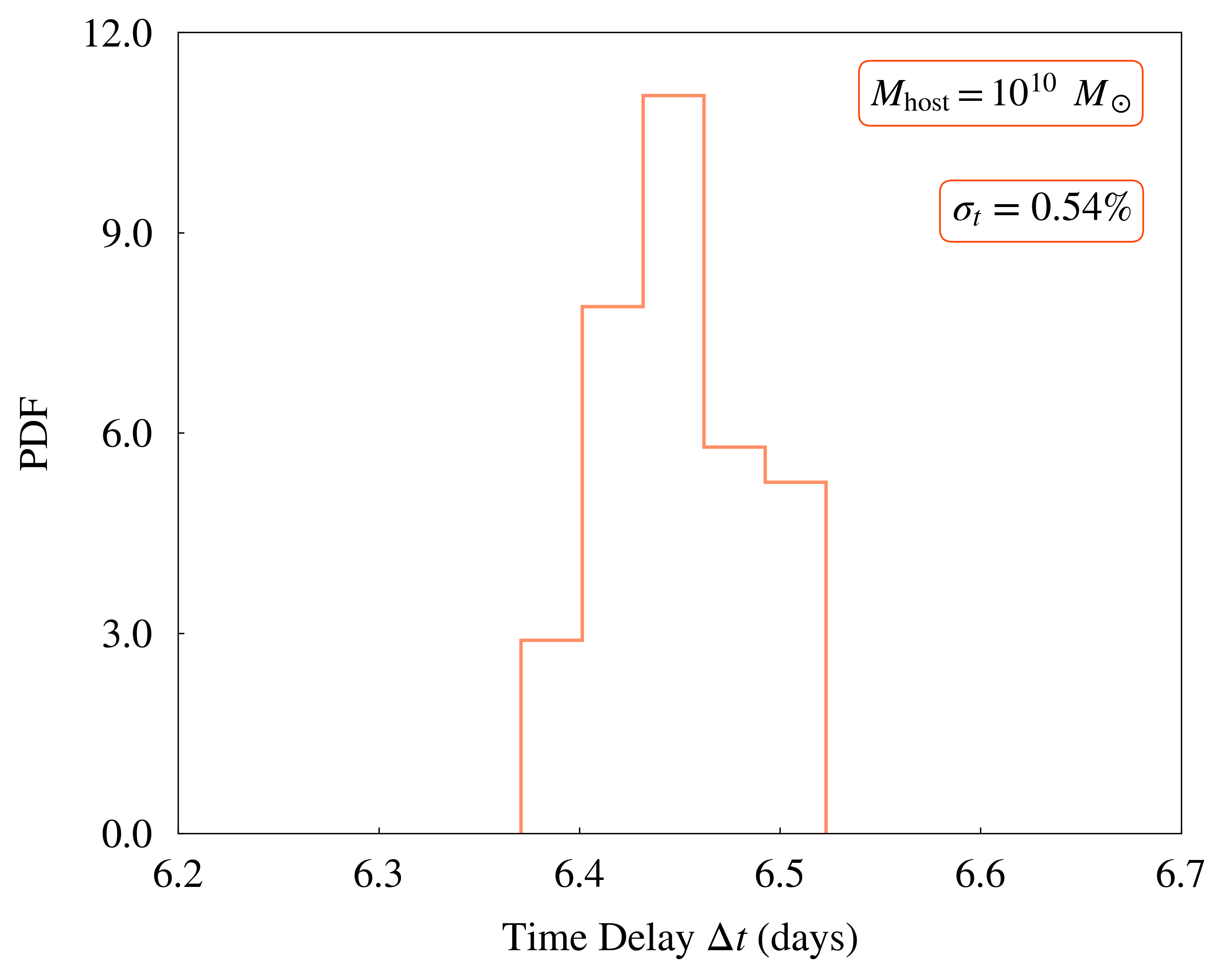}
\end{subfigure}
\begin{subfigure}{0.32\textwidth}
    \includegraphics[width=\linewidth]{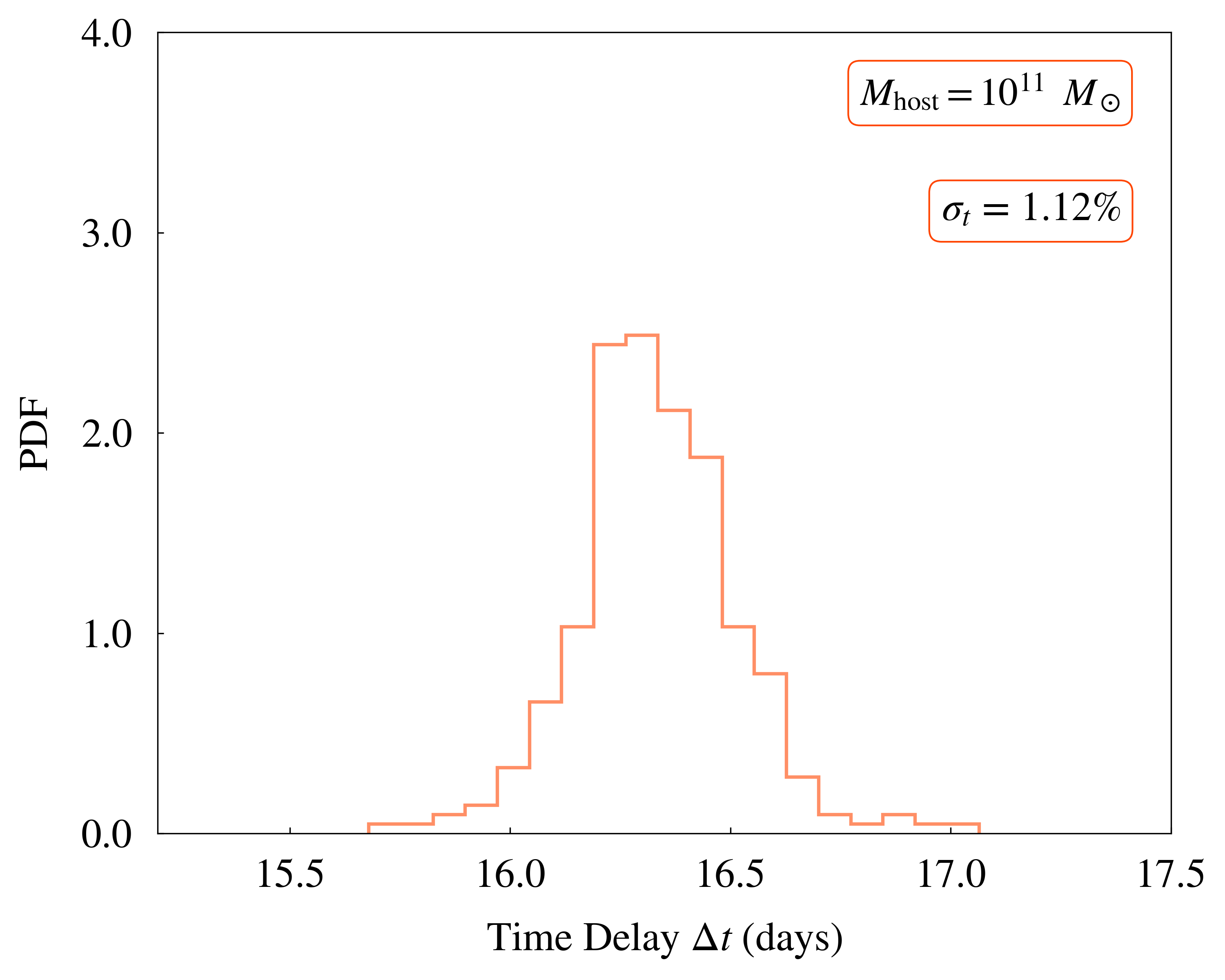}
\end{subfigure}
\begin{subfigure}{0.32\textwidth}
    \includegraphics[width=\linewidth]{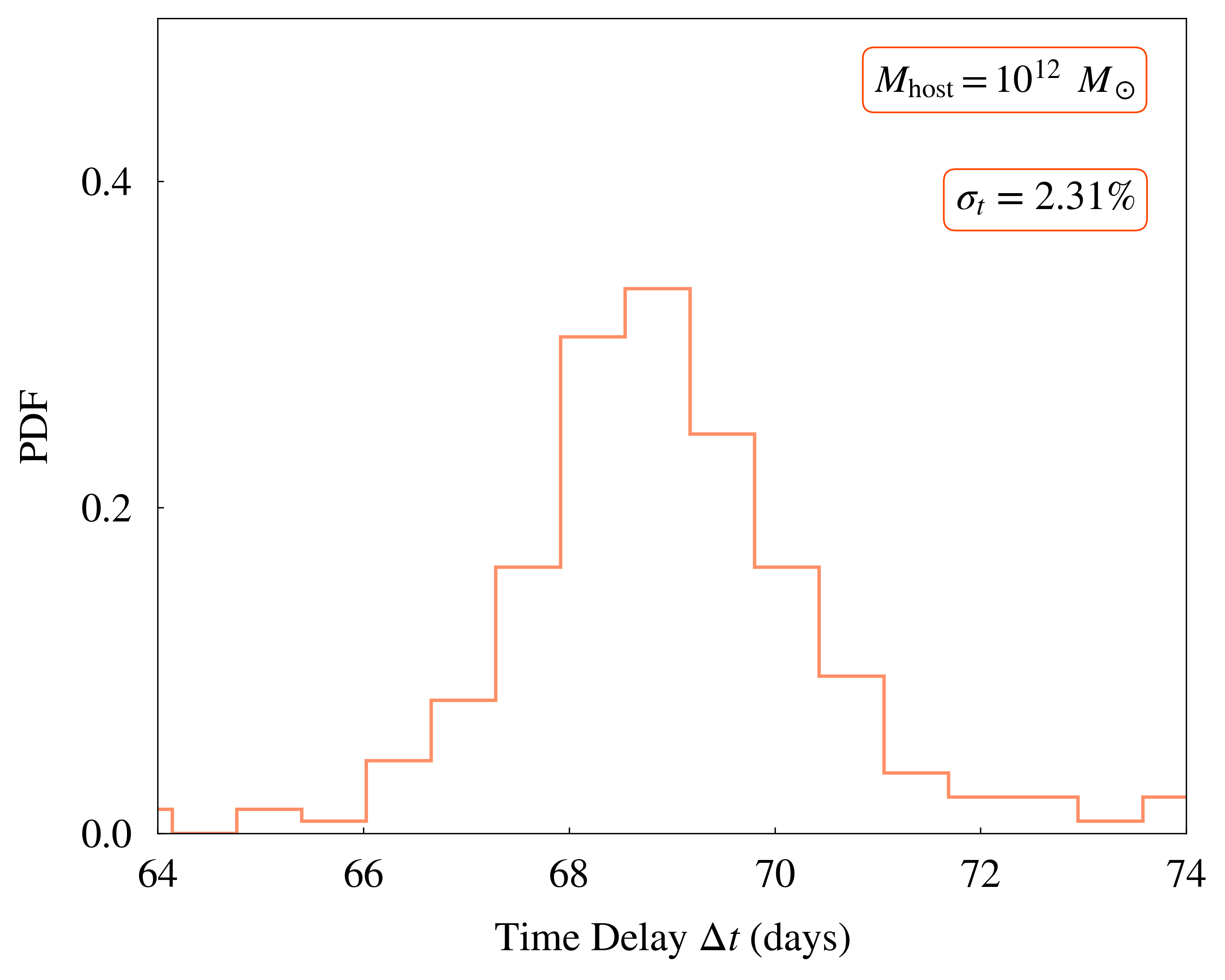}
\end{subfigure}

\vspace{0.4cm}

\begin{subfigure}{0.31\textwidth}
    \includegraphics[width=\linewidth]{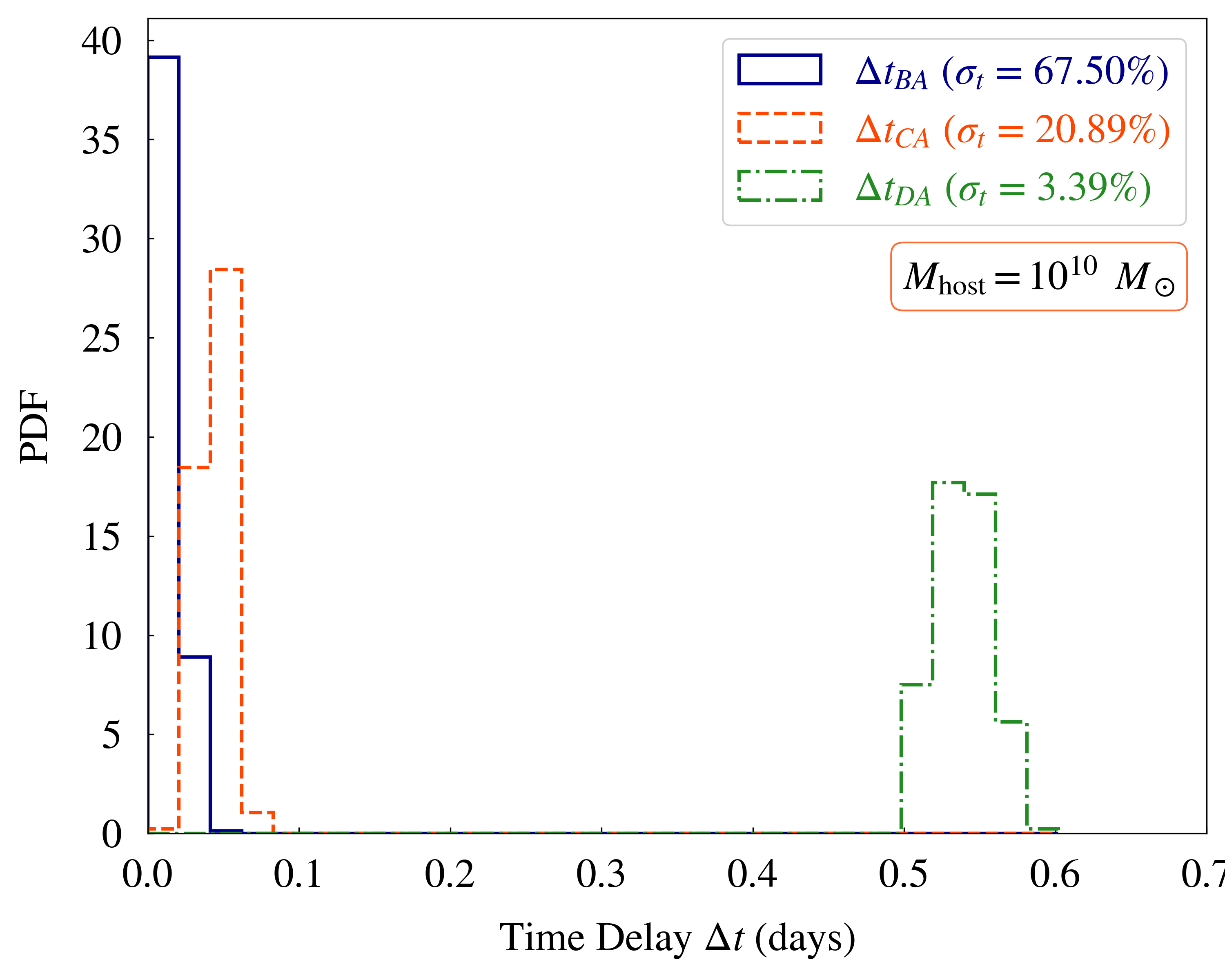}
\end{subfigure}
\begin{subfigure}{0.31\textwidth}
    \includegraphics[width=\linewidth]{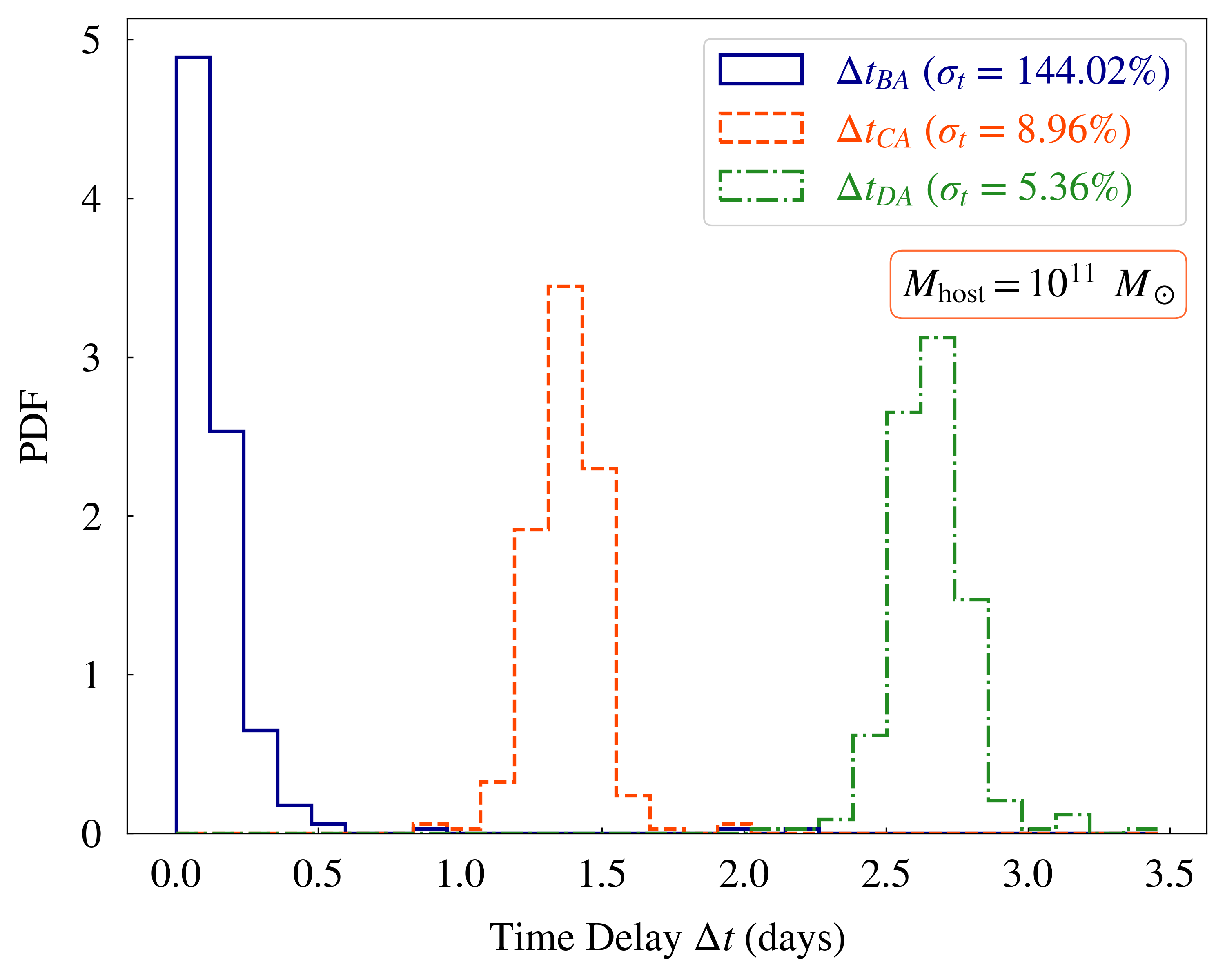}
\end{subfigure}
\begin{subfigure}{0.31\textwidth}
    \includegraphics[width=\linewidth]{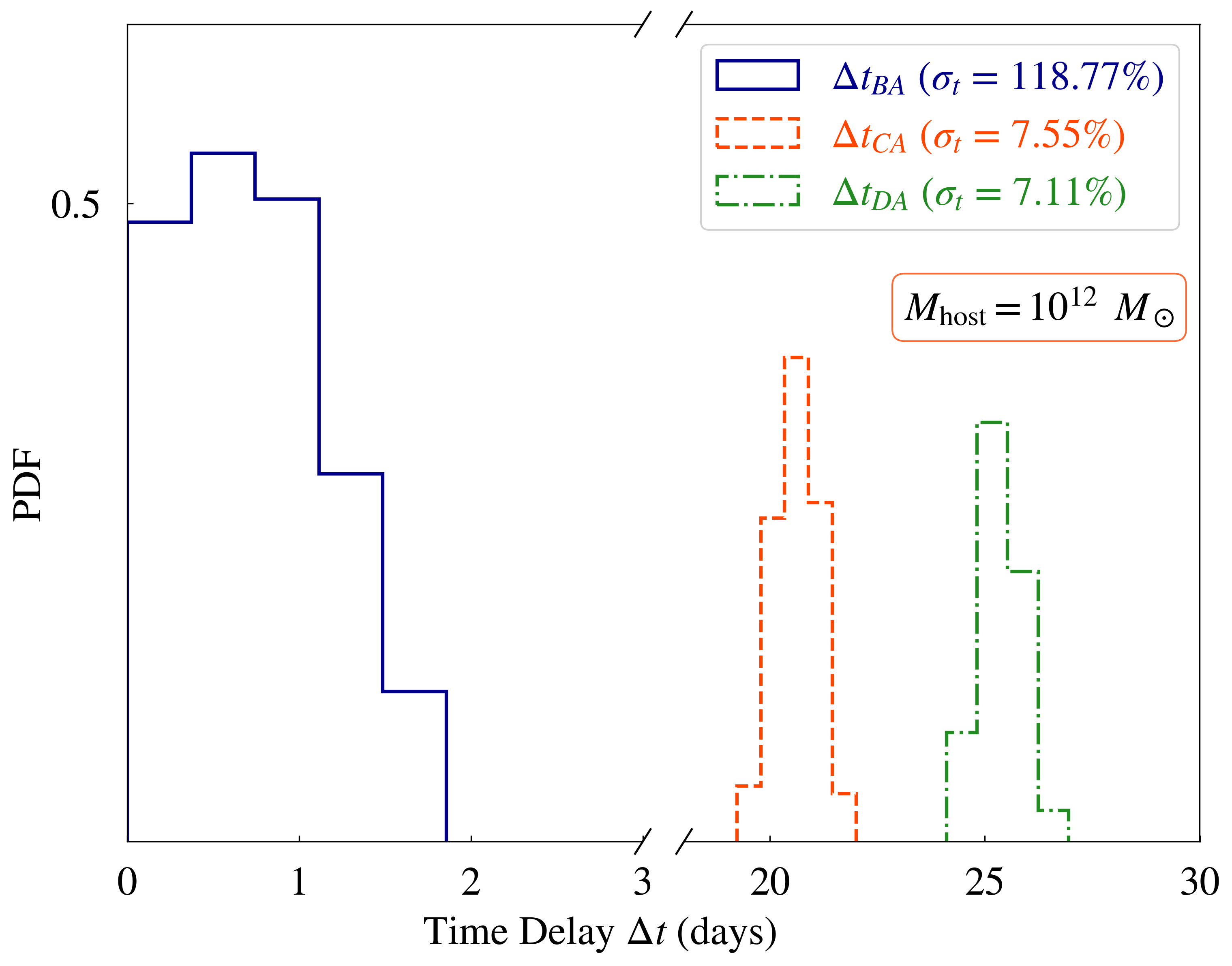}
\end{subfigure}

\caption{
Uncertainty results of the combination of $\sigma_{\text{obs}}$ and position perturbations due to dark matter substructure perturbations, $\sigma_{\text{merge}}$, when different configurations and host halo masses are considered. Results on the upper row are double-image systems, while results on the lower row are quadruple-image systems. In addition, results on the left, middle, and right columns are systems for host halos with the mass being $10^{10}~\mathrm{M}_{\odot}$, $10^{11}~\mathrm{M}_{\odot}$, and $10^{12}~\mathrm{M}_{\odot}$, respectively.}
\label{fig:combined_merge}
\end{figure*}

After obtaining the histogram of ${\sigma }_{\text{merge}}$, we calculate the corresponding ${\sigma }_{\text{arc}}$. The results of all uncertainty budgets for double-image systems are summarized in Tab.~\ref{tab:uncertainty_double} while the results of all uncertainties for quad-image systems are summarized in Tab.~\ref{tab:uncertainty_quadruple}. Furthermore, according to the classification in Eq.~\ref{eq5}, we calculate all the statistical uncertainties, ${\sigma }_{\text{stat}}$, and the systematic uncertainties, ${\sigma }_{\text{sys}}$. Results are presented in the last two columns of Tabs.~(\ref{tab:uncertainty_double}, \ref{tab:uncertainty_quadruple}). Qualitatively, as long as ${\sigma }_{\text{sys}}$ and ${\sigma }_{\text{stat}}$ are of the same order of magnitude, subhalo perturbations may be observationally relevant under the adopted modeling and observational assumptions.\textbf{ }Moreover, the values for all budgets are the statistical means of the histograms. Therefore, for some cases where the distribution of $\sigma_{\rm merge}$ is close to that of $\sigma_{\rm obs}$, negative and unphysical values of $\sigma_{\rm arc}^2$ would be obtained via $\sigma_{\rm arc}^2 = \sigma_{\rm merge}^2 - \sigma_{\rm obs}^2$. These cases are marked with ``–” in Tabs.~(\ref{tab:uncertainty_double}, \ref{tab:uncertainty_quadruple}).

\subsection{Comparisons and implications}
For the double-image systems, Table~\ref{tab:uncertainty_double} shows that the modeled substructure contribution becomes increasingly important relative to the assumed statistical uncertainty as the host-halo mass increases. For the $10^{11}\,M_\odot$ system, the combined substructure-induced uncertainty is $\sigma_{\rm sys}=1.31\%$, while $\sigma_{\rm stat}=2.36\%$. For the $10^{12}\,M_\odot$ system, $\sigma_{\rm sys}$ increases to $3.31\%$ and exceeds $\sigma_{\rm stat}=2.32\%$. These comparisons suggest that substructure perturbations could be observationally relevant in the higher-mass systems under the adopted modeling and observational assumptions, but do not by themselves establish a statistically significant detection. In contrast, for the $10^{10}\,M_\odot$ system, the direct time-delay perturbation, $\sigma_{\rm dm}=0.11\%$, is much smaller than the statistical uncertainty, $\sigma_{\rm stat}=2.37\%$. In this case, $\sigma_{\rm merge}=0.54\%$ is smaller than $\sigma_{\rm obs}=0.79\%$, so the adopted variance-subtraction procedure does not yield a positive estimate of $\sigma_{\rm arc}^{2}$. The image-distortion contribution is therefore not resolved by this procedure; this should not be interpreted as evidence that such perturbations are absent.

For the quadruple-image systems, Table~\ref{tab:uncertainty_quadruple} shows that the relative importance of substructure depends on both the host-halo mass and the image pair. For the $10^{11}\,M_\odot$ system, the combined substructure-induced uncertainties for CA and DA are $7.64\%$ and $4.14\%$, respectively, compared with statistical uncertainties of $8.17\%$ and $5.46\%$. For the $10^{12}\,M_\odot$ system, the corresponding substructure contributions increase to $11.14\%$ and $10.09\%$, exceeding the statistical uncertainties of $4.19\%$ and $3.75\%$. These results suggest potential sensitivity to substructure in these configurations. The BA pair requires additional care: because its underlying time delay is short, even a small absolute dispersion can produce a large fractional uncertainty. Values exceeding $100\%$ therefore do not necessarily indicate exceptionally large absolute perturbations, and the constraining power of this pair should be assessed using the full time-delay distributions, including their absolute scales. For the $10^{10}\,M_\odot$ system, the variance-subtraction procedure yields no positive estimate of $\sigma_{\rm arc}^{2}$ for any of the three image pairs, and the combined substructure uncertainty is consequently not reported. This outcome does not establish either the presence or the absence of a detectable substructure signal. Overall, the uncertainty comparisons indicate promising configurations for further investigation, rather than a calibrated detection significance or a universal host-mass threshold.

To complement the comparison of uncertainty amplitudes, we perform an additional controlled reconstruction test using simulated host-galaxy images containing substructure and observational noise. Each image is modeled with both a smooth mass distribution and a mass distribution including substructures, using the same observational data, point-spread function, noise map, and pixel mask for both fits. The main-lens and source parameters are optimized in both cases. Then, we use the reduced $\chi^2$ ($\chi^2/dof$, dof: degree of freedom) to roughly quantify the figure of merit for each optimization. For different configurations of the lensing system and host halo masses of the lens, we obtain $\chi^2/dof$ for all 1,000 realizations. The resulting distributions of $\chi^2/dof$ are presented in Figure~\ref{fig:chi2}, and their mean values are used to characterize the overall goodness of fit of each case.

\begin{figure*}
\begin{subfigure}{0.32\textwidth}
    \includegraphics[width=\linewidth]{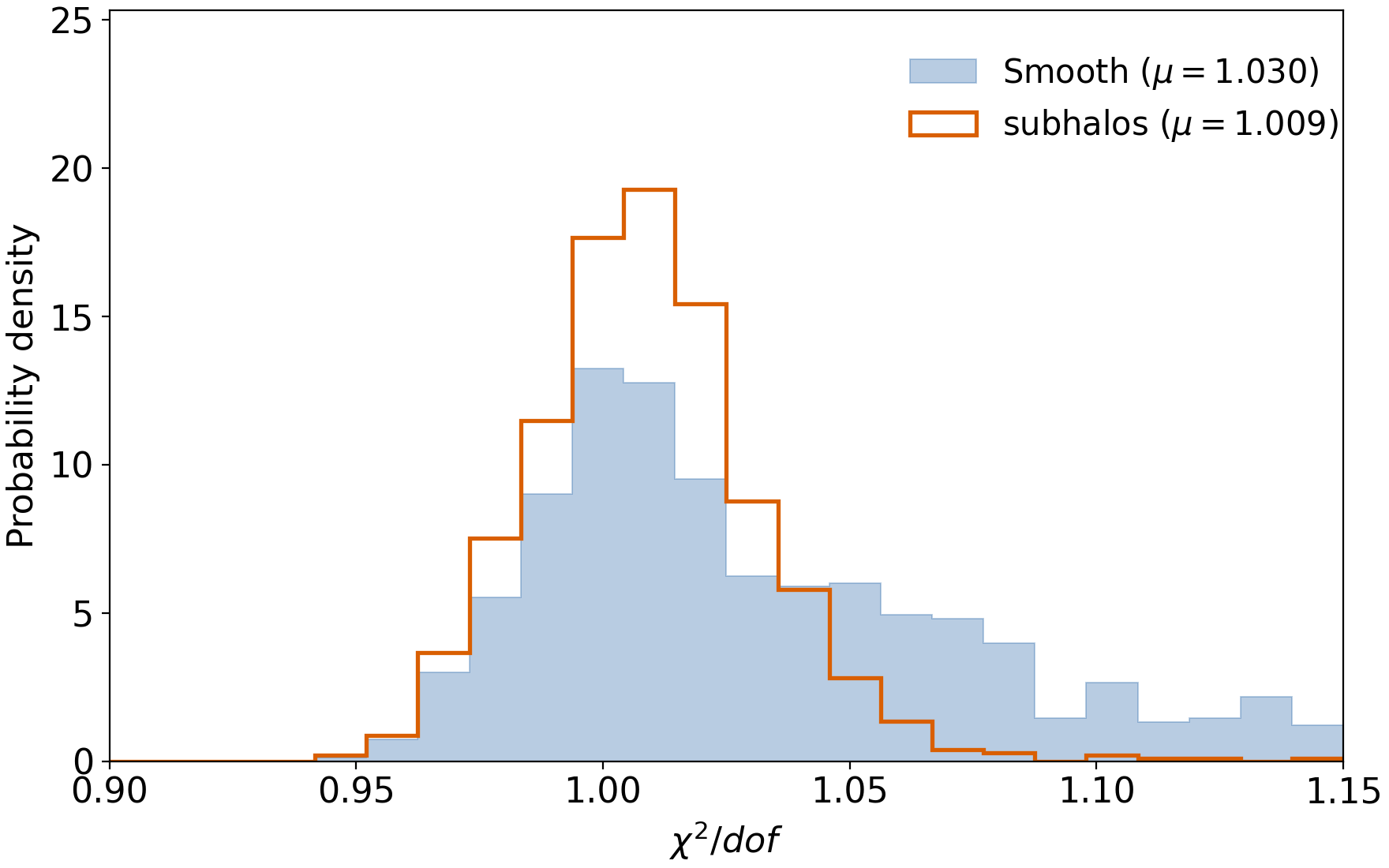}
\end{subfigure}
\begin{subfigure}{0.32\textwidth}
    \includegraphics[width=\linewidth]{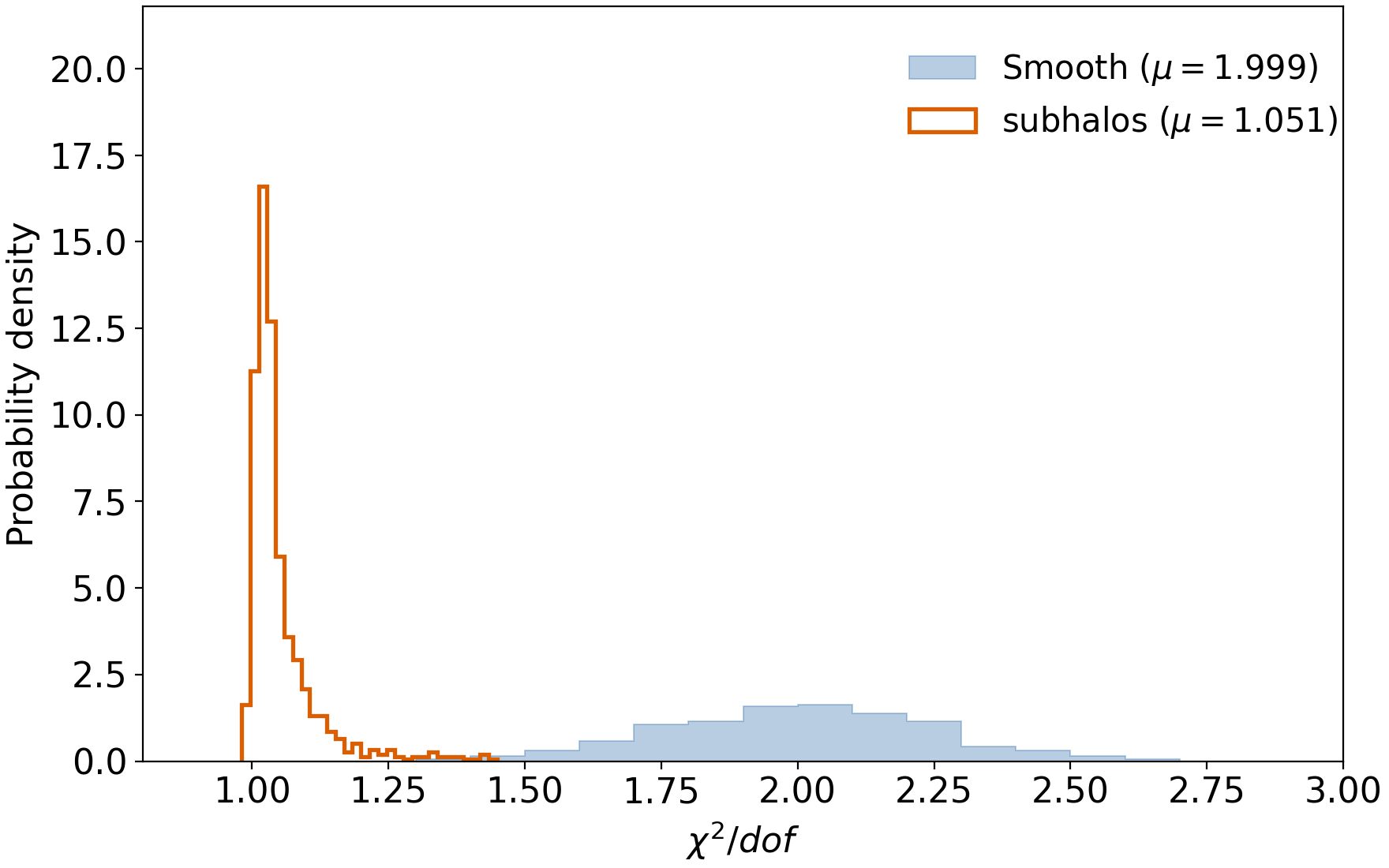}
\end{subfigure}
\begin{subfigure}{0.32\textwidth}
    \includegraphics[width=\linewidth]{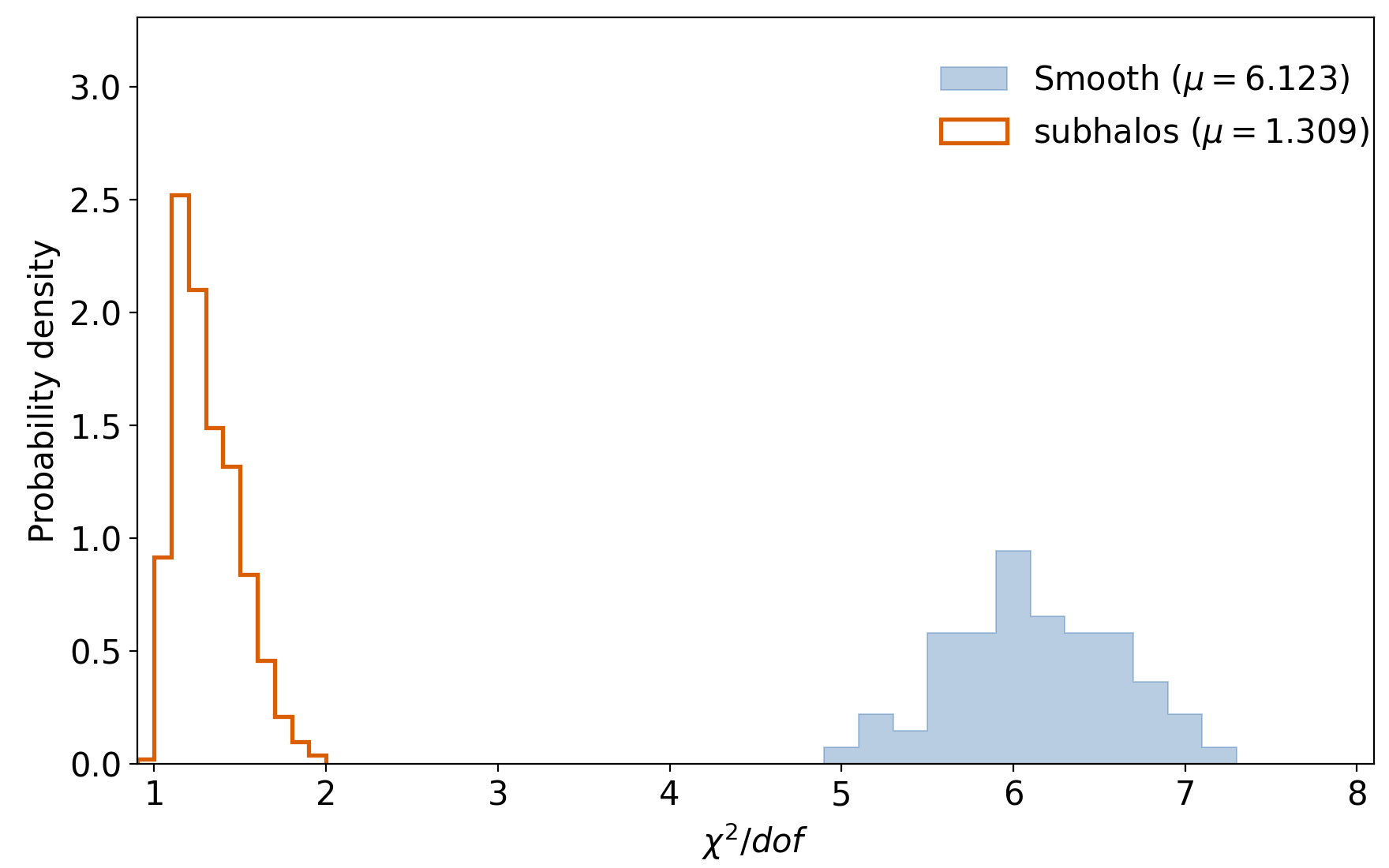}
\end{subfigure}

\vspace{0.4cm}

\begin{subfigure}{0.32\textwidth}
    \includegraphics[width=\linewidth]{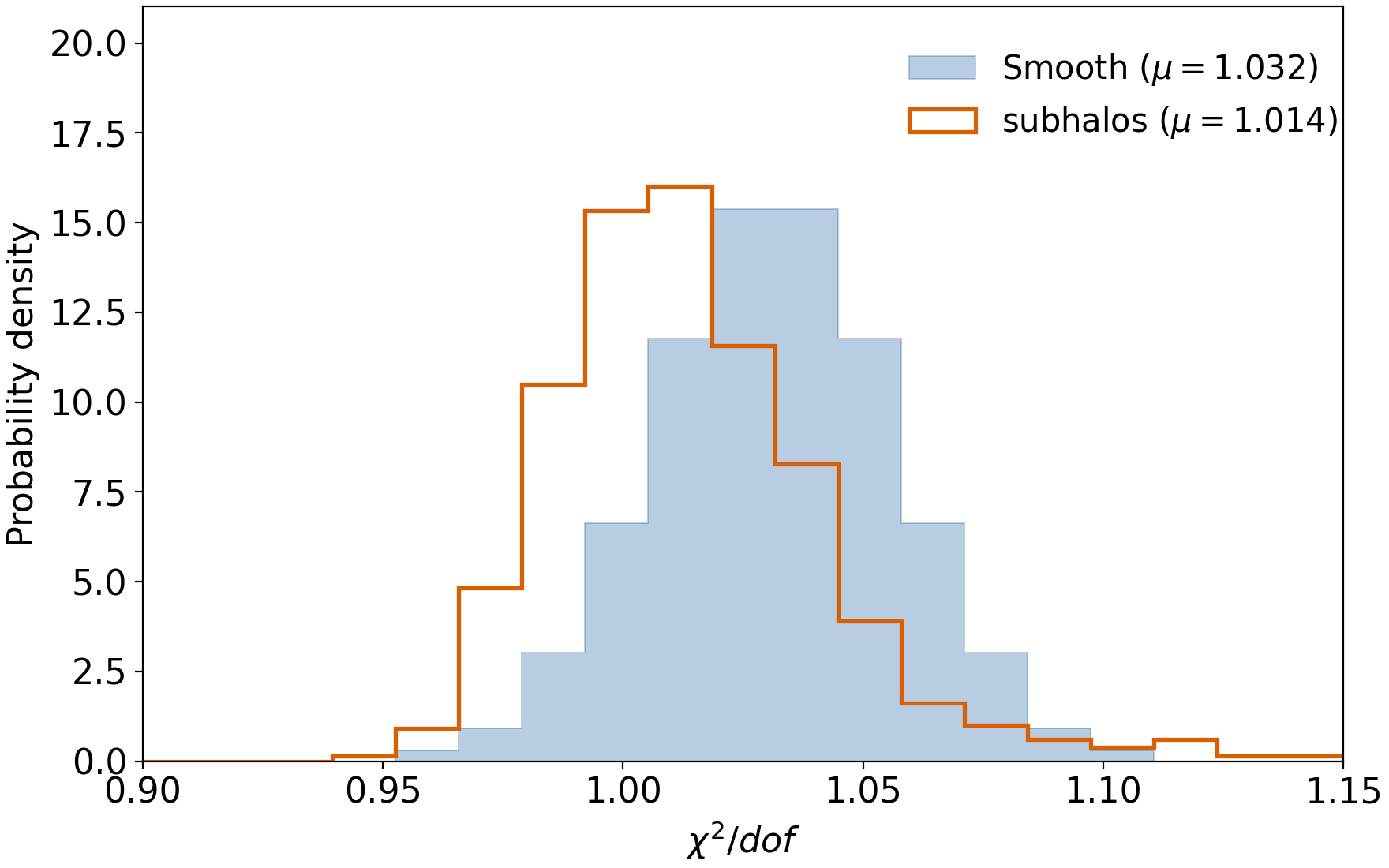}
\end{subfigure}
\begin{subfigure}{0.32\textwidth}
    \includegraphics[width=\linewidth]{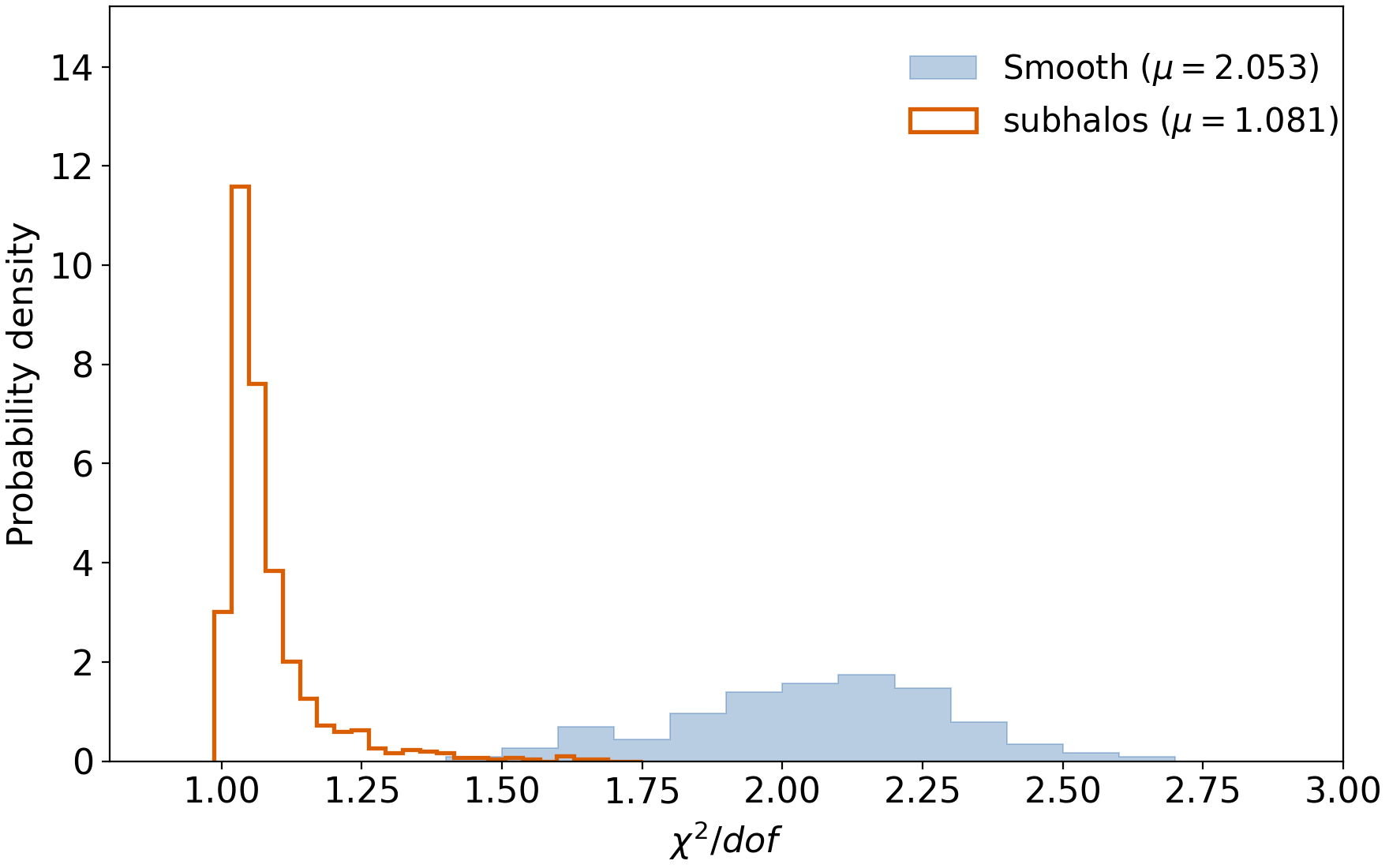}
\end{subfigure}
\begin{subfigure}{0.32\textwidth}
    \includegraphics[width=\linewidth]{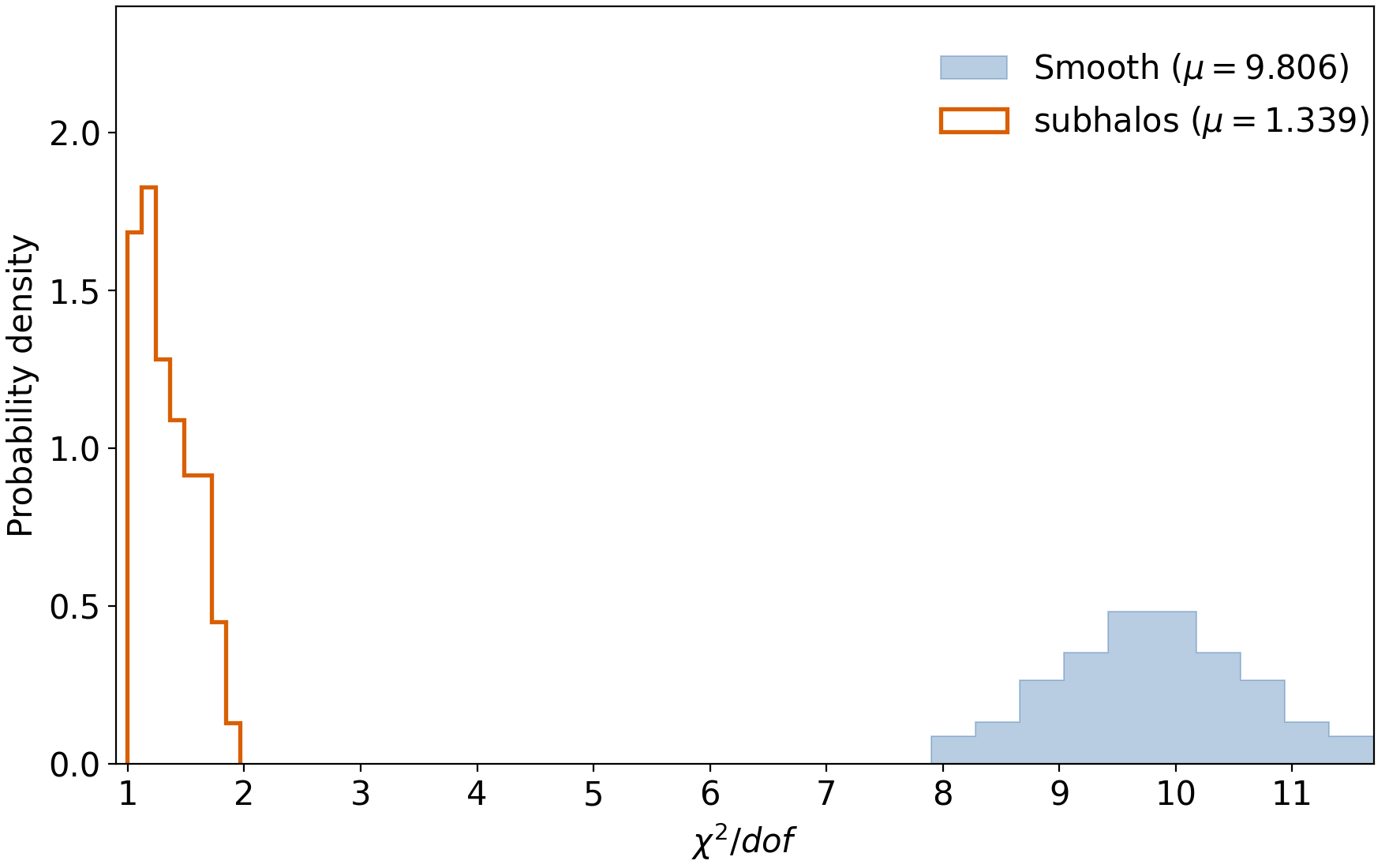}
\end{subfigure}

\caption{Distributions of $\chi^2/\mathrm{dof}$ for 1000 realizations with smooth and subhalos models. The upper and lower rows correspond to double and quadruple image systems, respectively. From left to right, the host-halo masses are $10^{10}$, $10^{11}$, and $10^{12}\,\mathrm{M}_{\odot}$. The means are indicated in the legends.}
\label{fig:chi2}
\end{figure*}

In both reconstruction models, we optimize 5 parameters of the main lens, including its total mass $M$, ellipticity $e$, orientation $\theta_{e} $, effective radius $r_{\mathrm{e}}$, and Sérsic index $n$, as well as 6 parameters of the background source, including its two positional coordinates, ellipticity $e$, orientation $\theta_{e} $, effective radius $r_{\mathrm{e}}$, and Sérsic index $n$. The redshifts of the lens and source, as well as the central position of the main lens, are fixed. In the model including subhalos, each subhalo is modeled as a point mass with 3 additional free parameters: its mass and two projected positional coordinates. The number of subhalos included in the final model is determined through the optimization procedure. For both the double- and quadruple-image configurations, the numbers of fitted pixels were 5,776, 24,336, and 80,656 at host-halo masses of $10^{10}$, $10^{11}$, and $10^{12}\,M_\odot$, respectively. So the degrees of freedom $\nu = N_{\mathrm{pix}} - 11 - 3N_{\mathrm{sub}}$, where 10 is the number of free parameters in the smooth model and $N_{\mathrm{sub}} = 0$ for the smooth fit.

For double-image systems optimized with smooth mass distributions, the means of $\chi^2/dof$ are 1.03, 2.00, and 6.12, for systems where host halo masses are \(10^{10}\), \(10^{11}\), and \(10^{12} M_\odot\), respectively. Meanwhile, the corresponding values decrease to 1.01, 1.05, 1.31 when these three kinds of systems are optimized with mass distributions including substructures. These results suggest that the mass distributions with and without substructure are almost indistinguishable when the host halo mass is \(10^{10} M_\odot\). In addition, for host halo masses being greater than \(10^{11} M_\odot\), the evidence of mass distributions with substructures becomes stronger as the host halo mass increases. For quadruple-image systems optimized with smooth mass distributions, the means of $\chi^2/dof$ are 1.03, 2.05, and 9.81, for systems where host halo masses are \(10^{10}\), \(10^{11}\), and \(10^{12} M_\odot\), respectively. Meanwhile, the corresponding values reduce to 1.01, 1.08, and 1.34 when these three kinds of systems are optimized with mass distributions including substructures. Again, these results indicate that the mass distribution with substructures and the smooth one are almost indistinguishable when the host halo mass is \(10^{10} M_\odot\). Furthermore, for host halo masses being greater than \(10^{11} M_\odot\), the evidence of preferring the mass distributions including substructures becomes stronger as the host halo mass increases. Generally, these results are in good agreement with those based on the above-mentioned uncertainty analysis.

\begin{table}
\centering
\renewcommand{\arraystretch}{1.3}           
\setlength{\extrarowheight}{2pt}            
\caption{Uncertainties for double-image systems when different host halo masses are considered. }
\label{tab:uncertainty_double}
\begin{tabular}{lcccccc}
\hline
& $\sigma_{\mathrm{merge}}$ & $\sigma_{\mathrm{obs}}$ & $\sigma_{\mathrm{arc}}$ & $\sigma_{\mathrm{dm}}$ & $\sigma_{\mathrm{sys}}$ & $\sigma_{\mathrm{stat}}$ \\
\hline
${10}^{10}~{M}_{\odot }$  & 0.54\%& 0.79\% &   -  & 0.11\%&   - & 2.37\%\\
${10}^{11}~{M}_{\odot }$  & 1.12\%& 0.75\% & 0.83\%& 1.01\%& 1.31\%& 2.36\%\\
${10}^{12}~{M}_{\odot }$  & 2.31\%& 0.67\% & 2.21\%& 2.47\%& 3.31\%& 2.32\%\\
\hline
\end{tabular}
\end{table}

\begin{table}
\centering
\small
\renewcommand{\arraystretch}{1.3}           
\setlength{\extrarowheight}{2pt}           
\caption{Uncertainties for quadruple-image systems with different host halo masses.}
\label{tab:uncertainty_quadruple}
\setlength{\tabcolsep}{1pt}
\begin{tabular}{lccccccc}
\hline
&  & $\sigma_{\mathrm{merge}}$ & $\sigma_{\mathrm{obs}}$ & $\sigma_{\mathrm{arc}}$ & $\sigma_{\mathrm{dm}}$ & $\sigma_{\mathrm{sys}}$ & $\sigma_{\mathrm{stat}}$ \\
\hline
${10}^{10}~{M}_{\odot }$  & BA  & 67.50\%& 74.03\%&   -  & 194.80\%&   -  &  74.06\%\\
                         & CA  & 20.89\%& 43.99\%&   -& 7.74\%&   -  &  44.04\%\\
                         & DA  & 3.39\%& 6.52\%&   -  & 0.98\%&   -  &  6.89\%\\
\hline
${10}^{11}~{M}_{\odot }$  & BA  & 144.02\%& 74.36\%&   123.33\%& 139.21\%&   185.98\%&  74.39\%\\
                         & CA  & 8.96\%& 7.86\%&   4.30\%& 6.31\%&   7.64\%&  8.17\%\\
                         & DA  & 5.36\%& 4.98\%&   1.98\%& 3.64\%&   4.14\%&  5.46\%\\
\hline
${10}^{12}~{M}_{\odot }$  & BA  & 118.77\%& 73.06\%&   93.64\%& 121.57\%&   153.45\%&   73.09\%\\
                         & CA  & 7.55\%& 3.54\%& 6.67\%& 8.92\%& 11.14\%& 4.19\%\\
                         & DA  & 7.11\%& 3.02\%& 6.44\%& 7.77\%& 10.09\%& 3.75\%\\
\hline
\end{tabular}
\end{table}

\section{Conclusion} \label{sec: discussions}
In this work, we investigated time-delay anomalies in strongly lensed FRBs as a probe of dark matter substructure. Using \textit{Galacticus}, we generated independent subhalo populations for host halos with masses of $10^{10}$--$10^{12}\,M_\odot$, accounting for dynamical friction, tidal stripping, and tidal heating, and incorporated them into simulated double- and quadruple-image systems. We quantified both direct time-delay perturbations and the effects of substructure on smooth-model reconstructions of lensed host-galaxy images, comparing these contributions with an assumed baseline uncertainty budget.

Under the adopted assumptions, substructure-related contributions become appreciable in the $10^{11}$--$10^{12}\,M_\odot$ systems and can reach or exceed the baseline uncertainties in several higher-mass configurations. Controlled image-reconstruction tests further show that the adopted smooth models do not fully absorb substructure-induced distortions in selected realizations. For the lowest-mass systems, the image-distortion contribution remains unresolved by our variance-subtraction procedure, which does not imply that substructure perturbations are absent. Overall, these results indicate potential sensitivity rather than a calibrated detection significance or a universal host-mass threshold.

Strongly lensed FRBs, particularly repeaters, therefore offer a promising complementary probe of dark matter substructure. Robust inference will require a joint treatment of correlations between substructure-related contributions, degeneracies with the smooth lens and source models, and line-of-sight structure, together with tests across a broader range of lensing configurations. Realizing this potential requires combining precise FRB timing and resolved host-galaxy imaging with flexible, well-validated lens models.

Finally, all substructure assumptions in our analysis are limited to the CDM paradigm – alternative dark matter models (e.g. warm DM, self-interacting DM, and wave DM) and other particle properties were not incorporated. Different dark matter models may yield distinct lensing perturbations, necessitating more complex mass models for robust substructure quantification. Future work will address these aspects.

\vspace{0.4cm}
\section{Acknowledgements}
We thank the anonymous reviewer for his/her detailed and constructive comments, which helped us to improve the quality and clarity of the manuscript. We are also grateful to Kai Liao for his helpful discussions. This work was supported by the National Key Research and Development Program of China Grant Nos. 2023YFC2206702, and 2021YFC2203001; National Natural Science Foundation of China under Grants Nos.11920101003, 12021003, 11633001, 12322301, and 12275021; the Strategic Priority Research Program of the Chinese Academy of Sciences, Grant Nos. XDB2300000 and the Interdiscipline Research Funds of Beijing Normal University.

\vspace{0.4cm}
\bibliography{reference}{}

\begin{thebibliography}{}
\expandafter\ifx\csname natexlab\endcsname\relax\def\natexlab#1{#1}\fi
\providecommand{\url}[1]{\href{#1}{#1}}
\providecommand{\dodoi}[1]{doi:~\href{http://doi.org/#1}{\nolinkurl{#1}}}
\providecommand{\doeprint}[1]{\href{http://ascl.net/#1}{\nolinkurl{http://ascl.net/#1}}}
\providecommand{\doarXiv}[1]{\href{https://arxiv.org/abs/#1}{\nolinkurl{https://arxiv.org/abs/#1}}}

\bibitem[{{Belokurov} {et~al.}(2007){Belokurov}, {Evans}, {Moiseev}, {King},
  {Hewett}, {Pettini}, {Wyrzykowski}, {McMahon}, {Smith}, {Gilmore}, {Sanchez},
  {Udalski}, {Koposov}, {Zucker}, \& {Walcher}}]{2007ApJ...671L...9B}
{Belokurov}, V., {Evans}, N.~W., {Moiseev}, A., {et~al.} 2007, \apjl, 671, L9,
  \dodoi{10.1086/524948}

\bibitem[{Benson(2010)}]{Galacticus}
Benson, A.~J. 2010, New Astronomy, 17, 175.
\newblock \url{https://api.semanticscholar.org/CorpusID:119185062}

\bibitem[{{Bhandari} \& {Flynn}(2021)}]{2021Univ....7...85B}
{Bhandari}, S., \& {Flynn}, C. 2021, Universe, 7, 85,
  \dodoi{10.3390/universe7040085}

\bibitem[{{Boylan-Kolchin} {et~al.}(2010){Boylan-Kolchin}, {Springel}, {White},
  \& {Jenkins}}]{Boylan-Kolchin}
{Boylan-Kolchin}, M., {Springel}, V., {White}, S. D.~M., \& {Jenkins}, A. 2010,
  \mnras, 406, 896, \dodoi{10.1111/j.1365-2966.2010.16774.x}

\bibitem[{{Champion} {et~al.}(2016){Champion}, {Petroff}, {Kramer}, {Keith},
  {Bailes}, {Barr}, {Bates}, {Bhat}, {Burgay}, {Burke-Spolaor}, {Flynn},
  {Jameson}, {Johnston}, {Ng}, {Levin}, {Possenti}, {Stappers}, {van Straten},
  {Thornton}, {Tiburzi}, \& {Lyne}}]{2016MNRAS.460L..30C}
{Champion}, D.~J., {Petroff}, E., {Kramer}, M., {et~al.} 2016, \mnras, 460,
  L30, \dodoi{10.1093/mnrasl/slw069}

\bibitem[{{Chandrasekhar}(1943)}]{Chandrasekhar}
{Chandrasekhar}, S. 1943, \apj, 97, 255, \dodoi{10.1086/144517}

\bibitem[{{CHIME/FRB Collaboration} {et~al.}(2019){CHIME/FRB Collaboration},
  {Amiri}, {Bandura}, {Bhardwaj}, {Boubel}, {Boyce}, {Boyle}, {. Brar},
  {Burhanpurkar}, {Cassanelli}, {Chawla}, {Cliche}, {Cubranic}, {Deng},
  {Denman}, {Dobbs}, {Fandino}, {Fonseca}, {Gaensler}, {Gilbert}, {Gill},
  {Giri}, {Good}, {Halpern}, {Hanna}, {Hill}, {Hinshaw}, {H{\"o}fer},
  {Josephy}, {Kaspi}, {Landecker}, {Lang}, {Lin}, {Masui}, {Mckinven},
  {Mena-Parra}, {Merryfield}, {Michilli}, {Milutinovic}, {Moatti}, {Naidu},
  {Newburgh}, {Ng}, {Patel}, {Pen}, {Pinsonneault-Marotte}, {Pleunis},
  {Rafiei-Ravandi}, {Rahman}, {Ransom}, {Renard}, {Scholz}, {Shaw}, {Siegel},
  {Smith}, {Stairs}, {Tendulkar}, {Tretyakov}, {Vanderlinde}, \&
  {Yadav}}]{2019Natur.566..235C}
{CHIME/FRB Collaboration}, {Amiri}, M., {Bandura}, K., {et~al.} 2019, \nat,
  566, 235, \dodoi{10.1038/s41586-018-0864-x}

\bibitem[{{Chime/Frb Collaboration} {et~al.}(2026){Chime/Frb Collaboration},
  {Abbott}, {Andersen}, {Andrew}, {Bandura}, {Bhardwaj}, {Bhusare}, {Brar},
  {Cassanelli}, {Chatterjee}, {Cliche}, {Cook}, {Curtin}, {Dobbs}, {Dong},
  {Eadie}, {Eftekhari}, {Fonseca}, {Gaensler}, {Good}, {Halpern}, {Hessels},
  {Ibik}, {Jain}, {Joseph}, {Kader}, {Kaspi}, {Khan}, {Kharel}, {Kumar},
  {Landecker}, {Lang}, {Lanman}, {L'Argent}, {Lazda}, {Leung}, {Li}, {Lintott},
  {Main}, {Masui}, {Mate}, {McGregor}, {McKinven}, {Mena-Parra}, {Meyers},
  {Michilli}, {Ng}, {Ng}, {Nimmo}, {Noble}, {Pandhi}, {Patil}, {Pearlman},
  {Pen}, {Pleunis}, {Prochaska}, {Rafiei-Ravandi}, {Ransom}, {Renard},
  {Sammons}, {Sand}, {Scholz}, {Shah}, {Shin}, {Siegel}, {Sirota}, {Smith},
  {Stairs}, {Stenning}, {Tendulkar}, {Vanderlinde}, {Walmsley}, {Wang}, \&
  {Wulf}}]{2026ApJS..283...34C}
{Chime/Frb Collaboration}, {Abbott}, T., {Andersen}, B.~C., {et~al.} 2026,
  \apjs, 283, 34, \dodoi{10.3847/1538-4365/ae3828}

\bibitem[{{Cole} {et~al.}(2000){Cole}, {Lacey}, {Baugh}, \& {Frenk}}]{Cole}
{Cole}, S., {Lacey}, C.~G., {Baugh}, C.~M., \& {Frenk}, C.~S. 2000, \mnras,
  319, 168, \dodoi{10.1046/j.1365-8711.2000.03879.x}

\bibitem[{{Congdon} {et~al.}(2010){Congdon}, {Keeton}, \&
  {Nordgren}}]{2010ApJ...709..552C}
{Congdon}, A.~B., {Keeton}, C.~R., \& {Nordgren}, C.~E. 2010, \apj, 709, 552,
  \dodoi{10.1088/0004-637X/709/2/552}

\bibitem[{{Cordes} \& {Chatterjee}(2019)}]{2019ARA&A..57..417C}
{Cordes}, J.~M., \& {Chatterjee}, S. 2019, \araa, 57, 417,
  \dodoi{10.1146/annurev-astro-091918-104501}

\bibitem[{{Dai} \& {Lu}(2017)}]{2017ApJ...847...19D}
{Dai}, L., \& {Lu}, W. 2017, \apj, 847, 19, \dodoi{10.3847/1538-4357/aa8873}

\bibitem[{{Dalal} \& {Kochanek}(2002)}]{2002ApJ...572...25D}
{Dalal}, N., \& {Kochanek}, C.~S. 2002, \apj, 572, 25, \dodoi{10.1086/340303}

\bibitem[{{Deng} \& {Zhang}(2014)}]{2014ApJ...783L..35D}
{Deng}, W., \& {Zhang}, B. 2014, \apjl, 783, L35,
  \dodoi{10.1088/2041-8205/783/2/L35}

\bibitem[{{Ding} {et~al.}(2017){Ding}, {Liao}, {Treu}, {Suyu}, {Chen}, {Auger},
  {Marshall}, {Agnello}, {Courbin}, {Nierenberg}, {Rusu}, {Sluse},
  {Sonnenfeld}, \& {Wong}}]{Ding}
{Ding}, X., {Liao}, K., {Treu}, T., {et~al.} 2017, \mnras, 465, 4634,
  \dodoi{10.1093/mnras/stw3078}

\bibitem[{{Ding} {et~al.}(2018){Ding}, {Treu}, {Shajib}, {Xu}, {Chen}, {More},
  {Despali}, {Frigo}, {Fassnacht}, {Gilman}, {Hilbert}, {Marshall}, {Sluse}, \&
  {Vegetti}}]{2018arXiv180101506D}
{Ding}, X., {Treu}, T., {Shajib}, A.~J., {et~al.} 2018, arXiv e-prints,
  arXiv:1801.01506, \dodoi{10.48550/arXiv.1801.01506}

\bibitem[{{Gao} {et~al.}(2014){Gao}, {Li}, \& {Zhang}}]{2014ApJ...788..189G}
{Gao}, H., {Li}, Z., \& {Zhang}, B. 2014, \apj, 788, 189,
  \dodoi{10.1088/0004-637X/788/2/189}

\bibitem[{{Gao} {et~al.}(2008){Gao}, {Navarro}, {Cole}, {Frenk}, {White},
  {Springel}, {Jenkins}, \& {Neto}}]{Gao}
{Gao}, L., {Navarro}, J.~F., {Cole}, S., {et~al.} 2008, \mnras, 387, 536,
  \dodoi{10.1111/j.1365-2966.2008.13277.x}

\bibitem[{{Gao} {et~al.}(2024){Gao}, {Li}, {Liao}, {Gao}, {Zhang}, \&
  {Zhu}}]{2024PhRvD.109b1303G}
{Gao}, R., {Li}, Z., {Liao}, K., {et~al.} 2024, \prd, 109, L021303,
  \dodoi{10.1103/PhysRevD.109.L021303}

\bibitem[{{Gao} {et~al.}(2025){Gao}, {Tian}, {Li}, {Gao}, {Liao}, {Zhang}, \&
  {Zhu}}]{2025PhRvD.111h1302G}
{Gao}, R., {Tian}, S., {Li}, Z., {et~al.} 2025, \prd, 111, L081302,
  \dodoi{10.1103/PhysRevD.111.L081302}

\bibitem[{{Gill} {et~al.}(2004){Gill}, {Knebe}, \& {Gibson}}]{Gill}
{Gill}, S. P.~D., {Knebe}, A., \& {Gibson}, B.~K. 2004, \mnras, 351, 399,
  \dodoi{10.1111/j.1365-2966.2004.07786.x}

\bibitem[{{Gnedin} {et~al.}(1999){Gnedin}, {Hernquist}, \& {Ostriker}}]{Gnedin}
{Gnedin}, O.~Y., {Hernquist}, L., \& {Ostriker}, J.~P. 1999, \apj, 514, 109,
  \dodoi{10.1086/306910}

\bibitem[{{Gunn} \& {Gott}(1972)}]{Gunn}
{Gunn}, J.~E., \& {Gott}, III, J.~R. 1972, \apj, 176, 1, \dodoi{10.1086/151605}

\bibitem[{{Hezaveh} {et~al.}(2016){Hezaveh}, {Dalal}, {Holder}, {Kisner},
  {Kuhlen}, \& {Perreault Levasseur}}]{2016JCAP...11..048H}
{Hezaveh}, Y., {Dalal}, N., {Holder}, G., {et~al.} 2016, \jcap, 2016, 048,
  \dodoi{10.1088/1475-7516/2016/11/048}

\bibitem[{{Keeton} \& {Moustakas}(2009)}]{2009ApJ...699.1720K}
{Keeton}, C.~R., \& {Moustakas}, L.~A. 2009, \apj, 699, 1720,
  \dodoi{10.1088/0004-637X/699/2/1720}

\bibitem[{{Kumar} {et~al.}(2019){Kumar}, {Shannon}, {Os{\l}owski}, {Qiu},
  {Bhandari}, {Farah}, {Flynn}, {Kerr}, {Lorimer}, {Macquart}, {Ng},
  {Phillips}, {Price}, \& {Spiewak}}]{2019ApJ...887L..30K}
{Kumar}, P., {Shannon}, R.~M., {Os{\l}owski}, S., {et~al.} 2019, \apjl, 887,
  L30, \dodoi{10.3847/2041-8213/ab5b08}

\bibitem[{{Lewis}(2020)}]{2020MNRAS.497.1583L}
{Lewis}, G.~F. 2020, \mnras, 497, 1583, \dodoi{10.1093/mnras/staa2044}

\bibitem[{Li \& Li(2014)}]{Li2014}
Li, C., \& Li, L. 2014, Science China Physics, Mechanics \& Astronomy, 57,
  1390.
\newblock \url{https://api.semanticscholar.org/CorpusID:118518653}

\bibitem[{{Li} {et~al.}(2020){Li}, {Gao}, {Wei}, {Yang}, {Zhang}, \&
  {Zhu}}]{2020MNRAS.496L..28L}
{Li}, Z., {Gao}, H., {Wei}, J.-J., {et~al.} 2020, \mnras, 496, L28,
  \dodoi{10.1093/mnrasl/slaa070}

\bibitem[{{Li} {et~al.}(2018){Li}, {Gao}, {Ding}, {Wang}, \&
  {Zhang}}]{2018NatCo...9.3833L}
{Li}, Z.-X., {Gao}, H., {Ding}, X.-H., {Wang}, G.-J., \& {Zhang}, B. 2018,
  Nature Communications, 9, 3833, \dodoi{10.1038/s41467-018-06303-0}

\bibitem[{{Liao} {et~al.}(2018){Liao}, {Ding}, {Biesiada}, {Fan}, \&
  {Zhu}}]{Liao}
{Liao}, K., {Ding}, X., {Biesiada}, M., {Fan}, X.-L., \& {Zhu}, Z.-H. 2018,
  \apj, 867, 69, \dodoi{10.3847/1538-4357/aae30f}

\bibitem[{{Liao} {et~al.}(2015){Liao}, {Treu}, {Marshall}, {Fassnacht},
  {Rumbaugh}, {Dobler}, {Aghamousa}, {Bonvin}, {Courbin}, {Hojjati}, {Jackson},
  {Kashyap}, {Rathna Kumar}, {Linder}, {Mandel}, {Meng}, {Meylan}, {Moustakas},
  {Prabhu}, {Romero-Wolf}, {Shafieloo}, {Siemiginowska}, {Stalin}, {Tak},
  {Tewes}, \& {van Dyk}}]{2015ApJ...800...11L}
{Liao}, K., {Treu}, T., {Marshall}, P., {et~al.} 2015, \apj, 800, 11,
  \dodoi{10.1088/0004-637X/800/1/11}

\bibitem[{Lonergan {et~al.}(2025)Lonergan, Benson, \&
  Gilman}]{Lonergan2025GeneratingDM}
Lonergan, J., Benson, A., \& Gilman, D. 2025, The Open Journal of Astrophysics,
  8, \dodoi{10.33232/001c.142569}

\bibitem[{{Lorimer} {et~al.}(2007){Lorimer}, {Bailes}, {McLaughlin},
  {Narkevic}, \& {Crawford}}]{2007Sci...318..777L}
{Lorimer}, D.~R., {Bailes}, M., {McLaughlin}, M.~A., {Narkevic}, D.~J., \&
  {Crawford}, F. 2007, Science, 318, 777, \dodoi{10.1126/science.1147532}

\bibitem[{{Ludlow} {et~al.}(2009){Ludlow}, {Navarro}, {Springel}, {Jenkins},
  {Frenk}, \& {Helmi}}]{Ludlow}
{Ludlow}, A.~D., {Navarro}, J.~F., {Springel}, V., {et~al.} 2009, \apj, 692,
  931, \dodoi{10.1088/0004-637X/692/1/931}

\bibitem[{{Macquart} {et~al.}(2020){Macquart}, {Prochaska}, {McQuinn},
  {Bannister}, {Bhandari}, {Day}, {Deller}, {Ekers}, {James}, {Marnoch},
  {Os{\l}owski}, {Phillips}, {Ryder}, {Scott}, {Shannon}, \&
  {Tejos}}]{2020Natur.581..391M}
{Macquart}, J.-P., {Prochaska}, J.~X., {McQuinn}, M., {et~al.} 2020, \nat, 581,
  391, \dodoi{10.1038/s41586-020-2300-2}

\bibitem[{{Mao} \& {Schneider}(1998)}]{1998MNRAS.295..587M}
{Mao}, S., \& {Schneider}, P. 1998, \mnras, 295, 587,
  \dodoi{10.1046/j.1365-8711.1998.01319.x}

\bibitem[{{Masui} \& {Sigurdson}(2015)}]{2015PhRvL.115l1301M}
{Masui}, K.~W., \& {Sigurdson}, K. 2015, \prl, 115, 121301,
  \dodoi{10.1103/PhysRevLett.115.121301}

\bibitem[{{Moore} {et~al.}(1999){Moore}, {Ghigna}, {Governato}, {Lake},
  {Quinn}, {Stadel}, \& {Tozzi}}]{1999ApJ...524L..19M}
{Moore}, B., {Ghigna}, S., {Governato}, F., {et~al.} 1999, \apjl, 524, L19,
  \dodoi{10.1086/312287}

\bibitem[{{Mu{\~n}oz} {et~al.}(2016){Mu{\~n}oz}, {Kovetz}, {Dai}, \&
  {Kamionkowski}}]{2016PhRvL.117i1301M}
{Mu{\~n}oz}, J.~B., {Kovetz}, E.~D., {Dai}, L., \& {Kamionkowski}, M. 2016,
  \prl, 117, 091301, \dodoi{10.1103/PhysRevLett.117.091301}

\bibitem[{{Nadler} {et~al.}(2023){Nadler}, {Mansfield}, {Wang}, {Du},
  {Adhikari}, {Banerjee}, {Benson}, {Darragh-Ford}, {Mao}, {Wagner-Carena},
  {Wechsler}, \& {Wu}}]{2023ApJ...945..159N}
{Nadler}, E.~O., {Mansfield}, P., {Wang}, Y., {et~al.} 2023, \apj, 945, 159,
  \dodoi{10.3847/1538-4357/acb68c}

\bibitem[{{Navarro} {et~al.}(1997){Navarro}, {Frenk}, \& {White}}]{Navarro}
{Navarro}, J.~F., {Frenk}, C.~S., \& {White}, S. D.~M. 1997, \apj, 490, 493,
  \dodoi{10.1086/304888}

\bibitem[{Oguri(2010)}]{glafic}
Oguri, M. 2010, Publications of the Astronomical Society of Japan, 62, 1017.
\newblock \url{https://api.semanticscholar.org/CorpusID:119192887}

\bibitem[{{Oguri}(2019)}]{Oguri}
{Oguri}, M. 2019, Reports on Progress in Physics, 82, 126901,
  \dodoi{10.1088/1361-6633/ab4fc5}

\bibitem[{Parkinson {et~al.}(2007)Parkinson, Cole, \& Helly}]{Parkinson}
Parkinson, H.~R., Cole, S., \& Helly, J.~C. 2007, Monthly Notices of the Royal
  Astronomical Society, 383, 557.
\newblock \url{https://api.semanticscholar.org/CorpusID:16026954}

\bibitem[{{Peebles}(1982)}]{Peebles}
{Peebles}, P.~J.~E. 1982, \apjl, 263, L1, \dodoi{10.1086/183911}

\bibitem[{{Planck Collaboration} {et~al.}(2020){Planck Collaboration},
  {Aghanim}, {Akrami}, {Ashdown}, {Aumont}, {Baccigalupi}, {Ballardini},
  {Banday}, {Barreiro}, {Bartolo}, {Basak}, {Battye}, {Benabed}, {Bernard},
  {Bersanelli}, {Bielewicz}, {Bock}, {Bond}, {Borrill}, {Bouchet}, {Boulanger},
  {Bucher}, {Burigana}, {Butler}, {Calabrese}, {Cardoso}, {Carron},
  {Challinor}, {Chiang}, {Chluba}, {Colombo}, {Combet}, {Contreras}, {Crill},
  {Cuttaia}, {de Bernardis}, {de Zotti}, {Delabrouille}, {Delouis}, {Di
  Valentino}, {Diego}, {Dor{\'e}}, {Douspis}, {Ducout}, {Dupac}, {Dusini},
  {Efstathiou}, {Elsner}, {En{\ss}lin}, {Eriksen}, {Fantaye}, {Farhang},
  {Fergusson}, {Fernandez-Cobos}, {Finelli}, {Forastieri}, {Frailis},
  {Fraisse}, {Franceschi}, {Frolov}, {Galeotta}, {Galli}, {Ganga},
  {G{\'e}nova-Santos}, {Gerbino}, {Ghosh}, {Gonz{\'a}lez-Nuevo}, {G{\'o}rski},
  {Gratton}, {Gruppuso}, {Gudmundsson}, {Hamann}, {Handley}, {Hansen},
  {Herranz}, {Hildebrandt}, {Hivon}, {Huang}, {Jaffe}, {Jones}, {Karakci},
  {Keih{\"a}nen}, {Keskitalo}, {Kiiveri}, {Kim}, {Kisner}, {Knox},
  {Krachmalnicoff}, {Kunz}, {Kurki-Suonio}, {Lagache}, {Lamarre}, {Lasenby},
  {Lattanzi}, {Lawrence}, {Le Jeune}, {Lemos}, {Lesgourgues}, {Levrier},
  {Lewis}, {Liguori}, {Lilje}, {Lilley}, {Lindholm}, {L{\'o}pez-Caniego},
  {Lubin}, {Ma}, {Mac{\'\i}as-P{\'e}rez}, {Maggio}, {Maino}, {Mandolesi},
  {Mangilli}, {Marcos-Caballero}, {Maris}, {Martin}, {Martinelli},
  {Mart{\'\i}nez-Gonz{\'a}lez}, {Matarrese}, {Mauri}, {McEwen}, {Meinhold},
  {Melchiorri}, {Mennella}, {Migliaccio}, {Millea}, {Mitra},
  {Miville-Desch{\^e}nes}, {Molinari}, {Montier}, {Morgante}, {Moss}, {Natoli},
  {N{\o}rgaard-Nielsen}, {Pagano}, {Paoletti}, {Partridge}, {Patanchon},
  {Peiris}, {Perrotta}, {Pettorino}, {Piacentini}, {Polastri}, {Polenta},
  {Puget}, {Rachen}, {Reinecke}, {Remazeilles}, {Renzi}, {Rocha}, {Rosset},
  {Roudier}, {Rubi{\~n}o-Mart{\'\i}n}, {Ruiz-Granados}, {Salvati}, {Sandri},
  {Savelainen}, {Scott}, {Shellard}, {Sirignano}, {Sirri}, {Spencer},
  {Sunyaev}, {Suur-Uski}, {Tauber}, {Tavagnacco}, {Tenti}, {Toffolatti},
  {Tomasi}, {Trombetti}, {Valenziano}, {Valiviita}, {Van Tent}, {Vibert},
  {Vielva}, {Villa}, {Vittorio}, {Wandelt}, {Wehus}, {White}, {White},
  {Zacchei}, \& {Zonca}}]{2020A&A...641A...6P}
{Planck Collaboration}, {Aghanim}, N., {Akrami}, Y., {et~al.} 2020, \aap, 641,
  A6, \dodoi{10.1051/0004-6361/201833910}

\bibitem[{{Powell} {et~al.}(2025){Powell}, {McKean}, {Vegetti}, {Spingola},
  {White}, \& {Fassnacht}}]{2025NatAs...9.1714P}
{Powell}, D.~M., {McKean}, J.~P., {Vegetti}, S., {et~al.} 2025, Nature
  Astronomy, 9, 1714, \dodoi{10.1038/s41550-025-02651-2}

\bibitem[{Pullen {et~al.}(2014)Pullen, Benson, \&
  Moustakas}]{Pullen2014NONLINEAREO}
Pullen, A.~R., Benson, A.~J., \& Moustakas, L.~A. 2014, The Astrophysical
  Journal, 792.
\newblock \url{https://api.semanticscholar.org/CorpusID:119282873}

\bibitem[{{Rusu} {et~al.}(2017){Rusu}, {Fassnacht}, {Sluse}, {Hilbert}, {Wong},
  {Huang}, {Suyu}, {Collett}, {Marshall}, {Treu}, \&
  {Koopmans}}]{2017MNRAS.467.4220R}
{Rusu}, C.~E., {Fassnacht}, C.~D., {Sluse}, D., {et~al.} 2017, \mnras, 467,
  4220, \dodoi{10.1093/mnras/stx285}

\bibitem[{{Scholz} {et~al.}(2016){Scholz}, {Spitler}, {Hessels}, {Chatterjee},
  {Cordes}, {Kaspi}, {Wharton}, {Bassa}, {Bogdanov}, {Camilo}, {Crawford},
  {Deneva}, {van Leeuwen}, {Lynch}, {Madsen}, {McLaughlin}, {Mickaliger},
  {Parent}, {Patel}, {Ransom}, {Seymour}, {Stairs}, {Stappers}, \&
  {Tendulkar}}]{2016ApJ...833..177S}
{Scholz}, P., {Spitler}, L.~G., {Hessels}, J.~W.~T., {et~al.} 2016, \apj, 833,
  177, \dodoi{10.3847/1538-4357/833/2/177}

\bibitem[{{Schuldt} {et~al.}(2019){Schuldt}, {Chiriv{\`\i}}, {Suyu},
  {Y{\i}ld{\i}r{\i}m}, {Sonnenfeld}, {Halkola}, \&
  {Lewis}}]{2019A&A...631A..40S}
{Schuldt}, S., {Chiriv{\`\i}}, G., {Suyu}, S.~H., {et~al.} 2019, \aap, 631,
  A40, \dodoi{10.1051/0004-6361/201935042}

\bibitem[{{Sersic}(1968)}]{Sersic}
{Sersic}, J.~L. 1968, {Atlas de Galaxias Australes}

\bibitem[{{Shajib} {et~al.}(2024){Shajib}, {Vernardos}, {Collett}, {Motta},
  {Sluse}, {Williams}, {Saha}, {Birrer}, {Spiniello}, \&
  {Treu}}]{2024SSRv..220...87S}
{Shajib}, A.~J., {Vernardos}, G., {Collett}, T.~E., {et~al.} 2024, \ssr, 220,
  87, \dodoi{10.1007/s11214-024-01105-x}

\bibitem[{{Spitler} {et~al.}(2016){Spitler}, {Scholz}, {Hessels}, {Bogdanov},
  {Brazier}, {Camilo}, {Chatterjee}, {Cordes}, {Crawford}, {Deneva}, {Ferdman},
  {Freire}, {Kaspi}, {Lazarus}, {Lynch}, {Madsen}, {McLaughlin}, {Patel},
  {Ransom}, {Seymour}, {Stairs}, {Stappers}, {van Leeuwen}, \&
  {Zhu}}]{2016Natur.531..202S}
{Spitler}, L.~G., {Scholz}, P., {Hessels}, J.~W.~T., {et~al.} 2016, \nat, 531,
  202, \dodoi{10.1038/nature17168}

\bibitem[{{Springel} {et~al.}(2008){Springel}, {Wang}, {Vogelsberger},
  {Ludlow}, {Jenkins}, {Helmi}, {Navarro}, {Frenk}, \& {White}}]{Springel}
{Springel}, V., {Wang}, J., {Vogelsberger}, M., {et~al.} 2008, \mnras, 391,
  1685, \dodoi{10.1111/j.1365-2966.2008.14066.x}

\bibitem[{{Thornton} {et~al.}(2013){Thornton}, {Stappers}, {Bailes},
  {Barsdell}, {Bates}, {Bhat}, {Burgay}, {Burke-Spolaor}, {Champion}, {Coster},
  {D'Amico}, {Jameson}, {Johnston}, {Keith}, {Kramer}, {Levin}, {Milia}, {Ng},
  {Possenti}, \& {van Straten}}]{2013Sci...341...53T}
{Thornton}, D., {Stappers}, B., {Bailes}, M., {et~al.} 2013, Science, 341, 53,
  \dodoi{10.1126/science.1236789}

\bibitem[{{Tie} \& {Kochanek}(2018)}]{2018MNRAS.473...80T}
{Tie}, S.~S., \& {Kochanek}, C.~S. 2018, \mnras, 473, 80,
  \dodoi{10.1093/mnras/stx2348}

\bibitem[{{Tormen} {et~al.}(1998){Tormen}, {Diaferio}, \& {Syer}}]{Tormen}
{Tormen}, G., {Diaferio}, A., \& {Syer}, D. 1998, \mnras, 299, 728,
  \dodoi{10.1046/j.1365-8711.1998.01775.x}

\bibitem[{{Treu}(2010)}]{2010ARA&A..48...87T}
{Treu}, T. 2010, \araa, 48, 87, \dodoi{10.1146/annurev-astro-081309-130924}

\bibitem[{{Vegetti} {et~al.}(2010){Vegetti}, {Koopmans}, {Bolton}, {Treu}, \&
  {Gavazzi}}]{2010MNRAS.408.1969V}
{Vegetti}, S., {Koopmans}, L.~V.~E., {Bolton}, A., {Treu}, T., \& {Gavazzi}, R.
  2010, \mnras, 408, 1969, \dodoi{10.1111/j.1365-2966.2010.16865.x}

\bibitem[{{Vegetti} {et~al.}(2012){Vegetti}, {Lagattuta}, {McKean}, {Auger},
  {Fassnacht}, \& {Koopmans}}]{2012Natur.481..341V}
{Vegetti}, S., {Lagattuta}, D.~J., {McKean}, J.~P., {et~al.} 2012, \nat, 481,
  341, \dodoi{10.1038/nature10669}

\bibitem[{{Wang} \& {Wang}(2018)}]{2018A&A...614A..50W}
{Wang}, Y.~K., \& {Wang}, F.~Y. 2018, \aap, 614, A50,
  \dodoi{10.1051/0004-6361/201731160}

\bibitem[{{Wucknitz} {et~al.}(2021){Wucknitz}, {Spitler}, \&
  {Pen}}]{2021A&A...645A..44W}
{Wucknitz}, O., {Spitler}, L.~G., \& {Pen}, U.-L. 2021, \aap, 645, A44,
  \dodoi{10.1051/0004-6361/202038248}

\bibitem[{{Xiao} {et~al.}(2022){Xiao}, {Wang}, \& {Dai}}]{2022hxga.book...28X}
{Xiao}, D., {Wang}, F., \& {Dai}, Z. 2022, in Handbook of X-ray and Gamma-ray
  Astrophysics, ed. C.~{Bambi} \& A.~{Sangangelo}, 28,
  \dodoi{10.1007/978-981-16-4544-0_128-1}

\bibitem[{{Yang} {et~al.}(2020){Yang}, {Du}, {Benson}, {Pullen}, \&
  {Peter}}]{2020MNRAS.498.3902Y}
{Yang}, S., {Du}, X., {Benson}, A.~J., {Pullen}, A.~R., \& {Peter}, A. H.~G.
  2020, \mnras, 498, 3902, \dodoi{10.1093/mnras/staa2496}

\bibitem[{{Yang} {et~al.}(2012){Yang}, {Mo}, {van den Bosch}, {Zhang}, \&
  {Han}}]{2012ApJ...752...41Y}
{Yang}, X., {Mo}, H.~J., {van den Bosch}, F.~C., {Zhang}, Y., \& {Han}, J.
  2012, \apj, 752, 41, \dodoi{10.1088/0004-637X/752/1/41}

\bibitem[{{Zavala} \& {Frenk}(2019)}]{2019subhalo}
{Zavala}, J., \& {Frenk}, C.~S. 2019, Galaxies, 7, 81,
  \dodoi{10.3390/galaxies7040081}

\bibitem[{{Zentner} {et~al.}(2005){Zentner}, {Kravtsov}, {Gnedin}, \&
  {Klypin}}]{2005ApJ...629..219Z}
{Zentner}, A.~R., {Kravtsov}, A.~V., {Gnedin}, O.~Y., \& {Klypin}, A.~A. 2005,
  \apj, 629, 219, \dodoi{10.1086/431355}

\bibitem[{{Zhang}(2023)}]{2023RvMP...95c5005Z}
{Zhang}, B. 2023, Reviews of Modern Physics, 95, 035005,
  \dodoi{10.1103/RevModPhys.95.035005}

\bibitem[{{Zhou} {et~al.}(2022){Zhou}, {Li}, {Liao}, {Niu}, {Gao}, {Huang},
  {Huang}, \& {Zhang}}]{2022ApJ...928..124Z}
{Zhou}, H., {Li}, Z., {Liao}, K., {et~al.} 2022, \apj, 928, 124,
  \dodoi{10.3847/1538-4357/ac510d}

\end{thebibliography}
\bibliographystyle{aasjournalv7}



\end{document}